\documentclass[a4paper,11pt]{article}
\pdfoutput=1

\usepackage{jheppub}
\usepackage[T1]{fontenc}
\usepackage{lmodern}
\usepackage{bm}
\usepackage{booktabs}
\usepackage{slashed}
\usepackage{tikz}
\usetikzlibrary{arrows.meta,positioning,decorations.pathmorphing,decorations.markings}

\newcommand{\dd}{\mathrm{d}}
\DeclareMathOperator{\Tr}{Tr}
\allowdisplaybreaks[2]

\title{Two-loop renormalization of light-ray number detectors and one-point multiplicity correlators}

\author[a]{Zhan Wang}

\affiliation[a]{Beijing Normal University,\\Beijing 100875, China}
\emailAdd{202531101012@mail.bnu.edu.cn}

\abstract{The hard-scale dependence of hadron multiplicity is calculable by matching the hadron-number flux
onto light-ray detectors at the intersection where the quark and gluon DGLAP detectors meet a bilocal BFKL
detector. We renormalize this detector system at two loops in SU$(N_c)$ QCD with $n_f$ flavors from analytic
$\mathrm{SCET}_{\rm II}$ matrix elements computed with EFTrix. For both quark and gluon sources, all poles factorize into an energy-flow source
factor and a universal detector counterterm $Z_D$, closing an overdetermined system once a parent-dependent
pair-collinear residue and a correlated double-soft $q\bar q$ contribution mixing into $D_{\log}$
are included. From $Z_D$ we derive the two-loop evolution generator $\Gamma_D$ in the intersection scheme,
expanding its trajectories in $\sqrt{\alpha_s}$ through $\mathcal O(\alpha_s^2)$ and organizing detector
evolution at N$^3$LL accuracy. Converting to fixed-$N$ $\overline{\rm MS}$ evolution at $N=1-\delta$
reproduces the small-$x$ poles of the NLO and NNLO timelike splitting functions and the two-loop BFKL detector
anomalous dimension. At $\delta=0$, we obtain coordinate-independent multiplicity scaling laws through
$\mathcal O(\alpha_s^2)$, completing the $C_F$-dependent color structures of the $\overline{\rm MS}$
first-moment growth rate and isolating the soft $q\bar q$ contribution absent from the generating-functional
equations. We apply this evolution to the one-point multiplicity correlator in deep-inelastic scattering near
the current direction at N$^3$LL and in $e^+e^-$ and $pp$ jets at NNLL, and compare the resummed predictions
with PYTHIA~8.}

\begin{document}
\maketitle
\flushbottom

\section{Introduction}
\label{sec:intro}

Counting hadrons is one of the oldest measurements in high-energy collisions and one of the most
sensitive to nonperturbative dynamics. A measurement that gives every hadron unit weight is not infrared and
collinear (IRC) safe: a soft emission or a collinear splitting changes the count, and the number of
hadrons is set by hadronization rather than by partonic dynamics. Its dependence on the hard scale is
nevertheless calculable. The mean multiplicity of a jet is governed by the $N\to1$ moment of timelike
evolution, where soft and collinear logarithms combine into double logarithms. Their resummation turns
the anomalous dimension into a series in $\sqrt{\alpha_s}$ whose leading term,
$\gamma_0=\sqrt{2C_A\alpha_s/\pi}$, follows once soft-gluon coherence is taken into
account~\cite{Mueller:1981ex,Ermolaev:1981cm,Bassetto:1982ma,Dokshitzer:1982fh,Dokshitzer:1982xr}. For the
multiplicity of physical jets, with running coupling, the terms of order $\alpha_s$~\cite{Mueller:1982cq},
$\alpha_s^{3/2}$~\cite{Dremin:1994bj} and $\alpha_s^2$~\cite{Capella:1999ms} were derived over the following
two decades~\cite{Webber:1984jp,Malaza:1984vv,Malaza:1985jd,Dremin:1999ji}, together with the corresponding
expansion of the ratio of gluon to quark multiplicities~\cite{Mueller:1983cq,Gaffney:1984yd,Dremin:1994bj,Capella:1999ms}.
The last two terms were obtained from equations for the generating functionals of quark and gluon jets
with leading-order splitting kernels~\cite{Dremin:1994bj,Capella:1999ms}.
In the $\overline{\rm MS}$ scheme, the resummation of small-$x$ logarithms in timelike
evolution~\cite{Albino:2011si,Albino:2011cm,Vogt:2011jv} fixes the first moment of the timelike splitting
functions through order $\alpha_s^{3/2}$~\cite{Kom:2012hd}, which has been used in fits of jet
multiplicities~\cite{Bolzoni:2012ii,Bolzoni:2013rsa}. Reviews of these developments can be found in
Refs.~\cite{Khoze:1996dn,Dremin:2000ep}. Charged-hadron multiplicities have been measured in
the current region of the Breit frame in deep-inelastic scattering (DIS) at
HERA~\cite{ZEUS:1995red,H1:1997mpq,ZEUS:2008wvl} and will be measured with much higher precision at the
Electron-Ion Collider~\cite{AbdulKhalek:2021gbh}, and the number and angular distribution of charged
particles inside jets have been measured at the
LHC~\cite{ATLAS:2011myc,CMS:2012oyn,ALICE:2014dla,ATLAS:2016vxz,ATLAS:2019rqw}.

Other IRC-unsafe measurements have been rendered perturbatively tractable by factorizing the nonperturbative input
into universal functions with perturbative evolution: track functions for track-based
observables~\cite{Chang:2013rca,Li:2021zcf,Jaarsma:2022kdd}, generalized fragmentation functions for
observables such as the jet charge~\cite{Waalewijn:2012sv,Elder:2017bkd}, track-based energy
correlators~\cite{Jaarsma:2023ell}, and detectors that weight a subset of hadrons by powers of their
energy~\cite{Gonzalez:2026aha}. IRC-safe proxies of the multiplicity, such as subjet and Lund
multiplicities, have been resummed to high logarithmic
accuracy~\cite{Catani:1991pm,Medves:2022ccw,Medves:2022uii}. A uniform language for these measurements is
provided by light-ray operators, or detectors, placed at future null
infinity~\cite{Hofman:2008ar,Kravchuk:2018htv,Kologlu:2019mfz,Chang:2020qpj,Caron-Huot:2022eqs}, as reviewed in
Ref.~\cite{Moult:2025nhu}. The energy flow operator~\cite{Sveshnikov:1995vi} is the IRC-safe
member of a family of detectors labeled by a Lorentz spin $J_L$, and the hadron-number flux lies at
$J_L=2-d$. Reference~\cite{Chang:2025zib} showed that the hadron-number flux can be matched onto
perturbative light-ray detectors, with nonperturbative matching coefficients that encode hadronization,
and that at $J_L=2-d$ the quark and gluon DGLAP detectors intersect a BFKL detector built from color charges
at null infinity. Mixing between the DGLAP and BFKL trajectories lifts this degeneracy, and the
eigenvalues of the one-loop dilatation matrix reproduce the $\sqrt{\alpha_s}$ growth of the multiplicity,
whose scaling was also extracted from simulated quark and gluon jets. Because the tree-level evolution is
nilpotent at this point, the one-loop dilatation matrix fixes the terms of order $\sqrt{\alpha_s}$ and
$\alpha_s$ in the eigenvalues, and two-loop terms first appear at order $\alpha_s^{3/2}$. Branch points
proportional to $\sqrt{\alpha_s}$ are also familiar from double-logarithmic evolution in the spacelike
region~\cite{Kirschner:1983di,Blumlein:1996dd}, and square-root enhancements at intersections of
trajectories occur generally in weakly coupled theories~\cite{Caron-Huot:2022eqs}. Away from the
intersection the BFKL detector renormalizes multiplicatively, and its two-loop anomalous dimension at generic
$J_L$ has recently been computed from final-state color correlations in the decay of a virtual
photon~\cite{Chen:2026rgc}. This anomalous dimension is singular at $J_L=-2$ in four dimensions, where the
mixing with the DGLAP detectors has to be resolved. The BFKL detector also mixes with the product of two charge
detectors, which accounts for the infrared divergences of the charge--charge correlation~\cite{Chen:2026bnv}.

We extend the light-ray number-detector renormalization of Ref.~\cite{Chang:2025zib} to two loops and
apply the resulting universal evolution to a differential observable, the one-point multiplicity correlator
(OPMC). Defined as the
angular density of hadrons counted with unit weight, the OPMC is studied in DIS in the Breit frame near
the current direction and inside jets in $e^+e^-$ annihilation and $pp$ collisions at angles small compared
with the jet radius.
In both processes the measurement lies in a recoil region and factorizes as for the back-to-back and
one-point energy correlators~\cite{Moult:2018jzp,Li:2021txc,Liu:2022wop,Fu:2025hpc,Mi:2025abd} and for
the transverse momentum of hadrons in jets~\cite{Kang:2017glf}: a process-dependent recoil factor and
source function contract with universal nonperturbative matching coefficients. Replacing the energy weight by a
unit weight removes the momentum sum rule that simplifies energy flow and exposes the soft endpoint,
where the flux matches onto the quark and gluon DGLAP detectors and the bilocal BFKL detector.

The paper is organized as follows. Section~\ref{sec:observable} defines the OPMC and its factorization in DIS
and inclusive jets. Section~\ref{sec:two-loop-renormalization} extracts the two-loop detector counterterm
$Z_D$ from bare $\mathrm{SCET}_{\rm II}$ matrix elements, and Section~\ref{sec:two-loop-evolution} derives the
two-loop generator $\Gamma_D$, its $\sqrt{\alpha_s}$ trajectories, and N$^3$LL logarithmic power counting.
Section~\ref{sec:growth} converts $\Gamma_D$ to fixed-$N$ $\overline{\rm MS}$ evolution and derives
coordinate-independent multiplicity scaling laws through $\mathcal O(\alpha_s^2)$. Sections~\ref{sec:resummation}
and~\ref{sec:pythia} construct resummed OPMC predictions and compare them with PYTHIA~8~\cite{Bierlich:2022pfr},
and Appendices~\ref{app:two-loop-renormalization}--\ref{app:fixed-n-and-scaling} collect explicit expressions
and derivations.

\section{The one-point multiplicity correlator and its factorization}
\label{sec:observable}

We factorize the OPMC in soft-collinear effective theory
(SCET)~\cite{Bauer:2000ew,Bauer:2000yr,Bauer:2001ct,Bauer:2001yt} around the current direction in DIS and
the jet axis in hadronic collisions.

\subsection{DIS near the current direction}
\label{subsec:observable-dis}

We consider DIS, $\gamma^*(q)+P(P)\to X$, in the Breit frame,
\begin{equation}
  P^\mu=\frac{Q}{2x_B}\,n^\mu,
  \qquad
  q^\mu=\frac{Q}{2}\,(\bar n^\mu-n^\mu),
  \qquad
  Q^2=-q^2,
  \qquad
  x_B=\frac{Q^2}{2P\cdot q},
  \label{eq:breit-frame}
\end{equation}
with $n^2=\bar n^2=0$, $n\cdot\bar n=2$, and target-mass corrections neglected. The photon moves along
the current direction $\bar n$. For a final-state hadron $h$ with polar angle $\theta_h$ with respect to
$\bar n$ we define
\begin{equation}
  \tau_h=\frac{1-\cos\theta_h}{2},
  \qquad
  \mathbb N^{[\tau]}\,|X\rangle=\sum_{h\in X}\delta(\tau-\tau_h)\,|X\rangle .
  \label{eq:dis-number-flux}
\end{equation}
The hadron-number flux $\mathbb N^{[\tau]}$ acts diagonally on asymptotic states and counts every hadron
with unit weight. Inserted between the electromagnetic currents, it defines the hadronic tensor
\begin{equation}
  W_N^{\mu\nu}(\tau)
  =\frac{1}{4\pi}\int\dd^4y\,e^{iq\cdot y}\,
  \langle P|J^{\mu\dagger}(y)\,\mathbb N^{[\tau]}J^\nu(0)|P\rangle .
  \label{eq:dis-hadronic-tensor}
\end{equation}
Contracting it with the leptonic tensor, we write the cross section as
\begin{equation}
  \frac{\dd\sigma_N}{\dd x_B\,\dd Q^2\,\dd\tau}
  =\hat\sigma_0(x_B,Q^2)\,F_N(x_B,Q,\tau),
  \qquad
  \hat\sigma_0=\frac{2\pi\alpha_{\rm em}^2}{Q^4}\bigl[1+(1-y)^2\bigr],
  \label{eq:dis-opmc}
\end{equation}
with $y=Q^2/(x_Bs)$. The longitudinal structure function is power suppressed at small $\tau$ and has
been dropped. We call $F_N$, the cross section divided by the Born factor $\hat\sigma_0$, the OPMC in
DIS. Integrated over bins of $x_B$ and $Q^2$, it is the quantity compared with simulation in
Section~\ref{sec:pythia}.

Logarithms of $\tau$ arise at the current endpoint $\tau\to0$. With $\lambda\sim\sqrt\tau$, the
leading-power modes are
\begin{equation}
  p_n\sim Q(\lambda^2,1,\lambda),
  \qquad
  p_{\bar n}\sim Q(1,\lambda^2,\lambda),
  \qquad
  p_s\sim Q(\lambda,\lambda,\lambda),
  \label{eq:dis-modes}
\end{equation}
in components $(n\cdot p,\bar n\cdot p,\bm p_\perp)$. Beam-collinear radiation remains collimated along the proton
direction, $\tau\simeq1$, so the measurement at small $\tau$ is made on the current-collinear and soft
sectors, which have the same virtuality and are separated in rapidity. For a massless particle $r$ we
define the momentum fraction and the recoil vector
\begin{equation}
  \xi_r=\frac{n\cdot p_r}{Q},
  \qquad
  \bm q_r=\frac{\bm p_{r\perp}}{\xi_r},
  \qquad
  \tau_r=\frac{\bm q_r^2}{Q^2+\bm q_r^2}.
  \label{eq:dis-recoil}
\end{equation}
The angle measures the transverse momentum of $r$ divided by its momentum fraction, not the transverse
momentum alone, and at leading power $\tau_r=\bm q_r^2/Q^2$.

\subsection{Hadrons inside inclusive jets}
\label{subsec:observable-jet}

In $e^+e^-$ annihilation and in $pp$ collisions we reconstruct inclusive jets with the anti-$k_T$
algorithm~\cite{Cacciari:2008gp} in the rapidity--azimuth plane with radius $R$ and four-momentum
recombination, counting every jet that passes the cuts on its transverse momentum $p_T$ (with respect to the
beam axis) and rapidity $y_J$. For an asymptotic state $X$ with the set of jets $\mathcal A_R(X)$, the measurement and the jet
count are
\begin{equation}
  \mathcal M_N(X;\chi)=\sum_{J\in\mathcal A_R(X)}\Theta_{\rm cuts}(J)\sum_{h\in J}\delta(\chi-\Delta R_{hJ}),
  \qquad
  \mathcal M_{\rm jet}(X)=\sum_{J\in\mathcal A_R(X)}\Theta_{\rm cuts}(J),
  \label{eq:jet-measurement}
\end{equation}
where $\Delta R_{hJ}$ is the rapidity--azimuth distance between the hadron $h$ and the jet axis. As in
DIS, $\mathcal M_N$ defines a flux $\mathbb N_R^{[\chi]}|X\rangle=\mathcal M_N(X;\chi)|X\rangle$, which is
inserted between the production amplitude and its conjugate. The OPMC in jets is the mean density per
accepted jet,
\begin{equation}
  \rho_N(\chi)=\frac{\Sigma_N(\chi)}{\sigma_{\rm jet}},
  \quad
  \Sigma_N(\chi)=\sum_X\int\dd\sigma_X\,\mathcal M_N(X;\chi),
  \quad
  \sigma_{\rm jet}=\sum_X\int\dd\sigma_X\,\mathcal M_{\rm jet}(X),
  \label{eq:jet-opmc}
\end{equation}

We work at small radius, $R\ll1$, and small angle, $\chi\ll R$. The first limit separates the measured
jet from the other hard directions, and the second resolves the hadrons near its axis. The transverse
variables are
\begin{equation}
  q=p_T\chi,
  \qquad
  Q_R=p_TR .
  \label{eq:jet-scales}
\end{equation}
A hadron $h$ with momentum fraction $x_h$ and transverse momentum $\bm k_{h\perp}$ relative to the
direction of the jet-initiating parton is measured relative to the jet axis, which recoils against
soft radiation by $\bm\lambda_\perp$~\cite{Kang:2017glf,Mi:2025abd},
\begin{equation}
  \bm q_h=\frac{\bm k_{h\perp}}{x_h}+\bm\lambda_\perp .
  \label{eq:jet-recoil}
\end{equation}
The measurement therefore resolves collinear and collinear-soft modes,
\begin{equation}
  p_c\sim E_J(1,\chi^2,\chi),
  \qquad
  p_{cs}\sim E_J\Bigl(\frac{\chi}{R},\chi R,\chi\Bigr),
  \label{eq:jet-modes}
\end{equation}
in large, small and transverse components with respect to the jet axis, which have the same
transverse momentum and different rapidities. This mirrors Eqs.~\eqref{eq:dis-modes}
and~\eqref{eq:dis-recoil} with the jet energy $E_J$ in place of $Q/2$ and out-of-jet radiation in place of the
beam sector.

\subsection{Factorization from the matrix elements}
\label{subsec:factorization}

\paragraph{Light-ray matching.}
For massless hadrons, the hadron-number flux into a direction $\hat m$ carries boost weight $2-d$ and is
matched at future null infinity onto perturbative light-ray detectors of the same weight~\cite{Chang:2025zib},
\begin{equation}
  \mathbb N(\hat m)
  =\bm C^T(J_L)\,\bm D(J_L;\hat m)\Big|_{J_L=2-d}+\text{power corrections},
  \qquad
  \bm D=(D_q,D_g,D_B)^T .
  \label{eq:light-ray-matching}
\end{equation}
The matching coefficients $\bm C$ are nonperturbative and independent of the process. The DGLAP
detectors weight each quark or gluon by a power of its energy,
\begin{equation}
  D_i(J_L;\hat m)\,|X\rangle
  =\sum_{r\in X,\,f_r\in i}E_r^{-\delta}\,\delta^{(d-2)}(\hat m,\hat p_r)\,|X\rangle,
  \quad
  \delta\equiv J_L-(2-d),
  \quad
  i\in\{q,g\},
  \label{eq:dglap-detector}
\end{equation}
where in $d=4$ the corresponding Mellin moment of fragmentation functions is $N=1-\delta$, and the quark detector counts
quarks and antiquarks of all active flavors. The BFKL detector is bilocal: it projects a pair of total
color-charge detectors $\mathcal N^a(z)$, which insert the color generator of every parton moving along
the null direction $z$, onto Lorentz spin $J_L$~\cite{Chang:2025zib},
\begin{equation}
  D_B(J_L;z)
  =N_B\int[\mathrm Dz_1][\mathrm Dz_2]
  \left[\frac{2z_1\cdot z_2}{(2z_1\cdot z)(2z_2\cdot z)}\right]^{-J_L/2}
  :\!\mathcal N^a(z_1)\mathcal N^a(z_2)\!:,
  \label{eq:bfkl-detector}
\end{equation}
with $N_B=\Gamma(d-2+J_L)/\Gamma((d-2+J_L)/2)^2$ and $[\mathrm Dz]$ the Lorentz-invariant measure on the projective null cone. On a state of
partons with color generators $\bm T_r$~\cite{Catani:1996vz} it measures pairwise color correlations,
\begin{equation}
  D_B(J_L;z)\,|X\rangle
  =N_B\sum_{r\neq s}\left[\frac{2p_r\cdot p_s}{(2z\cdot p_r)(2z\cdot p_s)}\right]^{-J_L/2}
  \bm T_r\cdot\bm T_s\,|X\rangle .
  \label{eq:bfkl-detector-action}
\end{equation}
At the number point, $\delta=0$, the three detectors are degenerate. Section~\ref{subsec:separation}
recalls the regular basis of Ref.~\cite{Chang:2025zib}, while here $\delta$ is kept generic.

\paragraph{Impact-parameter detectors and color reduction.}
Let $\omega$ be the large light-cone momentum of the source, $\omega=Q$ in DIS and $\omega=\omega_J=2E_J$
for a jet, and let $\xi_r$ and $\bm q_r$ be the momentum fraction and recoil vector of a particle $r$,
Eqs.~\eqref{eq:dis-recoil} and~\eqref{eq:jet-recoil}. Projecting the detectors onto the transverse
plane of the measured direction with the Fourier kernel $e^{-i\bm b\cdot\bm q}$, and normalizing the
energy weight to $\omega$, gives the impact-parameter detectors
\begin{equation}
  \begin{aligned}
  \widetilde D_i(J_L;\bm b)\,|X\rangle
  &=\sum_{r\in X,\,f_r\in i}\xi_r^{-\delta}\,e^{-i\bm b\cdot\bm q_r}\,|X\rangle,
  \\
  \widetilde D_B(J_L;\bm b)\,|X\rangle
  &=\sum_{r\neq s}\widetilde\Omega_{rs}(J_L;\bm b)\,\bm T_r\cdot\bm T_s\,|X\rangle,
  \end{aligned}
  \label{eq:impact-parameter-detectors}
\end{equation}
where $\widetilde\Omega_{rs}$ is the Fourier transform of the pair kernel of
Eq.~\eqref{eq:bfkl-detector-action} in the output direction. The projective homogeneity of the
detectors removes the conformal factor of the projection.

The BFKL detector integrates its two color probes over the whole celestial sphere, so it also couples to
partons far from the measured direction: the beam sector in DIS and the radiation outside the jet in
$pp$. When one leg $s$ lies there and the other leg $r$ in the measured region, the pair kernel
factorizes at leading power, $\widetilde\Omega_{rs}\to e^{-i\bm b\cdot\bm q_r}\,\mathcal
K_B(\delta,\omega b)$, with
\begin{equation}
  \mathcal K_B(\delta,\omega b)
  =2^{\delta}\pi^{d_\perp/2}\,
  \frac{\Gamma(\delta)}{\Gamma\bigl(\frac{\delta}{2}\bigr)\Gamma\bigl(\frac{d_\perp-\delta}{2}\bigr)}\,
  (\omega b)^{-\delta},
  \quad
  \mathcal K_B(0,\omega b)=\frac{\kappa_d}{2},
  \quad
  \kappa_d=\frac{\pi^{1-\epsilon}}{\Gamma(1-\epsilon)},
  \label{eq:cross-sector-kernel}
\end{equation}
where $d_\perp=d-2=2-2\epsilon$. The kernel does not depend on the momentum of $s$, so the sum over $s$
gives the total color charge outside the measured region, which by color conservation is minus the
charge $\bm Q_c$ inside it. The BFKL detector then acts on the measured sector alone, as derived together
with the leading-region analysis in Appendix~\ref{app:color-reduction},
\begin{equation}
  \widetilde D_B
  =\widetilde D_B(c,c)
  -2\,\mathcal K_B(\delta,\omega b)\sum_{r,s\in c}e^{-i\bm b\cdot\bm q_r}\,\bm T_r\cdot\bm T_s
  +\text{power corrections},
  \label{eq:color-reduction}
\end{equation}
where $c$ denotes the current-collinear and soft sectors in DIS and the collinear and collinear-soft
sectors of the jet, $\widetilde D_B(c,c)$ contains the pairs with both legs in $c$, and the $r=s$ terms
arise from the total charge $\bm Q_c$. Pairs with both legs outside $c$ are power suppressed and
supported at large recoil, by $(\chi/R)^{d_\perp-\operatorname{Re}\delta}$ in $pp$ jets where cross-sector
corrections start at $\mathcal O(\chi/R)$, so Eq.~\eqref{eq:color-reduction} decouples the detector from the
beam and out-of-jet sectors.

\paragraph{DIS.}
The electromagnetic current matches onto the color-singlet SCET current, $\bar q\gamma^\mu q\to\allowbreak
C_V(Q^2,\mu)\,\bar\chi_{\bar n}Y_{\bar n}^\dagger Y_n\gamma^\mu\chi_n+\text{h.c.}$, where $C_V$ is the hard
matching coefficient, $\chi_{n,\bar n}$ are collinear quark fields, and $Y_{n,\bar n}$ are soft Wilson lines. By
Eq.~\eqref{eq:color-reduction} the beam sector is unmeasured and gives the standard
transverse-momentum-dependent (TMD) beam function~\cite{Collins:2011zzd}, $B_{f/P}(x_B,b;\mu,\nu)$. The measurement is contained in the joint
matrix elements of the current sector,
\begin{equation}
  G_f^I(\bm b,Q;J_L)
  =\frac{1}{N_c}\Tr\,\langle0|\,\overline{\mathrm T}\bigl\{\mathcal O_f^\dagger(b_\perp)\bigr\}\,
  \widetilde D_I(c;J_L,\bm b)\,\mathrm T\bigl\{\mathcal O_f(0)\bigr\}|0\rangle,
  \qquad
  I\in\{q,g,B\},
  \label{eq:joint-matrix-element}
\end{equation}
with $\mathcal O_f=\bar\chi_{\bar n,f}Y_{\bar n}^\dagger Y_n$, where $\widetilde D_I(c)$ is the measured-sector part of Eqs.~\eqref{eq:impact-parameter-detectors}
and~\eqref{eq:color-reduction}. Collecting them into the row vector $\bm G_f=(G_f^q,G_f^g,G_f^B)$, the OPMC in
DIS factorizes as
\begin{align}
  F_N(x_B,Q,\tau)
  ={}&\frac{Q^2}{2}\sum_fe_f^2\,H(Q^2,\mu)\int_0^\infty b\,\dd b\,J_0\bigl(bQ\sqrt\tau\bigr)\,
  B_{f/P}(x_B,b;\mu,\nu)
  \nonumber\\
  &\times\bm G_f(b,Q;\mu,\nu,\mu_D)\,\bm C(\mu_D)\Big|_{J_L=2-d}
  +\mathcal O(\tau),
  \label{eq:dis-factorization}
\end{align}
with $H=|C_V|^2$ and the sum over quarks and antiquarks. The rapidity divergences of $B_{f/P}$ and
$\bm G_f$ cancel in the product and are resummed with the rapidity renormalization
group~\cite{Chiu:2012ir}. The boundary functions are given in the exponential-regulator scheme~\cite{Li:2016axz},
and the detector counterterm does not depend on the rapidity regulator. At Born level the current sector
is the struck quark with $\bm q=0$. The DGLAP components are $G_f^q=1$ and $G_f^g=0$, and the BFKL component
arises entirely from the color correlation with the beam remnant in Eq.~\eqref{eq:color-reduction}, with
$\bm T_q^2=C_F$, giving
\begin{equation}
  \bm G_f^{(0)}=\bigl(1,\,0,\,-2C_F\,\mathcal K_B(\delta,Qb)\bigr).
  \label{eq:born-row}
\end{equation}
At $\delta=0$ the last component is $-\kappa_dC_F=-\kappa_d(C_FG_f^q+C_AG_f^g)$, which is
the degeneracy of the detectors at the number point.

\paragraph{Jets.}
The same steps apply with the measured jet in place of the current
sector~\cite{Kang:2016mcy,Kang:2017glf,Mi:2025abd}. At the hard scale $p_T$ the incoming partons match
onto collinear parton distribution functions (PDFs), and the production of a parton $c$ with transverse momentum $p_T/z$ and rapidity
$y$ is given by the single-inclusive coefficient $H_c$. At the jet scale $Q_R$ the parton $c$ is matched
onto the source $i$ of the measured jet with coefficient $\mathcal H_{c\to i}(z,Q_R,\mu)$, which contains
the timelike evolution in $R$~\cite{Dasgupta:2014yra,Kang:2016mcy}. Inside the jet,
Eq.~\eqref{eq:color-reduction} decouples the detector from the out-of-jet radiation, and the measurement on
the collinear and collinear-soft modes defines the measured jet function $\bm G_i^J(b;\mu,\nu,\mu_D)$.
Through one loop at leading power in $R\ll 1$, it factorizes as $\bm G_i^J=\bm G_{i,{\rm coll}}\,S_{{\rm in},i}$,
where $\bm G_{i,{\rm coll}}$ and the in-jet collinear-soft recoil function $S_{{\rm in},i}$ take the standard
$\mathrm{SCET}_{\rm II}$ operator definitions of Refs.~\cite{Kang:2017glf,Mi:2025abd} along the jet axis
($\omega_J\simeq 2p_T\cosh y$), with the measurement operator replaced by $\widetilde{D}_I(c;J_L,\bm b)$.
The numerator of the OPMC is
\begin{align}
  \Sigma_N(\chi)
  ={}&\sum_{c,i}\int_{\rm cuts}\!\dd p_T\,\dd y\int_{z_{\rm min}}^1\frac{\dd z}{z}\,
  H_c\Bigl(\frac{p_T}{z},y;\mu\Bigr)\,\mathcal H_{c\to i}(z,Q_R,\mu)
  \nonumber\\
  &\times p_T^2\chi\int_0^\infty b\,\dd b\,J_0(bp_T\chi)\,
  \bm G_i^J(b;\mu,\nu,\mu_D)\,\bm C(\mu_D)\Big|_{J_L=2-d},
  \label{eq:jet-factorization}
\end{align}
with $z_{\rm min}=2p_T\cosh y/\sqrt s$, and $\sigma_{\rm jet}$ is the same convolution with the
semi-inclusive jet function~\cite{Kang:2016mcy} in place of the measured jet. By the same color reduction, the
Born jet function of a source $i$ is
\begin{equation}
  \bm G_i^{J,(0)}=\bigl(\delta_{iq},\,\delta_{ig},\,-2C_i\,\mathcal K_B(\delta,\omega_Jb)\bigr),
  \qquad
  C_q=C_F,\quad C_g=C_A.
  \label{eq:jet-born-row}
\end{equation}
Soft radiation across the jet boundary generates non-global logarithms of $\chi/R$~\cite{Dasgupta:2001sh}.
At leading power in $R\ll 1$ and $\mathcal O(t^2)$, jet-axis recoil gives a universal single-Casimir
coefficient $-C_iC_A\pi^2/3$ for all three detector components, since direct counting in the core is suppressed by
$(\chi/R)^2$. We keep this scalar factor beyond $\mathcal O(t^2)$ as an approximation.

\paragraph{Renormalization and detector evolution.}
In both processes, the ultraviolet and rapidity divergences of $\bm G$ separate into a scalar source factor
$Z_{\rm src}$ and a universal detector matrix $Z_D$,
\begin{equation}
  \bm G^{\rm bare}=Z_{\rm src}\,\bm G\,Z_D^T,
  \qquad
  \frac{\dd\bm G}{\dd\ln\mu_D}=\bm G\,\Gamma_D^T,
  \qquad
  \frac{\dd\bm C}{\dd\ln\mu_D}=-\Gamma_D^T\,\bm C,
  \label{eq:single-product}
\end{equation}
leaving $\bm G\bm C$ independent of $\mu_D$. Evaluating $\bm G$ at $\mu_b=b_0/b$ with $b_0=2e^{-\gamma_E}$ and
$\bm C$ at an initial scale $\mu_0$ resums $L_D=\ln(\mu_b/\mu_0)$, with $J_L\to 2-d$ taken in the regular basis
of Section~\ref{subsec:separation}.

\section{Two-loop renormalization of the detector}
\label{sec:two-loop-renormalization}

We renormalize the light-ray number detectors through two loops using the recoil ($\mathrm{SCET}_{\rm II}$)
matrix elements of two sources: the quark source $\mathcal O_f$ of Eq.~\eqref{eq:joint-matrix-element},
and the gluon source
\begin{equation}
  \mathcal O_g^{\mu,a}=\mathcal B_{\bar n\perp}^{\mu,b}\,\mathcal Y_{\bar n}^{\dagger bc}\mathcal Y_n^{ca},
  \qquad
  \mathcal B_{\bar n\perp}^\mu=\frac1g\bigl[W_{\bar n}^\dagger iD_\perp^\mu W_{\bar n}\bigr],
  \label{eq:gluon-source}
\end{equation}
where $W_{\bar n}$ is the collinear Wilson line, $D_\perp$ the transverse covariant derivative and
$\mathcal Y$ the soft Wilson lines in the adjoint representation, and the matrix element is averaged over
the color and the transverse polarization of the gluon. The Born matrix elements are $(1,0,B_0)$ for the quark source,
Eq.~\eqref{eq:born-row}, and $(0,1,(C_A/C_F)B_0)$ for the gluon source, with
$B_0=-2C_F\,\mathcal K_B(\delta,Qb)$. At the intersection their $B$ components are $b_q=-\kappa_dC_F$
and $b_g=-\kappa_dC_A$.

We work in $d=4-2\epsilon$ dimensions for SU$(N_c)$, with $C_A=N_c$, $C_F=(N_c^2-1)/(2N_c)$ and $n_f$
flavors with $T_F=1/2$, and renormalize in $\overline{\rm MS}$. Writing $a\equiv\alpha_s/(4\pi)$, the bare coupling is
\begin{equation}
  \hat a\equiv\frac{g_0^2\mu_D^{-2\epsilon}}{16\pi^2}
  =S_\epsilon\,a(\mu_D)\Bigl[1-\frac{\beta_0}{\epsilon}\,a(\mu_D)+\mathcal O(a^2)\Bigr],
  \qquad
  S_\epsilon=\Bigl(\frac{e^{\gamma_E}}{4\pi}\Bigr)^\epsilon,
  \label{eq:bare-coupling}
\end{equation}
with $\beta_0=(11C_A-4T_Fn_f)/3$, so that the $\ell$-loop bare matrix element is proportional to $S_\epsilon^\ell a^\ell$. Rapidity divergences are
regulated analytically~\cite{Becher:2011dz} by a factor $(\nu/n\cdot k)^\eta$ in the phase space of every final-state particle
of momentum $k$, so that the Born matrix element carries $(\nu/Q)^\eta$, and we set $\mu_D=Q$.

\paragraph{Calculation of the bare matrix elements.}
We compute the bare $\mathrm{SCET}_{\rm II}$ matrix elements of both sources with $D_q$, $D_g$, $D_B$, and
energy flow using EFTrix,\footnote{\url{https://github.com/Serialeo/EFTrix}} which generates and evaluates all collinear, soft, and mixed cuts directly from
the operator definitions. Forward diagrams and cuts are generated with QGRAF~\cite{Nogueira:1991ex} and
simplified with FORM~\cite{Vermaseren:2000nd,Davies:2026cci}. Zero-bin subtractions~\cite{Manohar:2006nz}
vanish as scaleless integrals in our regulators. Treating on-shell conditions as cut
propagators~\cite{Anastasiou:2002yz}, we perform integration-by-parts (IBP) reduction~\cite{Chetyrkin:1981qh,Laporta:2000dsw} with
Kira~\cite{Klappert:2020nbg,Lange:2025fba} and FireFly~\cite{Klappert:2019emp,Klappert:2020aqs}, evaluate
the master integrals parametrically for arbitrary $d$ and $\eta$, and expand the remaining detector-weighted
integrals in the ordered limit of Section~\ref{subsec:separation} in terms of multiple
polylogarithms~\cite{Goncharov:2001iea,Brown:2008um,Panzer:2014caa,Panzer:2015ida}, reducing constants via
their motivic coaction~\cite{Brown:2011ik} and numerical evaluation~\cite{Bauer:2000cp,Vollinga:2004sn}. For
$D_B$ and energy flow, the full two-loop expansions of both sources agree within integration errors with
independent numerical sector decomposition~\cite{Binoth:2000ps} in
pySecDec~\cite{Borowka:2017idc,Borowka:2018goh,Heinrich:2023til}.

\subsection{Ordered pole extraction and source--detector separation}
\label{subsec:separation}

We compute the bare matrix elements for generic $J_L$, summing the current-collinear and soft regions, including
zero-bin overlaps and the cross-sector term of Eq.~\eqref{eq:color-reduction}, before assigning
counterterms, since a single kinematic region can contribute to both source and detector divergences.
Besides rapidity and dimensional poles, the renormalization involves shifted spin variables, which at one loop
are
\begin{equation}
  \delta_D\equiv J_L+2,
  \qquad
  \delta=\delta_D-2\epsilon,
  \qquad
  \delta_B\equiv J_L-(6-2d)=\delta_D-4\epsilon,
  \label{eq:spin-poles}
\end{equation}
where $\delta=0$ is the tree-level intersection. Away from the intersection, the bare matrix element develops
one-loop $J_L$ poles at $\delta_D=0$ from leading-soft DGLAP$\to$BFKL mixing and at $\delta_B=0$ from
pair-collinear BFKL$\to$DGLAP mixing, joined by two further spin poles at two loops. We extract the
divergences in a fixed order, denoted $\operatorname{PP}_{\rm ord}$:
\begin{enumerate}
  \item Rapidity poles $1/\eta^m$ at generic $\delta$ and $\epsilon$, absorbed into $Z_{\rm src}$.
  \item Principal parts at the off-intersection spin poles $\delta=2k\epsilon$ with $k\neq 0$ at fixed $\epsilon$, absorbed into $Z_D$.
  \item Remaining $1/\epsilon^m$ poles of the $J_L$-regular part, absorbed into $Z_{\rm src}$ and $Z_D$.
  \item Finally, the intersection limit $\delta\to 0$ in the regular basis $\mathsf T_\cap$, defined in Section~\ref{subsec:separation}.
\end{enumerate}

At one loop, $(D_q,D_g,D_B)^T$ closes under Eq.~\eqref{eq:single-product}~\cite{Chang:2025zib}: $Z_D$ is
fixed by universal soft currents and collinear splitting amplitudes, independent of the source, impact
parameter, and $\mathrm{SCET}_{\rm I}$/$\mathrm{SCET}_{\rm II}$ mode separation, while hard virtual,
recoil, and rapidity divergences are absorbed into $Z_{\rm src}$. The full one-loop input $Z_D^{(1)}$ is
collected in Appendix~\ref{app:two-loop-renormalization}.

\paragraph{Fixing the source factor from energy flow.}
The number-detector matrix elements alone do not fix $Z_{\rm src}$ and $Z_D$ separately: even with both
sources, Eq.~\eqref{eq:single-product} is invariant under shifting a common scalar factor between
$Z_{\rm src}$ and $Z_D$, such as $Z_{\rm src}\to Z_{\rm src}(1+c)$ and $Z_D\to(1-c)Z_D$ at one loop. To
remove this ambiguity within $\mathrm{SCET}_{\rm II}$, we use the energy-flow operator as a
reference detector,
\begin{equation}
  \widetilde{\mathcal E}(\bm b)\,|X\rangle
  =\sum_{r\in X}\xi_r\,e^{-i\bm b\cdot\bm q_r}\,|X\rangle
  =\bigl[\widetilde D_q+\widetilde D_g\bigr]_{J_L=1-d}|X\rangle,
  \label{eq:energy-flow-detector}
\end{equation}
which weights each particle by its momentum fraction, corresponding to $\delta=-1$.
Protected by energy-momentum conservation, $\widetilde{\mathcal E}$ is infrared and collinear safe: the
momentum sum rule eliminates its intrinsic collinear anomalous dimension, while the extra factor of
energy suppresses soft-endpoint singularities. Its intrinsic detector counterterm is therefore the
identity, $Z_D^{\mathcal E}=1$. In $\mathrm{SCET}_{\rm II}$, however, the energy-flow matrix element
$G_{\mathcal E}^{\rm bare}$ still retains the ultraviolet and rapidity divergences of the source fields,
soft Wilson lines, and transverse-momentum recoil, so that
\begin{equation}
  G_{\mathcal E}^{\rm bare}=Z_{\rm src}\,G_{\mathcal E}^{\rm ren},
  \qquad
  \frac{\bm G^{\rm bare}}{G_{\mathcal E}^{\rm bare}}
  =\frac{\bm G^{\rm ren}}{G_{\mathcal E}^{\rm ren}}\,Z_D^T .
  \label{eq:energy-flow-ratio}
\end{equation}
All poles of $G_{\mathcal E}^{\rm bare}$ thus determine $Z_{\rm src}$ uniquely for each source.
Expanding the source counterterm for the quark and gluon sources as
\begin{equation}
  Z_{{\rm src},i}=1+Z_{{\rm src},i}^{(1)}+Z_{{\rm src},i}^{(2)}+\mathcal O(a^3),
  \label{eq:zsrc-expansion}
\end{equation}
where each $Z_{{\rm src},i}^{(\ell)}$ includes $a^\ell$, the one-loop poles of $G_{\mathcal E}^{\rm bare}$ give
\begin{equation}
  \begin{aligned}
  Z_{{\rm src},q}^{(1)}&=-\frac{4aC_F}{\eta}\,\mathcal F_\epsilon(b)+\frac{aC_F}{\epsilon}\Bigl[3+4\ln\frac{\nu}{\mu_D}\Bigr],
  \\
  Z_{{\rm src},g}^{(1)}&=-\frac{4aC_A}{\eta}\,\mathcal F_\epsilon(b)+\frac{a}{\epsilon}\Bigl[\beta_0+4C_A\ln\frac{\nu}{\mu_D}\Bigr],
  \end{aligned}
  \label{eq:source-factor-one-loop}
\end{equation}
with $\mathcal F_\epsilon(b)=e^{\gamma_E\epsilon}\Gamma(-\epsilon)(\mu_D^2b^2/4)^\epsilon$. The ultraviolet
single pole of the gluon source is $\beta_0$, the non-cusp term of the gluon channel, rather than the
Casimir-scaled $3C_A$. At two loops the poles of the energy-flow matrix elements define
$Z_{{\rm src},i}^{(2)}$ for both sources without reference to the three number detectors. In both channels,
the $\eta^{-3}$ coefficient vanishes and the $\eta^{-2}$ term equals half the square of the one-loop source counterterm $Z_{{\rm src},i}^{(1)}$, as
exponentiation of the rapidity divergence requires.

\paragraph{Regular intersection basis.}
At the number point $\delta=0$, the three components of the detector vector $\bm D=(D_q,D_g,D_B)^T$ of
Eq.~\eqref{eq:light-ray-matching} satisfy the color-singlet degeneracy~\cite{Chang:2025zib}
\begin{equation}
  \langle D_B(2-d)\rangle=-\kappa_d\,\langle D_\parallel(2-d)\rangle,
  \qquad
  D_\parallel\equiv C_FD_q+C_AD_g,
  \qquad
  D_\perp\equiv C_AD_q-C_FD_g .
  \label{eq:intersection-degeneracy}
\end{equation}
To obtain a basis that remains nonsingular as $\delta\to0$, we replace $D_B$ by the logarithmic partner
\begin{equation}
  D_{\log}(J_L;\mu_D)
  \equiv\frac{D_B(J_L)+\kappa_d\,(\mu_D/Q)^{\delta}D_\parallel(J_L)}{\delta},
  \label{eq:log-partner-def}
\end{equation}
and define the regular intersection basis $\bm D_\cap=\mathsf T_\cap\bm D$ by
\begin{equation}
  \begin{aligned}
  \bm D_\cap
  &\equiv\begin{pmatrix}(\mu_D/Q)^{\delta}D_\perp\\[2pt](\mu_D/Q)^{\delta}D_\parallel\\[2pt]D_{\log}\end{pmatrix}
  =\mathsf T_\cap\begin{pmatrix}D_q\\[2pt]D_g\\[2pt]D_B\end{pmatrix},
  \\[4pt]
  \mathsf T_\cap
  &=\begin{pmatrix}
    C_A(\mu_D/Q)^\delta & -C_F(\mu_D/Q)^\delta & 0\\[3pt]
    C_F(\mu_D/Q)^\delta & C_A(\mu_D/Q)^\delta & 0\\[3pt]
    \dfrac{\kappa_d C_F}{\delta}(\mu_D/Q)^\delta & \dfrac{\kappa_d C_A}{\delta}(\mu_D/Q)^\delta & \dfrac{1}{\delta}
  \end{pmatrix}
  \\[4pt]
  &=\mathsf T_0\,\operatorname{diag}\bigl((\mu_D/Q)^\delta,(\mu_D/Q)^\delta,1\bigr),
  \end{aligned}
  \label{eq:log-partner}
\end{equation}
where $\mathsf T_0\equiv\mathsf T_\cap|_{\mu_D=Q}$ has upper-left block
\[
  P_\cap=\begin{pmatrix}C_A&-C_F\\C_F&C_A\end{pmatrix}.
\]
In this basis the measured
matrix element, the nonperturbative matching vector, and the detector counterterm transform as
\begin{equation}
  \bm G_\cap=\bm G\,\mathsf T_\cap^T,
  \qquad
  \bm C_\cap=\mathsf T_\cap^{-T}\bm C,
  \qquad
  Z_\cap=\mathsf T_\cap Z_D\mathsf T_\cap^{-1}.
  \label{eq:regular-basis-transforms}
\end{equation}

\subsection{Two-loop remainder and closure}
\label{subsec:two-loop-ansatz}

All cubic ($\mathcal N^3$) BFKL operators are forbidden by charge conjugation, vanish on two- and
three-parton color-singlet states with odd signature, or collapse onto $D_B$, leaving a quartic
($\mathcal N^4$) operator as the first candidate beyond $(D_q,D_g,D_B)$. The details are given in
Appendix~\ref{app:higher-bfkl}. We test
three-detector closure via Eq.~\eqref{eq:single-product} with a $3\times 3$ matrix
$Z_D=\bm1+Z_D^{(1)}+Z_D^{(2)}+\mathcal O(a^3)$ for both $\mathcal O_f$ and $\mathcal O_g$. After stripping the common Born prefactor $(\nu/Q)^\eta$, we expand
$\bm G=\bm G_0+\bm G_1+\bm G_2+\mathcal O(a^3)$ and replace the bare coupling by $S_\epsilon a$ via
Eq.~\eqref{eq:bare-coupling}, including $a^\ell$ in each $\ell$-loop term $\bm G_\ell^{\rm bare}$ and
$Z^{(\ell)}$. With $\bm G_1=\bm G_1^{\rm bare}-\bm G_0(Z_{\rm src}^{(1)}\bm1+Z_D^{(1)})^T$, moving all
one-loop subdivergences and coupling renormalization to the left-hand side defines the two-loop remainder
\begin{equation}
  \bm R_2
  \equiv\bm G_2^{\rm bare}-\frac{\beta_0a}{\epsilon}\,\bm G_1^{\rm bare}
  -\bm G_1\bigl(Z_{\rm src}^{(1)}\bm1+Z_D^{(1)}\bigr)^T
  -Z_{\rm src}^{(1)}\bm G_0\bigl(Z_D^{(1)}\bigr)^T.
  \label{eq:two-loop-remainder}
\end{equation}
Finiteness of $\bm G_2$ under three-detector closure requires
\begin{equation}
  \operatorname{PP}_{\rm ord}\bm R_2=\bm G_0\bigl(Z_{\rm src}^{(2)}\bm1+Z_D^{(2)}\bigr)^T,
  \label{eq:two-loop-closure}
\end{equation}
with $Z_{\rm src}$ fixed independently by energy flow.

\subsection{Pair-collinear and double-soft counterterm contributions}
\label{subsec:new-ingredients}

Solving Eq.~\eqref{eq:two-loop-closure} across both sources requires two ingredients absent from a
quark-only one-loop analysis: the finite gluon-parent part of the one-loop pair-collinear residue and a
two-loop correlated double-soft $q\bar q$ contribution along $D_{\log}$. Below, $\bm e_q=(1,0,0)^T$,
$\bm e_g=(0,1,0)^T$, and $\bm e_B=(0,0,1)^T$.

\subsubsection{Parent dependence of the one-loop pair-collinear residue}
\label{subsubsec:born-unconstrained}

Because the quark Born vector $\bm G_{q,0}=(1,0,B_0)$ has no gluon component, any shift
$\Delta Z_D^{(\ell)}=\bm u\,\bm e_g^T$ in the $g$ column of $Z_D^{(\ell)}$ annihilates $\bm G_{q,0}$ at
loop $\ell$. On the quark source it enters only at loop $\ell+1$ through $q\to qg$ radiation
($-G_{q,1}^g\bm u^T$), whereas on the gluon source $\bm G_{g,0}=(0,1,B_{g,0})$ it is constrained directly
at loop $\ell$.

This enters through the one-loop pair-collinear pole in the $B$ row of $Z_D^{(1)}$,
\begin{equation}
  Z_D^{(1)} \supset \frac{a}{\delta_B}\,\bm e_B\bigl(\mathcal R_{Bq}\bm e_q^T+\mathcal R_{Bg}\bm e_g^T\bigr),
  \qquad
  \Delta\mathcal R_{Bg}\equiv\mathcal R_{Bg}-\frac{C_A}{C_F}\mathcal R_{Bq}=\mathcal O(\epsilon^0).
  \label{eq:pair-collinear-pole}
\end{equation}
While the leading $1/\epsilon$ soft divergence obeys Casimir scaling~\cite{Chang:2025zib}, the finite
moments of the unregularized $d$-dimensional splitting kernels $p_{ij}(z)$, stripped of color factors,
differ between quark ($q\to qg$) and gluon ($g\to gg$, $g\to q\bar q$) parents,
\begin{equation}
  L_{ij}=\int_0^1\dd z\,[z(1-z)]^{-2\epsilon}\,p_{ij}(z),
  \qquad
  L_{gg}-L_{qg}=-\frac13+\mathcal O(\epsilon),
  \qquad
  L_{q\bar q}=\frac13+\mathcal O(\epsilon),
  \label{eq:pair-moments}
\end{equation}
with the color-octet $g\to q\bar q$ pair contributing $2\bm T_q\cdot\bm T_{\bar q}=C_A-2C_F$. Evaluating
$\mathcal R_{Bg}$ on the one-loop gluon source gives
\begin{equation}
  \Delta\mathcal R_{Bg}
  =\frac{4\pi}{3}\bigl[C_A^2+2T_Fn_f(C_A-2C_F)\bigr]+\mathcal O(\epsilon),
  \label{eq:delta-RBg}
\end{equation}
which enters $Z_D^{(1)}$ as
\begin{equation}
  \Delta Z_D^{(1)}
  =a\,\Delta\mathcal R_{Bg}\Bigl(\frac{1}{\delta_B}+\frac{1}{2\epsilon}\Bigr)\bm e_B\bm e_g^T
  =a\,\Delta\mathcal R_{Bg}\,\frac{\delta}{2\epsilon(\delta-2\epsilon)}\,\bm e_B\bm e_g^T,
  \label{eq:delta-ZD1}
\end{equation}
with $\delta_B=\delta-2\epsilon$. Although $\Delta Z_D^{(1)}$ vanishes at $\delta=0$ in the $(q,g,B)$ basis,
transforming to the regular basis of Eq.~\eqref{eq:log-partner} divides by $\delta$ and leaves a double
pole,
\begin{equation}
  \lim_{\delta\to 0}\mathsf T_\cap\Delta Z_D^{(1)}\mathsf T_\cap^{-1}
  =-\frac{a\,\Delta\mathcal R_{Bg}}{4\epsilon^2(C_A^2+C_F^2)}\,\bm e_{\log}(-C_F,C_A,0),
  \label{eq:delta-ZD1-regular}
\end{equation}
where $\bm e_{\log}=(0,0,1)^T$ in the $(\perp,\parallel,\log)$ basis. Inserting $\Delta Z_D^{(1)}$ into
Eq.~\eqref{eq:two-loop-remainder} cancels all $b$-dependent pair-collinear and $\ln^2 b^2/\epsilon$
subdivergences on the quark source.

\subsubsection{Intersection degeneracy and the correlated soft quark--antiquark pair}
\label{subsubsec:intersection-unconstrained}

Away from the intersection, the quark and gluon Born vectors read
\begin{equation}
  \bm G_{q,0}(\delta)=\bigl(1,0,B_{q,0}(\delta,Qb)\bigr),
  \qquad
  \bm G_{g,0}(\delta)=\bigl(0,1,B_{g,0}(\delta,Qb)\bigr),
  \qquad
  B_{i,0}(\delta,Qb)=b_i+\mathcal O(\delta),
  \label{eq:born-vectors-delta}
\end{equation}
with $b_q=-\kappa_d C_F$, $b_g=-\kappa_d C_A$, and $B_{q,0}\equiv B_0$. Defining $\bm v^T=(b_q,b_g,-1)$,
the intersection degeneracy~\eqref{eq:intersection-degeneracy} implies
\begin{equation}
  \bm G_{i,0}(\delta)\,\bm v=b_i-B_{i,0}(\delta,Qb)=\mathcal O(\delta)
  \;\xrightarrow{\;\delta\to 0\;}\;
  0
  \qquad
  (i=q,g),
  \label{eq:universal-unconstrained-orthogonality}
\end{equation}
Consequently, any rank-one counterterm proportional to $\bm v^T$ annihilates both Born states in the
intersection limit. Determining such a contribution therefore requires keeping $\delta\neq 0$ and imposing
regularity in the intersection basis. Since $\bm v^T\bm D=-\delta\,D_{\log}$ at $\mu_D=Q$, a counterterm
carrying a simple pole in $\delta$ along $\bm v^T$ remains finite in the regular basis. Acting on the
linear-in-$\delta$ projection in Eq.~\eqref{eq:universal-unconstrained-orthogonality}, it produces a finite,
$b$-dependent contribution as $\delta\to 0$,
\begin{equation}
  \begin{aligned}
  \Delta Z_D&=\frac{c}{\delta}\,\bm u\,\bm v^T
  \quad\Longrightarrow\quad
  \Delta Z_D\,\bm D=-c\,\bm u\,D_{\log},\\
  \bm G_{i,0}(\delta)\bigl(\Delta Z_D\bigr)^T&=c\,\frac{b_i-B_{i,0}(\delta,Qb)}{\delta}\,\bm u^T=\mathcal O(\delta^0).
  \end{aligned}
  \label{eq:universal-unconstrained-lift}
\end{equation}

With $Z_{\rm src}$ fixed by energy flow and $\Delta\mathcal R_{Bg}$ included in $Z_D^{(1)}$, the two-loop
quark-source remainder $\bm R_2=(R_q,R_g,R_B)$ still retains $b$-dependent poles in its $q$ and $B$ components,
\begin{equation}
  (R_q,R_g,R_B)\big|_{\rm poles}\supset(H_{q\bar q},0,b_qH_{q\bar q}),
  \quad
  H_{q\bar q}=-2T_Fn_fC_Fa^2L_b\Bigl[\frac{4}{3\epsilon^2}+\frac{56}{9\epsilon}\Bigr],
  \quad
  L_b=2\ln\frac{\mu_D}{\mu_b}.
  \label{eq:soft-pair-leftover}
\end{equation}
Unlike a single soft quark at one loop, a two-loop virtual soft gluon splitting into a correlated soft pair,
$g^*\to q_s\bar q_s$ with small total momentum fraction $u=x_q+x_{\bar q}\ll 1$, separates number- and
energy-weighted measurements at the soft endpoint:
\begin{equation}
  I_N\sim\int_0^1\dd u\,u^{-1-4\epsilon-2\eta-\delta},
  \qquad
  I_E\sim\int_0^1\dd u\,u^{-4\epsilon-2\eta}.
  \label{eq:soft-pair-scaling}
\end{equation}
The number-weighted integral develops a new double-soft spin pole at $\delta+4\epsilon=0$ ($J_L=d-6$),
whereas $I_E$ is soft-finite, so this singularity is absent from $Z_{\rm src}$ and belongs purely to $Z_D$.

Evaluating the double-soft $q\bar q$ region gives
\begin{equation}
  t_{n_f}=\frac{16T_Fn_f\,a^2}{3\kappa_d}\Bigl[\frac1{\epsilon^2}+\frac{14}{3\epsilon}\Bigr]+\mathcal O(\epsilon^0),
  \qquad
  \Delta Z_D^{(2)}=\frac{t_{n_f}}{\delta}\,\bm u\,\bm v^T+\lambda\bm1,
  \label{eq:soft-pair-counterterm-generic}
\end{equation}
with $\bm u=(1,0,b_q)^T$ and the $b$-independent contact term $\lambda=4\pi^2T_Fn_fC_Fa^2/(9\epsilon)$.
By Eq.~\eqref{eq:universal-unconstrained-lift}, this induces a direct mixing $D_q^{\rm bare}\supset-t_{n_f}\,D_{\log}$.
Expanding $\mathcal K_B(\delta,Qb)$ in Eq.~\eqref{eq:cross-sector-kernel} at $\mu_D=\omega=Q$ gives
\begin{equation}
  \begin{aligned}
  B_0(\delta,Qb)
  &=b_q\left[1+\delta\left(-\frac12 L_b+\frac{\psi(1-\epsilon)+\gamma_E}{2}\right)+\mathcal O(\delta^2)\right],\\
  \frac{\psi(1-\epsilon)+\gamma_E}{2}&=-\frac{\zeta_2}{2}\,\epsilon+\mathcal O(\epsilon^2).
  \end{aligned}
  \label{eq:B0-delta-expansion}
\end{equation}
The $\mathcal O(\delta)$ projection along $\bm v$ cancels $1/\delta$ in
Eq.~\eqref{eq:soft-pair-counterterm-generic}: its $b$-independent $\mathcal O(\epsilon)$ piece multiplying
$t_{n_f}\sim 1/\epsilon^2$ is canceled by $\lambda$, while its $b$-dependent pole part reproduces
Eq.~\eqref{eq:soft-pair-leftover} via $t_{n_f}b_q L_b/2=H_{q\bar q}$. In the regular basis,
\begin{equation}
  \mathsf T_\cap\,\Delta Z_D^{(2)}\,\mathsf T_\cap^{-1}
  =\lambda\bm1-t_{n_f}\bigl(C_AE_{\perp\log}+C_FE_{\parallel\log}\bigr),
  \label{eq:soft-pair-counterterm}
\end{equation}
where $E_{ij}$ denotes the matrix unit with $i,j\in\{\perp,\parallel,\log\}$. This counterterm shifts the
$(\perp,\log)$ and $(\parallel,\log)$ mixing channels that enter the $\mathcal O(\alpha_s^{3/2})$
multiplicity trajectories.

\subsection{Two-loop closure and regularity at the intersection}
\label{subsec:closure}

With $Z_{\rm src}$, $\Delta\mathcal R_{Bg}$, and $\Delta Z_D^{(2)}$ included, a single universal $Z_D^{(2)}$
independent of $b$, $\eta$, and $\nu$ solves Eq.~\eqref{eq:two-loop-closure} across both sources
analytically, requiring no quartic BFKL or source--detector counterterm. Aside from the
$\mathcal O(\epsilon^0)$ residues $\zeta_I$ of the intersection pole along $(\kappa_d C_F,\allowbreak\kappa_d C_A,\allowbreak 1)$,
the only unconstrained coefficients are higher-order $B$-column terms, namely $\mathcal O(\epsilon^3)$ residues and
$\mathcal O(\delta^2)$ regular pieces, which enter neither the generator nor the two-loop boundary
function and are set to zero. Expanding the $J_L$-regular remainder about $\delta=0$ through
$\mathcal O(\delta^2)$ fixes all spin poles and intersection coefficients needed below.

The spin-pole structure of $Z_D^{(2)}$ takes the partial-fraction form
\begin{equation}
  Z_D^{(2)}(\delta,\epsilon)
  =\sum_{k=-2}^{2}\sum_{m\ge 1}\frac{\mathsf R_{k,m}^{(2)}(\epsilon)}{(\delta-2k\epsilon)^m}
  +Z_{D,\rm reg}^{(2)}(\delta,\epsilon),
  \label{eq:ZD2-pole-expansion}
\end{equation}
with five poles symmetric about $\delta=0$,
\begin{equation}
  \delta=2k\epsilon,
  \qquad
  J_L=2-d+2k\epsilon=(4k+2)-(k+1)d,
  \qquad
  k\in\{-2,-1,0,1,2\},
  \label{eq:two-loop-pole-positions}
\end{equation}
corresponding to $J_L=d-6$, $-2$, $2-d$, $6-2d$, and $10-3d$. All five obey the shift rule
\begin{equation}
  \Delta\delta=-2\epsilon\,n_{\rm soft}+2\epsilon\,(n_{\rm coll}-1).
  \label{eq:pole-shift-rule}
\end{equation}
The three inner poles already appear at one loop: the single-soft pole at $J_L=-2$ in $gq,gg,gB$,
the intersection at $J_L=2-d$ in all elements, and the pair-collinear pole at $J_L=6-2d$ in $Bq,Bg,BB$.
The two outer poles at $k=\pm 2$ are new at two loops: $J_L=d-6$ arises from the correlated soft
$q\bar q$ pair with $n_{\rm soft}=2$ in $qB$ and $gB$, while $J_L=10-3d$ corresponds to three collinear
partons with $n_{\rm coll}=3$ in $Bq$ and $Bg$. At each computed
order in $\epsilon$ the residues are polynomials in $\pi$, $1/\pi$, $\zeta_3$, $\zeta_5$, and
$L_\kappa\equiv\gamma_E+\ln\pi$ with coefficients rational in $N_c$ and $n_f$. A $J_L=d-6$ pole in the $q$
and $g$ columns starts at $\mathcal O(\epsilon^3)$ and does not enter the generator.
Appendix~\ref{app:two-loop-renormalization} collects $Z_D^{(1)}$, the local parts of $Z_D^{(2)}$, and the
$k=\pm 2$ residues, while the ancillary file contains all residues.

\paragraph{Regularity at the intersection.}
Evaluating $\bm G_\cap$ at $\delta=0$ requires the transformed counterterm to be regular there,
\begin{equation}
  Z_\cap(\delta,\epsilon)
  =\mathsf T_\cap Z_D(\delta,\epsilon)\mathsf T_\cap^{-1}
  =\bm1+a\mathsf K_1+a^2\mathsf K_2+\mathcal O(a^3),
  \qquad
  \operatorname{PP}_{\delta=0}Z_\cap(\delta,\epsilon)=0.
  \label{eq:Zcap-regularity}
\end{equation}
Just as one-loop regularity fixes $J_L$-independent finite counterterms in the $B$ row of $Z_D^{(1)}$, at
two loops, once the coordinate freedom $\zeta_{q,g}$ of Section~\ref{subsec:generator} is fixed, closure
leaves a single simple pole in the logarithmic row,
\begin{equation}
  \operatorname{PP}_{\delta=0}\mathsf K_2=\frac{1}{\delta}\,\bm e_{\log}\,(c_\perp,c_\parallel,0),
  \label{eq:K2-intersection-pole}
\end{equation}
with finite $c_\perp,c_\parallel$ given in Appendix~\ref{app:entries}. Shifting
\begin{equation}
  Z_D^{(2)}\to Z_D^{(2)}-a^2\,\bm e_B\,(m_q,m_g,0),
  \qquad
  (m_q,m_g)=(c_\perp,c_\parallel)\,P_\cap,
  \label{eq:two-loop-completion}
\end{equation}
cancels Eq.~\eqref{eq:K2-intersection-pole} in $\mathsf T_\cap Z_D^{(2)}\mathsf T_\cap^{-1}$
while leaving the $\perp$ and $\parallel$ components unchanged. In $\Gamma^{(2)}$ it shifts only the $\log$
row, which enters the trajectories first at $\mathcal O(\alpha_s^{5/2})$.

\section{Two-loop generator, trajectories, and logarithmic power counting}
\label{sec:two-loop-evolution}

Full expressions for the generators, basis change, and trajectories derived below are collected in
Appendix~\ref{app:entries} and in the ancillary file.

\subsection{The generator through two loops}
\label{subsec:generator}

In the regular intersection basis $\bm D_\cap=\mathsf T_\cap\bm D$ of Eq.~\eqref{eq:log-partner}, the
$(\mu_D/Q)^{\delta}$ scale factors carried by the DGLAP components cancel in the transformed counterterm
\begin{equation}
  Z_\cap=\mathsf T_\cap Z_D\mathsf T_\cap^{-1}
  =\bm1+a(\mu_D)\,\mathsf K_1+a(\mu_D)^2\,\mathsf K_2+\mathcal O(a^3),
  \qquad
  \mathsf K_\ell=\mathsf T_0\,\frac{Z_D^{(\ell)}}{a^\ell}\,\mathsf T_0^{-1},
  \label{eq:regular-counterterm}
\end{equation}
where $\mathsf T_0=\mathsf T_\cap|_{\mu_D=Q}$, so $Z_\cap$ depends on $\mu_D$ only through the running
coupling $a(\mu_D)$. The regular coordinates $\bm D_\cap$ depend on $\mu_D$ explicitly through $\mathsf T_\cap$
and evolve at tree level with the connection
\begin{equation}
  \mathcal J_\cap=\frac{\dd\mathsf T_\cap}{\dd\ln\mu_D}\,\mathsf T_\cap^{-1}
  =\delta\bigl(E_{\perp\perp}+E_{\parallel\parallel}\bigr)+\kappa_d\,E_{\log\parallel},
  \label{eq:connection}
\end{equation}
where $E_{ij}$ is the matrix unit with $i,j\in\{\perp,\parallel,\log\}$. Its limit $\delta\to0$,
$\epsilon\to0$ is the nilpotent tree-level connection $\mathcal J_0=\pi E_{\log\parallel}$. Differentiating
$\bm D_\cap^{\rm bare}=Z_\cap\bm D_\cap$ at fixed bare coupling gives the bare-regulated generator
\begin{equation}
  \Gamma_\cap
  =Z_\cap^{-1}\mathcal J_\cap Z_\cap-Z_\cap^{-1}\frac{\dd Z_\cap}{\dd\ln\mu_D}
  =\mathcal J_\cap+a\Gamma^{(1)}_\epsilon+a^2\Gamma^{(2)}_\epsilon+\mathcal O(a^3).
  \label{eq:generator-def}
\end{equation}
Using $\dd\ln a(\mu_D)/\dd\ln\mu_D=-2\epsilon-2\beta_0a$ from Eq.~\eqref{eq:bare-coupling}, the one- and
two-loop coefficients are
\begin{equation}
  \Gamma^{(1)}_\epsilon=[\mathcal J_\cap,\mathsf K_1]+2\epsilon\,\mathsf K_1,
  \qquad
  \Gamma^{(2)}_\epsilon=[\mathcal J_\cap,\mathsf K_2]+4\epsilon\,\mathsf K_2-\mathsf K_1\Gamma^{(1)}_\epsilon+2\beta_0\mathsf K_1 .
  \label{eq:generator-from-counterterm}
\end{equation}
Here $4\epsilon\,\mathsf K_2$ reflects that $a^2$ scales twice as fast as $a$ in $d$ dimensions,
$-\mathsf K_1\Gamma^{(1)}_\epsilon$ is the iteration of the one-loop counterterm, and $2\beta_0\mathsf K_1$
arises from coupling renormalization, which Eq.~\eqref{eq:two-loop-remainder} subtracts explicitly. The finite
generator is $\Gamma_D=\lim_{\epsilon\to0}\lim_{\delta\to0}\Gamma_\cap$, with the inner limit taken at fixed
$\epsilon$, and $\Gamma^{(1)}$ and $\Gamma^{(2)}$ denote the finite limits of $\Gamma^{(1)}_\epsilon$ and
$\Gamma^{(2)}_\epsilon$.

Finiteness of $\Gamma^{(2)}_\epsilon$ is the renormalization-group form of two-loop closure. The commutator
with $\mathcal J_\cap$ connects different powers of $\epsilon$: through $\kappa_d$ it maps the $\parallel$
row of $\mathsf K_2$ into the $\log$ row and the $\log$ column into the $\parallel$ column, and through
$\delta$ it turns $1/\delta$ poles of $\mathsf K_2$ into finite terms. The familiar relation between double
and single poles therefore holds only for the full combination in $\Gamma^{(2)}_\epsilon$, and $\Gamma^{(2)}$
contains, besides the simple poles of $\mathsf K_2$, the finite part of $[\mathcal J_\cap,\mathsf K_2]$.
Through $\kappa_d=\pi(1-L_\kappa\epsilon+\mathcal O(\epsilon^2))$, this introduces the finite part of the
counterterm and $L_\kappa$ into $\Gamma^{(2)}$. With the counterterm of
Section~\ref{sec:two-loop-renormalization}, including the two-loop gluon column determined on the gluon
source, all poles in $\epsilon$ cancel in every element of $\Gamma^{(1)}_\epsilon$ and
$\Gamma^{(2)}_\epsilon$. Because the counterterms are $\overline{\rm MS}$, $\Gamma_D$ is the
intersection-scheme generator with $a=a(\mu_D)$, and $\bm D_\cap$ are the coordinates defined by this
subtraction, in which all nine elements of $\Gamma^{(1)}$ are nonzero.

\paragraph{Coordinates at the intersection.}
The intersection degeneracy from Section~\ref{subsec:new-ingredients}, along
$-\bm v^T=(\kappa_dC_F,\kappa_dC_A,1)$, leaves the $\epsilon^0$ residue $\zeta_I$ of the $1/\delta$
intersection pole in each row $I\in\{q,g,B\}$ of $Z_D^{(2)}$ unconstrained by pole cancellation alone: it
acts on the quark and gluon Born matrix elements as $\zeta_I\bm e_I(B_0-b_q)/\delta$ and
$\zeta_I\bm e_I[(C_A/C_F)B_0-b_g]/\delta$, neither of which has a pole at $\delta=0$. The linear combination
$\zeta_B+\kappa_d(C_F\zeta_q+C_A\zeta_g)$ is fixed by regularity of the $(\log,\parallel)$ entry of $\Gamma^{(2)}_\epsilon$
and enters no finite component. The same value makes the two-loop boundary function independent of $b$, as
shown in Appendix~\ref{app:boundary-rows}. The remaining two coefficients generate a constant coordinate
redefinition $\bm D\to(1+a^2\mathsf X)\bm D$ with
\begin{equation}
  \mathsf X=-\bigl(C_A\zeta_q-C_F\zeta_g\bigr)E_{\perp\log}-\bigl(C_F\zeta_q+C_A\zeta_g\bigr)E_{\parallel\log},
  \label{eq:coordinate-generator}
\end{equation}
which shifts the generator by $a^2[\mathsf X,\mathcal J_0]$,
\begin{equation}
  \Delta\Gamma^{(2)}_{\perp\parallel}=-\pi\bigl(C_A\zeta_q-C_F\zeta_g\bigr),
  \qquad
  \Delta\Gamma^{(2)}_{\parallel\parallel}=-\Delta\Gamma^{(2)}_{\log\log}=-\pi\bigl(C_F\zeta_q+C_A\zeta_g\bigr),
  \label{eq:coordinate-shift}
\end{equation}
and leaves every other element unchanged. We set $\zeta_q=\zeta_g=0$. The trace combination
$\Gamma^{(2)}_{\parallel\parallel}+\Gamma^{(2)}_{\log\log}$, the eigenvalues, and every physical prediction
are independent of this choice. In these coordinates the counterterm fixed by closure leaves the poles of
Eq.~\eqref{eq:K2-intersection-pole}, and the completion in Eq.~\eqref{eq:two-loop-completion} adds $c_\perp$
and $c_\parallel$ to $\Gamma^{(2)}_{\log\perp}$ and $\Gamma^{(2)}_{\log\parallel}$ and nothing else.
Remaining $\epsilon/\delta$ terms in the $\log$ row are removed by the $\mathcal O(\epsilon)$ residue of the
intersection pole, which contributes only negative powers of $\delta$ and no finite term.

\paragraph{Two-loop structure.}
The upper components of the $\log$ column, which carry the soft quark--antiquark pair and the two-loop
residues of the $B$ column, are
\begin{equation}
  \Gamma^{(2)}_{\perp\log}=-\frac{C_A}{3\pi}\Bigl[32n+C_F\bigl(156+16\pi^2\bigr)\Bigr],
  \qquad
  \Gamma^{(2)}_{\parallel\log}=\frac{1}{3\pi}\Bigl[C_A^2\bigl(156+16\pi^2\bigr)-32nC_F\Bigr],
  \label{eq:B-log-column}
\end{equation}
with $n\equiv2T_Fn_f$. They contain no $b$, $\eta$, $\nu$, or $Q$, and they do not depend on the two-loop
gluon column, which affects only the first two columns. The other seven elements are polynomials in $\pi$,
$\zeta_3$, and $L_\kappa$ with coefficients rational in $N_c$ and $n$. The constant $L_\kappa$ enters only $\Gamma^{(2)}_{\log\parallel}$ and the three
coordinate-dependent elements $\Gamma^{(2)}_{\perp\parallel}$, $\Gamma^{(2)}_{\parallel\parallel}$, and
$\Gamma^{(2)}_{\log\log}$, whereas their invariant sum, $\Gamma^{(1)}$, and all remaining elements contain
only $\pi$ and $\zeta_3$.

\paragraph{Change of coordinates.}
Under $\bm D'=(1+a(\mu_D)F)\bm D$ with a constant matrix $F$, accompanied by $\bm G'=\bm G(1+aF)^T$ and
$\bm C'=(1+aF)^{-T}\bm C$, the generators transform as
\begin{equation}
  \Gamma^{(1)\prime}=\Gamma^{(1)}+[F,\mathcal J_0],
  \qquad
  \Gamma^{(2)\prime}=\Gamma^{(2)}+[F,\Gamma^{(1)}]-[F,\mathcal J_0]\,F-2\beta_0F,
  \label{eq:basis-change}
\end{equation}
where $-2\beta_0F$ comes from the running of $a(\mu_D)$. A constant matrix $F$ defines the basis
$\bm D_H=(1+aF)\bm D_\cap$ in which the one-loop $\log$ row and $(\log,\log)$ entry vanish,
\begin{equation}
  \Gamma^{(1)}_H=
  \begin{pmatrix}
    h_{\perp\perp}&h_{\perp\parallel}&-8C_F/\pi\\
    h_{\parallel\perp}&h_{\parallel\parallel}&8C_A/\pi\\
    0&0&0
  \end{pmatrix},
  \qquad
  \bigl(\Gamma^{(2)}_H\bigr)_{\parallel\log}=\frac{4C_A}{9\pi}\Bigl[\bigl(268-24\pi^2\bigr)C_A-46\,n\Bigr],
  \label{eq:one-loop-generator-H}
\end{equation}
where $h$ is the one-loop DGLAP block at the number point in $(\perp,\parallel)$ coordinates and
$(\Gamma^{(2)}_H)_{\parallel\log}$ combines the two-loop residues, the rotated one-loop $\log$ row, and
$-2\beta_0F_{\parallel\log}=-12\beta_0C_A/\pi$, with $F_{\parallel\log}=6C_A/\pi$.

\subsection{Trajectories as a series in \texorpdfstring{$\sqrt{\alpha_s}$}{sqrt(alpha-s)}}
\label{subsec:trajectories}

Away from the intersection, the generator in the $(\perp,\parallel,\log)$ basis at $d=4$ ($\kappa_d=\pi$)
takes the form
\begin{equation}
  \Gamma_\cap =
  \begin{pmatrix}
    \delta+\Gamma_{\perp\perp} & \Gamma_{\perp\parallel} & \Gamma_{\perp\log} \\
    \Gamma_{\parallel\perp} & \delta+\Gamma_{\parallel\parallel} & \Gamma_{\parallel\log} \\
    \Gamma_{\log\perp} & \pi+\Gamma_{\log\parallel} & \Gamma_{\log\log}
  \end{pmatrix},
  \qquad
  \Gamma_{ij}=\sum_{\ell\ge 1}a^\ell\bigl(\Gamma^{(\ell)}_\cap\bigr)_{ij}.
  \label{eq:generator-off-intersection}
\end{equation}
Writing an eigenvalue as $\delta+\gamma$ and eliminating the $D_\perp$ component by the Schur complement for
$\gamma\neq\Gamma_{\perp\perp}$ yields the all-order self-consistent equation
\begin{equation}
  \gamma = \widetilde\Gamma_{\parallel\parallel}
  + \frac{\widetilde\Gamma_{\parallel\log}\bigl(\pi+\widetilde\Gamma_{\log\parallel}\bigr)}{\delta+\gamma-\widetilde\Gamma_{\log\log}},
  \qquad
  \widetilde\Gamma_{ij}=\Gamma_{ij}+\frac{\Gamma_{i\perp}\Gamma_{\perp j}}{\gamma-\Gamma_{\perp\perp}},
  \label{eq:trajectory-self-consistent}
\end{equation}
with $i,j\in\{\parallel,\log\}$. At fixed $\delta\neq 0$ and $a\to 0$, keeping the leading term
$\widetilde\Gamma_{\parallel\log}=8C_Aa/\pi$ gives Mueller's coherence equation and its small-$a$ Catalan
pole tower,
\begin{equation}
  \gamma(\gamma+\delta)=8C_Aa
  \quad\Longrightarrow\quad
  \gamma=\sum_{k\ge 0}(-1)^k\,\mathrm{Cat}_k\,\frac{(8C_Aa)^{k+1}}{\delta^{2k+1}}.
  \label{eq:mueller-catalan}
\end{equation}
where $\mathrm{Cat}_k=\binom{2k}{k}/(k+1)$ is the $k$th Catalan number. All fixed-order DGLAP $N=1$ poles thus arise from expanding the denominator of
Eq.~\eqref{eq:trajectory-self-consistent} in the regime $\delta^2\gg a$. At the intersection $\delta=0$, the
leading balance is $\gamma^2=\pi\widetilde\Gamma_{\parallel\log}=8C_Aa$, giving $\gamma=\pm\gamma_0$.
Counting relative powers of $a^{1/2}$ in the scaling regime $\delta\sim\gamma\sim\sqrt{a}$ organizes the
matrix elements by their logarithmic order and shows that elements in the $\perp$ row enter $\lambda_\pm$
only paired with $(\parallel,\perp)$ or $(\log,\perp)$ elements, shifting $\lambda_\pm$ at least one power
of $\sqrt{a}$ later than their own order.

Because $\mathcal J_0$ is nilpotent, the eigenvalues of $\Gamma_D=\mathcal J_0+a\Gamma^{(1)}+a^2\Gamma^{(2)}$
are series in $t\equiv\sqrt{a}$. Rescaling the $\log$ component by $t^{-1}$ removes the nilpotency and
exposes an exact $\mathbb Z_2$ parity symmetry,
\begin{equation}
  \begin{aligned}
  \operatorname{diag}(1,1,t)\,\Gamma_D\,\operatorname{diag}(1,1,t^{-1})&=t\,\mathsf N(t),
  \\
  \operatorname{diag}(1,1,-1)\,\mathsf N(t)\,\operatorname{diag}(1,1,-1)&=-\mathsf N(-t),
  \end{aligned}
  \label{eq:rescaled-generator}
\end{equation}
with $\mathsf N(t)$ regular at $t=0$. At $t=0$ only $\Gamma^{(1)}_{\perp\log}$, $\Gamma^{(1)}_{\parallel\log}$,
and the connection survive, giving the distinct eigenvalues $\pm\varpi$ and $0$ with
$\varpi^2=\pi\Gamma^{(1)}_{\parallel\log}=8C_A$. The eigenvalues of $\Gamma_D$ therefore follow from
nondegenerate perturbation theory in $t$. Because odd powers of $t$ in $\mathsf N(t)$ occupy the upper block
and the $(\log,\log)$ element while even powers occupy the $\log$ row and column, the parity relation in
Eq.~\eqref{eq:rescaled-generator} guarantees that half-integer powers of $\alpha_s$ enter $\lambda_+$ and
$\lambda_-$ with opposite signs, integer powers enter with the same sign, and $\lambda_\perp$ is a pure
series in $\alpha_s$,
\begin{equation}
  \lambda_\pm=\pm\gamma_0+r_s\alpha_s\pm\omega_{3/2}\,\alpha_s^{3/2}+r_s^{(2)}\alpha_s^2+\mathcal O(\alpha_s^{5/2}),
  \qquad
  \lambda_\perp=r_\perp\alpha_s+r_\perp^{(2)}\alpha_s^2+\mathcal O(\alpha_s^3),
  \label{eq:two-loop-trajectories}
\end{equation}
where the one-loop coefficients $\gamma_0=\sqrt{2C_A\alpha_s/\pi}$, $r_\perp=4C_Fn_fT_F/(3\pi C_A)$, and
$r_s=[11C_A^2+4(C_A-2C_F)n_fT_F]/(12\pi C_A)$ reproduce Ref.~\cite{Chang:2025zib}. The coefficient of
$\alpha_s^{3/2}$ is
\begin{equation}
  \omega_{3/2}=\frac{\mathcal W}{32\sqrt{2C_A}\,\pi^{3/2}},
  \qquad
  \mathcal W=\pi\Gamma^{(2)}_{\parallel\log}+\Gamma^{(1)}_{\parallel\log}\Gamma^{(1)\prime}_{\log\parallel}
  +\Gamma^{(1)\prime}_{\perp\parallel}\Gamma^{(1)}_{\parallel\perp}
  +\tfrac14\bigl(\Gamma^{(1)\prime}_{\parallel\parallel}-\Gamma^{(1)}_{\log\log}\bigr)^2,
  \label{eq:omega-three-halves}
\end{equation}
where primes denote matrix elements in the coordinates
$(D_\perp+\tfrac{C_F}{C_A}D_\parallel,D_\parallel,D_{\log})$, with
$D_\perp+\tfrac{C_F}{C_A}D_\parallel=\tfrac{C_A^2+C_F^2}{C_A}D_q$, which eliminate $\Gamma^{(1)}_{\perp\log}$
without changing the eigenvalues, giving
\begin{equation}
  \begin{gathered}
    \Gamma^{(1)\prime}_{\parallel\parallel}=\Gamma^{(1)}_{\parallel\parallel}-\frac{C_F}{C_A}\Gamma^{(1)}_{\parallel\perp},
    \qquad
    \Gamma^{(1)\prime}_{\log\parallel}=\Gamma^{(1)}_{\log\parallel}-\frac{C_F}{C_A}\Gamma^{(1)}_{\log\perp},
    \\
    \Gamma^{(1)\prime}_{\perp\parallel}=\Gamma^{(1)}_{\perp\parallel}
    -\frac{C_F}{C_A}\bigl(\Gamma^{(1)}_{\perp\perp}-\Gamma^{(1)}_{\parallel\parallel}\bigr)
    -\frac{C_F^2}{C_A^2}\Gamma^{(1)}_{\parallel\perp}.
  \end{gathered}
  \label{eq:adapted-entries}
\end{equation}
Only one two-loop element, $\Gamma^{(2)}_{\parallel\log}$, enters at this order. Denoting the value of
$\mathcal W$ in the $\bm D_\cap$ coordinates by $\mathcal W_\cap$, for SU$(N_c)$ with $n\equiv 2T_Fn_f$ we obtain
\begin{equation}
  \begin{aligned}
  \mathcal W_\cap={}&\frac{1}{9C_A^2}\Bigl[(1589-96\pi^2)C_A^4-212\,nC_A^3-56\,nC_FC_A^2
  \\
  &+4n^2C_A^2+16n^2C_FC_A-48n^2C_F^2\Bigr].
  \end{aligned}
  \label{eq:W}
\end{equation}
At order $\alpha_s^2$, $\lambda_\pm$ depends on $\Gamma^{(2)}_{\perp\log}$, $\Gamma^{(2)}_{\parallel\perp}$,
$\Gamma^{(2)}_{\parallel\log}$, and $\Gamma^{(2)}_{\parallel\parallel}+\Gamma^{(2)}_{\log\log}$, while
$\lambda_\perp$ depends on $\Gamma^{(2)}_{\perp\perp}$, $\Gamma^{(2)}_{\perp\log}$,
$\Gamma^{(2)}_{\parallel\perp}$, and $\Gamma^{(2)}_{\parallel\log}$. Neither depends on
$\Gamma^{(2)}_{\perp\parallel}$ or on the $\log$ row of $\Gamma^{(2)}$, so both coefficients are independent
of $\zeta_q$, $\zeta_g$, and the completion in Eq.~\eqref{eq:two-loop-completion}, and contain no $L_\kappa$.
A three-loop term enters $\lambda_\pm$
first at order $\alpha_s^{5/2}$, through the $(\parallel,\log)$ position, and $\lambda_\perp$ at order
$\alpha_s^3$.

Beyond order $\alpha_s$, the running-coupling term $-2\beta_0F$ in Eq.~\eqref{eq:basis-change} shifts the
instantaneous eigenvalues, compensated in observables by the boundary shift $a\bm G_0 F^T$, shifting
$\mathcal W$ by $-2\pi\beta_0F_{\parallel\log}$. Denoting its value in $\bm D_H$ by $\mathcal W_H$,
$F_{\parallel\log}=6C_A/\pi$ gives $\mathcal W_H=\mathcal W_\cap-12C_A\beta_0$,
\begin{equation}
  \begin{aligned}
  \mathcal W_H={}&\frac{1}{9C_A^2}\Bigl[(1193-96\pi^2)C_A^4-140\,nC_A^3-56\,nC_FC_A^2
  \\
  &+4n^2C_A^2+16n^2C_FC_A-48n^2C_F^2\Bigr].
  \end{aligned}
  \label{eq:W-H}
\end{equation}
In $\bm D_H$, the growing eigenvalue
$-\lambda_-=\gamma_0-r_s\alpha_s+\omega_{3/2}\alpha_s^{3/2}+\dots$ agrees with the first moment
of $\overline{\rm MS}$ timelike evolution, $2[P_{gg}+(C_F/C_A)P_{gq}]_{N=1}$ in Eq.~(3.7) of
Ref.~\cite{Kom:2012hd}, through $\mathcal O(\alpha_s^{3/2})$ for general SU$(N_c)$ and $n_f$, confirming
both the two-loop $\log$ column (including the soft $q\bar q$ pair) and the one-loop $\log$ row.
The coordinate-independent comparison through $\mathcal O(\alpha_s^2)$ is carried out in
Section~\ref{sec:growth}.

\subsection{Logarithmic power counting and N\texorpdfstring{$^3$}{3}LL evolution}
\label{subsec:grade}

The detector evolution has no Sudakov double logarithm, and its tree-level connection maps $D_\parallel$ into
$D_{\log}$ without a power of $a$. Its logarithms are therefore counted in the scaling regime
$\sqrt{a}\,L_D=\mathcal O(1)$, where $\gamma_0 L_D=\mathcal O(1)$. In the rescaled coordinates
$(a^{-1/2}D_\perp,\allowbreak a^{-1/2}D_\parallel,\allowbreak D_{\log})$, a monomial $a^nL_D^m$ in the
$(i,j)$ element of the evolution operator scales as $a^{k/2}(\sqrt{a}\,L_D)^m$, defining the logarithmic order
\begin{equation}
  k=2n-m+w_j-w_i,
  \qquad
  (w_\perp,w_\parallel,w_{\log})=(1,1,0).
  \label{eq:detector-grade}
\end{equation}
These orders add along the Dyson series, and a single insertion of a generator term $a^nE_{ij}$ contributes
at order $2n-1+w_j-w_i$, and resummation at N$^k$LL retains all contributions through order $k$ in $\sqrt{a}$.
In general intersection coordinates, $\Gamma_D=\mathcal J_0+a\Gamma^{(1)}+a^2\Gamma^{(2)}$ splits by
logarithmic order into LL ($\Gamma^{[0]}$), NLL ($\Gamma^{[1]}$), NNLL ($\Gamma^{[2]}$), and N$^3$LL
($\Gamma^{[3]}$), with
\begin{equation}
  \begin{gathered}
    \Gamma^{[0]}=\mathcal J_0+\frac{8a}{\pi}\bigl(C_AE_{\parallel\log}-C_FE_{\perp\log}\bigr),
    \qquad
    \Gamma^{[1]}=a\Bigl(\Gamma^{(1)}\big|_{\perp\parallel}+\Gamma^{(1)}_{\log\log}E_{\log\log}\Bigr),
    \\
    \Gamma^{[2]}=a\bigl(\Gamma^{(1)}_{\log\perp}E_{\log\perp}+\Gamma^{(1)}_{\log\parallel}E_{\log\parallel}\bigr)
    +a^2\bigl(\Gamma^{(2)}_{\perp\log}E_{\perp\log}+\Gamma^{(2)}_{\parallel\log}E_{\parallel\log}\bigr),
    \\
    \Gamma^{[3]}=a^2\Bigl(\Gamma^{(2)}\big|_{\perp\parallel}+\Gamma^{(2)}_{\log\log}E_{\log\log}\Bigr).
  \end{gathered}
  \label{eq:generator-grades}
\end{equation}
For $L_D\sim\alpha_s^{-1/2}$, this matches the trajectory expansion, with $\gamma_0 L_D$ at LL, $r_s$ and $r_\perp$
at NLL, $\omega_{3/2}$ at NNLL, and $\alpha_s^2$ terms at N$^3$LL. Since a relative error $\delta a/a$ shifts
the LL exponent $\gamma_0 L_D=\mathcal O(1)$ by the same amount, NNLL and N$^3$LL require two-loop running.
In the $\bm D_H$ basis of Eq.~\eqref{eq:one-loop-generator-H}, where the one-loop $\log$ row and
$(\log,\log)$ element vanish, $\Gamma^{[1]}$ reduces to $ah$ and $\Gamma^{[2]}$ reduces to the two-loop
$\log$ column alone. The
evolution operator $\bm D(\mu)=U_D(\mu,\mu_0)\bm D(\mu_0)$ is expanded in the same powers of $\sqrt{a}$,
$U_D=\sum_{k\ge 0}U^{[k]}$, satisfying
\begin{equation}
  \frac{\dd U^{[k]}(\mu,\mu_0)}{\dd\ln\mu}=\sum_{j=0}^{k}\Gamma^{[j]}(\mu)\,U^{[k-j]}(\mu,\mu_0),
  \quad
  U^{[0]}(\mu_0,\mu_0)=\bm1,
  \quad
  U^{[k>0]}(\mu_0,\mu_0)=0 .
  \label{eq:graded-transport}
\end{equation}
Inverses and products across flavor thresholds are truncated consistently, and the two-loop generator with
two-loop running completes N$^3$LL evolution. When $aL_D$ is not small, as in high-$p_T$ jets, linearizing
the NLL damping in the truncated Dyson series can spoil positivity. One may instead exponentiate the
truncated generator,
\begin{equation}
  U_D^{[0..k]}(\mu,\mu_0)
  = \mathcal P\exp\biggl[\int_{\mu_0}^{\mu}\frac{\dd\bar\mu}{\bar\mu}\sum_{j=0}^{k}\Gamma^{[j]}(\bar\mu)\biggr],
  \qquad
  M_{n_f'\leftarrow n_f}=\bigl(\bm1+aF_{n_f'}\bigr)\bigl(\bm1+aF_{n_f}\bigr)^{-1},
  \label{eq:path-ordered-transport}
\end{equation}
which agrees with Eq.~\eqref{eq:graded-transport} to all controlled orders while preserving positivity and
exact threshold invertibility, with $M_{n_f'\leftarrow n_f}=\bm1$ in $\bm D_\cap$.

At N$^3$LL, $\Gamma^{[3]}$ splits into a coordinate-invariant part $\mathsf R$, built from
$\Gamma^{(2)}_{\perp\perp}$, $\Gamma^{(2)}_{\parallel\perp}$, and
$\Gamma^{(2)}_{\parallel\parallel}+\Gamma^{(2)}_{\log\log}$, and an endpoint coordinate shift,
\begin{equation}
  \Gamma^{[3]}=a^2\bigl([\mathsf X_3,\mathcal J_0]+\mathsf R\bigr),
  \qquad
  \mathsf X_3=\frac1\pi\Bigl(\Gamma^{(2)}_{\perp\parallel}E_{\perp\log}+\Gamma^{(2)}_{\parallel\parallel}E_{\parallel\log}\Bigr),
  \label{eq:grade-three-split}
\end{equation}
where $[\mathsf X_3,\mathcal J_0]$ cancels between the boundary function and $\bm C(\mu_0)$.

\section{Connection to timelike evolution and physical multiplicity scaling}
\label{sec:growth}

\subsection{Conversion to fixed-\texorpdfstring{$N$}{N} \texorpdfstring{$\overline{\rm MS}$}{MS-bar} evolution}
\label{subsec:fixed-n-conversion}

In $d=4-2\epsilon$ dimensions, the intersection scheme and fixed-$N$ $\overline{\rm MS}$ evolution of
fragmentation functions take the limits $\delta\to0$ and $\epsilon\to0$ in opposite orders. Since the
DGLAP detectors weight partons by $\xi^{-\delta}$ with $\delta=J_L-(2-d)=1-N$, fixed-$N$
$\overline{\rm MS}$ holds $\delta\neq0$ fixed, subtracts only pure $1/\epsilon$ poles and expands around
$\delta=0$ afterward, whereas the intersection scheme expands around $\delta=0$ at fixed $\epsilon$ before
subtracting poles so that $\Gamma_D$ is regular at $\delta=0$. Because the two limits do not commute on
the analytic spin poles at $\delta\sim\epsilon$, relating the two schemes requires both a change of basis
and a finite renormalization at fixed $\delta\neq0$.

Restoring the scale factors on the flavor basis via $\mathsf S=\operatorname{diag}((\mu_D/Q)^\delta,(\mu_D/Q)^\delta,1)$, we write the
intersection-scheme counterterm and tree-level connection in this basis as
\begin{equation}
  \widehat Z=\bm1+a\mathsf M_1+a^2\mathsf M_2+\mathcal O(a^3),
  \qquad
  \mathsf M_\ell=\mathsf T_0^{-1}\mathsf K_\ell\mathsf T_0=\frac{Z_D^{(\ell)}}{a^\ell},
  \label{eq:restored-counterterm}
\end{equation}
\begin{equation}
  \widehat{\mathcal J}\equiv(\mu_D\partial_{\mu_D}\mathsf S)\,\mathsf S^{-1}=\operatorname{diag}(\delta,\delta,0),
  \qquad
  \mathcal J_\cap=\mathsf T_0\,\widehat{\mathcal J}\,\mathsf T_0^{-1},
  \qquad
  \widehat\Gamma_D=\mathsf T_0^{-1}\Gamma_\cap\mathsf T_0,
  \label{eq:fixed-n-connection}
\end{equation}
with $\mathsf T_0$ of Eq.~\eqref{eq:regular-counterterm}, expanding $\widehat\Gamma_D=\widehat{\mathcal J}+\sum_{\ell\ge 1}a^\ell\widehat\Gamma^{(\ell)}$.
At fixed $\delta\neq0$, the analytic spin poles of $\mathsf M_1$ and $\mathsf M_2$ at $\delta=2k\epsilon$
are regular in $\epsilon$, while the negative powers of $\epsilon$ in their residues and the remainder
regular in $J_L$ generate pure dimensional poles. Thus $\widehat Z$ factorizes uniquely into pure
$1/\epsilon$ poles $Z_{\overline{\rm MS}}$ and a finite conversion matrix
$\bm\Xi=\bm1+\sum_{n\ge 1}a^n\bm\Xi_n$,
\begin{equation}
  \widehat Z=Z_{\overline{\rm MS}}\,\bm\Xi,
  \qquad
  \bm\Xi_1=[\mathsf M_1]_{\epsilon^0},
  \qquad
  \bm\Xi_2=[\mathsf M_2]_{\epsilon^0}-[\mathsf M_1]_{\epsilon^{-1}}[\mathsf M_1]_{\epsilon^{1}},
  \label{eq:fixed-n-split}
\end{equation}
where $[\,\cdot\,]_{\epsilon^k}$ denotes the coefficient of $\epsilon^k$ at fixed $\delta\neq0$. At one
loop the pure dimensional pole commutes with the tree-level connection,
\begin{equation}
  \bigl[\widehat{\mathcal J},\,[\mathsf M_1]_{\epsilon^{-1}}\bigr]=0,
  \label{eq:fixed-n-decoupling}
\end{equation}
so $[\mathsf M_1]_{\epsilon^{-1}}$ has no elements connecting $(q,g)$ with $B$. At fixed $N$, the quark
and gluon DGLAP detectors therefore decouple from $D_B$ and renormalize among themselves in
$\overline{\rm MS}$, while all mixing between DGLAP and BFKL detectors is absorbed into the finite
conversion $\bm\Xi$.

The fixed-$N$ $\overline{\rm MS}$ detector multiplet is $\bm\Xi\,\mathsf S\bm D$, whose generator obeys the
master conversion formula
\begin{equation}
  \Gamma_{\overline{\rm MS}}=\bm\Xi\,\widehat\Gamma_D\,\bm\Xi^{-1}+(\mu_D\partial_{\mu_D}\bm\Xi)\,\bm\Xi^{-1},
  \qquad
  \mu_D\frac{\dd a}{\dd\mu_D}=-2\beta_0a^2-2\beta_1a^3+\mathcal O(a^4).
  \label{eq:fixed-n-generator}
\end{equation}
Because $\widehat{\mathcal J}|_{qg}=\delta\bm1_2$ commutes with $\bm\Xi_n$ on the $(q,g)$ block,
$\bm\Xi_3$ drops out of $\Gamma^{(3)}_{\overline{\rm MS}}|_{qg}$. In $d=4$ ($\kappa_d=\pi$), the
intersection generator $\Gamma^{(\ell)}$ is regular at $\delta=0$, so every $1/\delta$ pole in
$\Gamma_{\overline{\rm MS}}|_{qg}$ originates from $\bm\Xi$ and from the rank-one flavor-basis
contribution $(\pi/\delta)\,\bm\vartheta^{(\ell)}(C_F,C_A)$, where $\bm\vartheta^{(\ell)}\equiv P_\cap^{-1}\Gamma^{(\ell)}_{\cdot\log}$ has components $(\vartheta^{(\ell)}_q,\vartheta^{(\ell)}_g)$.
The explicit order-by-order expansion of Eq.~\eqref{eq:fixed-n-generator} through three loops and the
four-dimensional block decomposition of $\widehat\Gamma^{(\ell)}$ are collected in
Appendix~\ref{app:fixed-n-expansion}.

\subsection{Comparison with known anomalous dimensions}
\label{subsec:fixed-n-checks}

On the $(q,g)$ block, the fixed-$N$ $\overline{\rm MS}$ generator is minus twice the singlet timelike
anomalous dimension matrix,
\begin{equation}
  \Gamma_{\overline{\rm MS}}\big|_{qg}=-2\begin{pmatrix}P_{qq}&P_{qg}\\P_{gq}&P_{gg}\end{pmatrix}_{N=1-\delta},
  \qquad
  \bm P=a\bm P^{(0)}+a^2\bm P^{(1)}+a^3\bm P^{(2)}+\mathcal O(a^4),
  \label{eq:fixed-n-timelike}
\end{equation}
where $P_{gq}$ denotes the $q\to g$ kernel, $P_{qg}$ denotes the $g\to q$ kernel including $2n_f$, and
$P_{qq}$ is the quark singlet kernel.

At one loop, $\Gamma^{(1)}_{\overline{\rm MS}}|_{qg}$ reproduces the LO timelike anomalous dimensions. At two loops, Eq.~\eqref{eq:fixed-n-generator-orders} combines
$\Gamma^{(2)}$ at the intersection with its off-intersection $\delta$ expansion, namely the
$(\perp,\parallel)$ block through $\delta^1$ and the $\log$ column through $\delta^2$. It reproduces the
Laurent expansion of the NLO timelike anomalous dimensions~\cite{Curci:1980uw,Furmanski:1980cm} term by term
from $\delta^{-3}$ through $\delta^1$, with complete cancellation of the scheme constant $L_\kappa$ and the
free intersection directions $\zeta_q$ and $\zeta_g$.

At three loops, the poles $\delta^{-5}$, $\delta^{-4}$, $\delta^{-3}$, and $\delta^{-2}$ of
$\Gamma^{(3)}_{\overline{\rm MS}}|_{qg}$ depend only on the one- and two-loop inputs $\widehat\Gamma^{(1)}$,
$\widehat\Gamma^{(2)}$, $\bm\Xi_1$, and $\bm\Xi_2$. They reproduce the $x^{-1}\ln^k x$ ($k=4,3,2,1$) terms
of the NNLO timelike splitting functions~\cite{Mitov:2006ic,Moch:2007tx,Almasy:2011eq,Chen:2020uvt}
exactly for general SU$(N_c)$ and $n_f$. The poles $k=4,3,2$ correspond to the LL, NLL, and NNLL
small-$x$ logarithmic towers, while $k=1$ lies beyond NNLL resummation and is sensitive to
$\Gamma^{(2)}_{\log\log}$ through the $(g,B)$ spin pole of $\bm\Xi_1$, which behaves as $8/(\pi\delta^2)+\mathcal O(\delta^{-1})$.

At order $\delta^{-1}$, the three-loop intersection generator enters for the first time, exclusively
through the rank-one $\log$-column term in Eq.~\eqref{eq:fixed-n-qg-block}, alongside the two-loop $\log$
row multiplied by the $(g,B)$ entry of $\bm\Xi_1$,
\begin{equation}
  \bigl[\Gamma^{(3)}_{\overline{\rm MS}}\big|_{qg}\bigr]_{\delta^{-1}}
  =\mathsf R_{1,2}+\pi\,\bm\vartheta^{(3)}(C_F,C_A)+\frac{8}{\pi}\begin{pmatrix}0\\1\end{pmatrix}\Gamma^{(2)}_{\log\cdot}P_\cap,
  \label{eq:fixed-n-three-loop-pole}
\end{equation}
where $\mathsf R_{1,2}$ collects all remaining one- and two-loop terms in Eq.~\eqref{eq:fixed-n-generator-orders}.
Since $\Gamma^{(2)}_{\log\cdot}P_\cap$ combines $\Gamma^{(2)}_{\log\perp}$ and $\Gamma^{(2)}_{\log\parallel}$ with $(C_A,-C_F)$ and $(C_F,C_A)$ respectively,
comparing the quark and gluon columns of Eq.~\eqref{eq:fixed-n-three-loop-pole} against the $x^{-1}$ terms
of $\bm P^{(2)}$~\cite{Chen:2020uvt} independently verifies $\Gamma^{(2)}_{\log\perp}$ and relates
$\vartheta^{(3)}_q$ and the coordinate-invariant combination
$\vartheta^{(3)}_g+(8/\pi^2)\Gamma^{(2)}_{\log\parallel}$ directly to the NNLO timelike splitting
functions.

\paragraph{Anomalous dimension of the BFKL detector.}
Since $D_B$ decouples from $(D_q,D_g)$ at fixed $\delta\neq0$, the diagonal element
$\Gamma_{\overline{\rm MS}}|_{BB}$ is the anomalous dimension of the BFKL detector away from the intersection.
At one loop it equals $2\gamma_{\rm BFKL}(\delta-2)$, with $\gamma_{\rm BFKL}$ of Eq.~\eqref{eq:one-loop-bfkl}. At two
loops, the $\log\log$ element of $\Gamma^{(2)}$ through $\delta^1$ and its $\log$ column through $\delta^2$ give
\begin{equation}
  \begin{aligned}
    \Gamma^{(2)}_{\overline{\rm MS}}\big|_{BB}
    ={}&\frac{64N_c^2}{\delta^3}+\frac{176N_c^3+32n}{3N_c\,\delta^2}+\frac{8n(10N_c^2+13)}{9N_c\,\delta}
    \\
    &+\frac{2N_c^3(790-33\pi^2-324\zeta_3)+4n(71-3\pi^2)}{27N_c}+\mathcal O(\delta),
  \end{aligned}
  \label{eq:fixed-n-bb-laurent}
\end{equation}
which is free of $L_\kappa$, $\zeta_q$, and $\zeta_g$. Reference~\cite{Chen:2026rgc} obtained the two-loop
BFKL anomalous dimension $\Gamma^{(2)}_{\rm BFKL}(J_L)$ independently from angular color correlations in
$\gamma^*\to X$ in QCD, subtracting poles at fixed $J_L$ rather than fixed $\delta$. Since
$J_L=\delta-2+2\epsilon$, the one-loop pole leaves a finite shift $2a\,\dd\gamma_{\rm BFKL}/\dd J_L$ whose
running relates the two schemes by
\begin{equation}
  \Gamma^{(2)}_{\overline{\rm MS}}\big|_{BB}
  =\Bigl[\Gamma^{(2)}_{\rm BFKL}-4\beta_0\frac{\dd\gamma_{\rm BFKL}}{\dd J_L}\Bigr]_{J_L=\delta-2},
  \label{eq:fixed-n-bfkl-conversion}
\end{equation}
where $\Gamma^{(2)}_{\rm BFKL}(J_L)$ denotes the coefficient of $a^2$ in the anomalous dimension of
Ref.~\cite{Chen:2026rgc}. The expansion of the right-hand side agrees with Eq.~\eqref{eq:fixed-n-bb-laurent} exactly for
general $N_c$ and $n_f$, and the coefficients of $\delta^1$ agree as well. Since $\Gamma^{(2)}_{\log\log}$ is absent from the
two-loop $(q,g)$ block, this comparison confirms it at two loops.

\subsection{Coordinate-independent scaling laws through order \texorpdfstring{$\alpha_s^2$}{alpha-s squared}}
\label{subsec:growth-laws}

At $\delta=0$, the $\alpha_s^2$ trajectory coefficients enter at N$^3$LL and depend on the detector
coordinates. The simplest coordinate-independent observables sensitive to N$^3$LL are the logarithmic
derivatives of the mean multiplicities of color-singlet sources, the quark current $I$ ($\gamma^*\to q\bar q$)
and a scalar $\phi$ coupled to $G^a_{\mu\nu}G^{a\,\mu\nu}$ ($\phi\to gg$), together with the first moment of the
$\overline{\rm MS}$ timelike fragmentation functions on their growing branch~\cite{Kom:2012hd},
\begin{equation}
  \Lambda_I=\frac{\dd\ln\langle n\rangle_I}{\dd\ln Q},
  \qquad
  \Lambda_\phi=\frac{\dd\ln\langle n\rangle_\phi}{\dd\ln Q},
  \qquad
  \Lambda_{\overline{\rm MS}}=2\Bigl[P_{gg}+\frac{C_F}{C_A}P_{gq}\Bigr]_{N=1},
  \label{eq:scaling-laws}
\end{equation}
where $\langle n\rangle_S=\bm H_S(a)\cdot\bm C(Q)$ is the mean hadron multiplicity normalized to the total
rate of source $S$ and the factor $2$ converts $\dd/\dd\ln Q^2$ into $\dd/\dd\ln Q$. Expanding on the
growing branch in $t\equiv\sqrt{a(Q)}$ through order $a^2$ combines our two-loop generator with the
one-loop color-singlet source functions of Appendix~\ref{app:singlet-sources}, using the growing-branch
recursion detailed in Appendix~\ref{app:scaling-details}. All three are
coordinate-invariant and free of $L_\kappa$.

\paragraph{Order $\alpha_s^2$ coefficients and external checks.}
For SU$(3)$, our two-loop generator yields the analytic order-$a^2$ coefficients
\begin{align}
  [\Lambda_I]_{a^2}&=-\frac{46115}{192}+\frac{110}{3}\zeta_2+108\zeta_3
  +\Bigl(-\frac{90125}{2592}+\frac{1540}{81}\zeta_2\Bigr)n_f
  +\frac{105535}{34992}n_f^2-\frac{8375}{472392}n_f^3,
  \nonumber\\
  [\Lambda_\phi]_{a^2}&=-\frac{117571}{192}+330\zeta_2+108\zeta_3
  +\Bigl(\frac{33635}{2592}+\frac{100}{81}\zeta_2\Bigr)n_f
  +\frac{14965}{11664}n_f^2-\frac{2471}{472392}n_f^3,
  \nonumber\\
  [\Lambda_{\overline{\rm MS}}]_{a^2}&=-210+66\zeta_2+108\zeta_3+\Bigl(\frac{46}{81}+\frac{1396}{81}\zeta_2\Bigr)n_f
  +\frac{1616}{2187}n_f^2-\frac{256}{59049}n_f^3.
  \label{eq:growth-a2}
\end{align}

Through order $a^{3/2}$, $\Lambda_{\overline{\rm MS}}$ agrees with Eq.~(3.7) of
Ref.~\cite{Kom:2012hd}. At order $a^2$, our SU$(N_c)$ result with $T_F=1/2$ fixes the full color
structure of the $\mathcal O(a^2)$ coefficient of $\Lambda_{\overline{\rm MS}}$,
\begin{equation}
  \begin{aligned}
    \relax[\Lambda_{\overline{\rm MS}}]_{a^2}
    ={}&2C_A^2\Bigl(-\frac{35}{3}+\frac{11}{3}\zeta_2+6\zeta_3\Bigr)
    +2C_An_f\Bigl(-\frac{11}{9}+\frac{10}{3}\zeta_2\Bigr)
    \\
    &+\frac{8C_Fn_f}{27C_A}\bigl[(4+9\zeta_2)C_A+36(1-\zeta_2)C_F\bigr]
    \\
    &+\frac{4C_F(13C_A-4C_F)}{27C_A^2}\,n_f^2
    -\frac{16C_F^2(C_A-2C_F)}{27C_A^4}\,n_f^3.
  \end{aligned}
  \label{eq:growth-msbar-color}
\end{equation}
At $C_F=0$ only the first line survives and reproduces Eq.~(6.7) of Ref.~\cite{Kom:2012hd}, including the absence of $n_f^2$ and $n_f^3$ terms, while the
second and third lines provide the new terms proportional to $C_F$. Independently, the common growth
cancels in the source difference,
\begin{equation}
  [\Lambda_\phi-\Lambda_I]_{a^2}
  =-2\beta_0\Bigl[\tilde b_\phi-\tilde b_I-\bigl(\sigma^{(1)}_\phi-\sigma^{(1)}_I\bigr)-\frac{k_\phi^2-k_I^2}{2}\Bigr],
  \label{eq:growth-source-difference}
\end{equation}
where $\sigma^{(1)}_{I,\phi}$ are the one-loop total-rate corrections and $k_{I,\phi}$, $\tilde b_{I,\phi}$ are
the growing-branch coefficient-function parameters of Ref.~\cite{Kom:2012hd}. Eq.~\eqref{eq:growth-source-difference} matches the difference of
Eq.~\eqref{eq:growth-a2}.
Two further checks, the $\mathcal N=1$ supersymmetric color limit $C_F=C_A=2T_Fn_f$ and the
slow-branch evolution, are verified in Appendix~\ref{app:scaling-details}.

\paragraph{Size of the N\texorpdfstring{$^3$}{3}LL corrections.}
\begin{figure}[t]
  \centering
  \includegraphics[width=\textwidth]{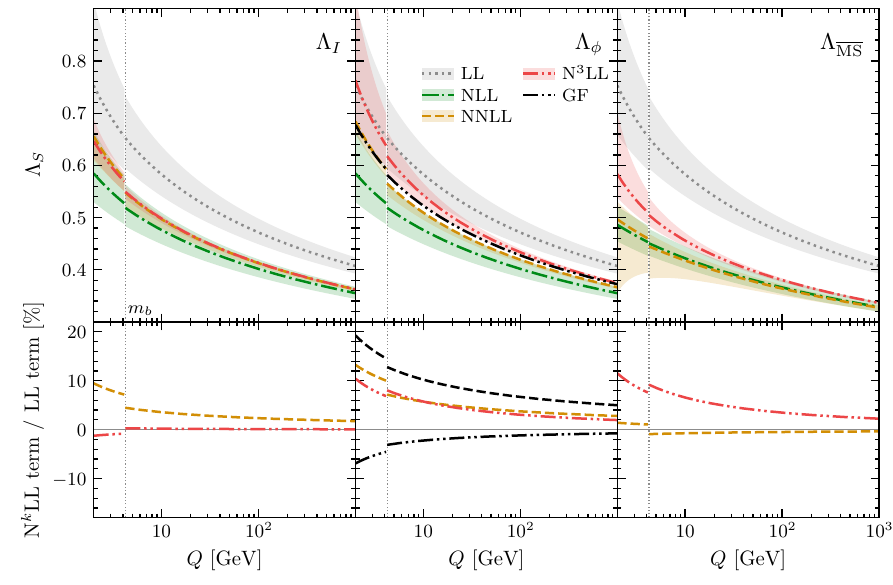}
  \caption{Upper row: the scaling laws~\eqref{eq:scaling-laws} truncated from LL through
  N$^3$LL as functions of $Q$ for SU$(3)$, with shaded bands showing the renormalization-scale variation
  $\mu\in[Q/2,2Q]$. Lower row: the NNLL and N$^3$LL terms relative to the LL term.
  The coupling runs at two loops from $\alpha_s(M_Z)=0.118$ with two-loop decoupling across the
  bottom-quark threshold at $m_b=4.18\,$GeV (vertical dotted line), using $n_f=4$ below and $n_f=5$ above.
  In both rows the color and line style label the logarithmic order: dotted gray (LL), dash-dotted green
  (NLL), dashed yellow (NNLL), and dash-dot-dotted red (N$^3$LL). The black curves in the
  middle column are the corresponding terms of the generating-functional equations with leading-order
  kernels for a gluon jet~\cite{Capella:1999ms}.}
  \label{fig:growth-grades}
\end{figure}

Figure~\ref{fig:growth-grades} shows the size of each logarithmic order through N$^3$LL between $2\,$GeV and
$1\,$TeV. For the quark current, the N$^3$LL correction changes the growth rate by $1.3\%$ of the leading term at
$2\,$GeV and by less than $0.3\%$ above $10\,$GeV. For the gluon-type growth rates it decreases from
$10$--$12\%$ at $2\,$GeV to about $2\%$ at $1\,$TeV. For $\Lambda_\phi$ it is comparable in magnitude to
the NNLL correction, and for $\Lambda_{\overline{\rm MS}}$, whose NNLL term remains below $1.5\%$, it is the
largest correction beyond NLL.

\subsection{Comparison with the generating-functional equations}
\label{subsec:growth-gf}

The generating-functional equations of Refs.~\cite{Dremin:1994bj,Capella:1999ms} iterate one-loop
splittings in angular order, yielding a gluon-jet anomalous dimension $\gamma_{\rm GF}$ and a gluon-to-quark multiplicity ratio $r\equiv\langle n\rangle_\phi/\langle n\rangle_I$,
\[
  \gamma_{\rm GF}=\gamma_0(1-a_1\gamma_0-a_2\gamma_0^2-a_3\gamma_0^3),
  \qquad
  r=r_0\bigl(1-r_1\gamma_0-r_2\gamma_0^2+\mathcal O(\gamma_0^3)\bigr),
\]
with $r_0=C_A/C_F$, which can be compared directly with $\Lambda_\phi$ and our source ratio. The coefficients
$a_1$ and $r_1$ agree for any $n_f$, and $a_2$ agrees in pure gluodynamics~\cite{Dremin:2000ep}. With quarks, however, the generating-functional
equations miss a two-loop correlated soft contribution $\Delta a_2\equiv a_2^{\rm QCD}-a_2^{\rm GF}$,
\begin{equation}
  \begin{aligned}
  \Delta a_2 &= -\frac{H_{\rm soft}}{8C_A} = \frac{T_Fn_f\bigl(23-26C_F/C_A\bigr)}{72C_A},
  \\
  H_{\rm soft} &= K_{\rm CMW} + D_{gg} + \Bigl(\frac{2C_F}{C_A}-1\Bigr)D_{q\bar q},
  \end{aligned}
  \label{eq:correlated-soft-decomposition}
\end{equation}
where the correlated soft constant $H_{\rm soft}$ combines the Catani--Marchesini--Webber (CMW) two-loop
soft constant $K_{\rm CMW}$~\cite{Catani:1990rr} with the resolved soft gluon-pair contribution $D_{gg}$ and
quark--antiquark contribution $D_{q\bar q}$~\cite{Medves:2022ccw},
\begin{equation}
  K_{\rm CMW}=\Bigl(\frac{67}{18}-\zeta_2\Bigr)C_A-\frac{10}{9}T_Fn_f,
  \qquad
  D_{gg}=\Bigl(\zeta_2-\frac{67}{18}\Bigr)C_A,
  \qquad
  D_{q\bar q}=\frac{13}{9}T_Fn_f.
\end{equation} In pure gluodynamics ($n_f=0$), the $C_A$ part of $K_{\rm CMW}$
cancels $D_{gg}$. For $n_f\neq 0$, the remaining $n_f$ terms in $K_{\rm CMW}$ and the
resolved soft $q\bar q$ pair give a nonvanishing difference present in both our result and the first moment of
Ref.~\cite{Kom:2012hd}, originating from the correlated soft $q\bar q$ region of
Section~\ref{subsec:new-ingredients}. At the next order, $a_3$ already differs in pure gluodynamics.
Neither discrepancy is removable by source normalization or scale redefinition: in
Figure~\ref{fig:growth-grades}, the N$^3$LL term of the generating-functional equations has the
opposite sign to that of $\Lambda_\phi$, lying below $\Lambda_\phi$ by $11\%$ of the leading term at
$2\,$GeV and by $2\%$ at $30\,$GeV.

\section{Resummed predictions for the OPMC}
\label{sec:resummation}

The factorization formulas~\eqref{eq:dis-factorization} and~\eqref{eq:jet-factorization} contain two kinds of
logarithms. The recoil factors of the source resum the Sudakov logarithms of $b$ and multiply $\bm G$ as a scalar,
the detector evolution resums $L_D=\ln(\mu_b/\mu_0)$ within the three-dimensional space of detectors. The two act
on different spaces and are evaluated separately.

\subsection{Accuracy counting}
\label{subsec:accuracy}

The recoil logarithms are counted in the standard way with $a\ln(Q/\mu_b)=\mathcal O(1)$. The detector logarithms are counted
with $\sqrt{a}L_D=\mathcal O(1)$ according to the logarithmic order $k$ of
Eq.~\eqref{eq:detector-grade}. Normalized to its leading upper component, a term $a^n$ of the boundary function enters at
order $k=2n$ in the $\perp$ and $\parallel$ components and $k=2n+1$ in the $\log$ component, and the evolution adds
only nonnegative powers of $\sqrt{a}$. In the detector counting the upper components of the one-loop boundary function thus enter at NNLL,
its $\log$ component at N$^3$LL, and the two-loop boundary function beyond N$^3$LL, so no three-loop constant enters either
counting. In DIS we work at N$^3$LL: the recoil factor uses the four-loop cusp anomalous dimension and
QCD $\beta$-function together with the three-loop hard and rapidity anomalous dimensions defined in
Section~\ref{subsec:resummed}, the detector transport is kept at N$^3$LL with two-loop running, and $H$,
$B_{f/P}$, and $\bm G_f$ are taken through two loops, as required by the recoil constants in $\bm G_f$. At
N$^3$LL the endpoint coordinate redefinition $[\mathsf X_3,\mathcal J_0]$ in
Eq.~\eqref{eq:grade-three-split} shifts the fixed-coordinate detector transport substantially and is absorbed into
$\bm C^H(\mu_0)$, while the physical $\mathcal O(\alpha_s^2)$ correction itself is small, as shown in
Section~\ref{subsec:growth-laws}.

In jets the recoil logarithms are those of $Q_R/\mu_b$, and the timelike evolution between $Q_R$ and $p_T$
resums the logarithms of $R$, counted with $\alpha_s\ln R=\mathcal O(1)$. We work at NNLL in the logarithms of
$\chi$, using the three-loop cusp anomalous dimension and $\beta$-function, two-loop non-cusp and rapidity
anomalous dimensions, NNLL detector transport with two-loop running, and one-loop boundary functions for the
quark and gluon sources. The
logarithms of $R$ are resummed at NLL with the two-loop timelike kernels~\cite{Curci:1980uw,Furmanski:1980cm},
and the production of the jet, its matching at the jet scale and the denominator $\sigma_{\rm jet}$ are taken
at $\mathcal O(\alpha_s)$~\cite{Aversa:1988vb,Jager:2002xm,Rijken:1996ns,Mitov:2006wy,Kang:2016mcy}. The
non-global logarithms of $\chi/R$ start at $\alpha_s^2\ln^2(Q_R/\mu_b)$, and we take them in the leading-logarithmic,
large-$N_c$ parameterization of Ref.~\cite{Dasgupta:2001sh}. Neither their next-to-leading tower nor NNLL resummation of $\ln R$ is included, so these two
contributions set the accuracy of the jet predictions.

\subsection{The resummed OPMC in DIS and in jets}
\label{subsec:resummed}

In DIS every function in Eq.~\eqref{eq:dis-factorization} is evaluated at its canonical scales, $\mu_H=Q$,
$\mu_B=\mu_b$ and $\nu_B=Q$ for the beam function, $\mu=\mu_D$ and $\nu=\mu_D^2/Q$ for the boundary
function $\bm G_f$, with $\mu_D=\mu_b$ above $\mu_0$ as in Section~\ref{subsec:np}, and $\mu_0$ for $\bm C$,
\begin{align}
  F_N(x_B,Q,\tau)
  ={}&\frac{Q^2}{2}\sum_fe_f^2\,H(Q^2,Q)\int_0^\infty b\,\dd b\,J_0\bigl(bQ\sqrt\tau\bigr)\,
  B_{f/P}(x_B,b;\mu_b,Q)
  \nonumber\\
  &\times e^{-S_q(Q,b)}\,F_{\rm NP}(x_B,b,Q)\,\bm G_f^H(b;\mu_D)\,U_D^{-T}(\mu_D,\mu_0)\,\bm C^H(\mu_0),
  \label{eq:dis-resummed}
\end{align}
where $F_{\rm NP}$ is the nonperturbative factor of Section~\ref{subsec:np} and the recoil exponent is
\begin{equation}
  S_q(Q,b)=\int_{\mu_b}^Q\frac{\dd\mu}{\mu}\Bigl[2\Gamma_{\rm cusp}\bigl(a(\mu)\bigr)\ln\frac{Q^2}{\mu^2}
  +\gamma_H\bigl(a(\mu)\bigr)\Bigr]-2\gamma^R\bigl(a(\mu_b)\bigr)\ln\frac{Q^2}{\mu_b^2},
  \label{eq:recoil-exponent}
\end{equation}
with the quark cusp anomalous dimension $\Gamma_{\rm cusp}=4C_Fa+\mathcal O(a^2)$~\cite{Henn:2019swt,vonManteuffel:2020vjv},
the quark hard anomalous dimension $\gamma_H=-12C_Fa+\mathcal O(a^2)$~\cite{Becher:2006mr,Becher:2009qa},
and $\gamma^R$ one half of the rapidity anomalous dimension~\cite{Li:2016ctv}. The hard function~\cite{Becher:2006mr} and the matching of the beam function onto the PDFs at
$\mu_b$~\cite{Echevarria:2016scs,Luo:2019hmp} are taken through two loops. The boundary function $\bm G_f^H$ is obtained by rotating $\bm G_f$ of Eq.~\eqref{eq:row-exponential} into the $\bm D_H$ basis, where $\bm G_f$ includes the energy-flow function $s_E$, namely the renormalized matrix element $G_{\mathcal E}$ in the rapidity scheme of the
beam function. $H$, $B_{f/P}$, and $\bm G_f^H$ are each truncated through two loops and then
multiplied. The transport $U_D^{-T}$ is the inverse transpose of Eq.~\eqref{eq:graded-transport} truncated at
N$^3$LL. Across a flavor threshold $\bm C$ in $\bm D_\cap$ is continuous, and the coordinates
$\bm D_H$ of the two flavor numbers differ by $a(F_{n_f+1}-F_{n_f})$, of NNLL order, which is truncated with the
transport. When the path-ordered exponential of Eq.~\eqref{eq:path-ordered-transport} is used in place of
the linearized Dyson series, the flavor-threshold transition is applied with the exact matrix
$M_{n_f'\leftarrow n_f}$ from Section~\ref{subsec:grade} to preserve invertibility.

In jets the source is resolved at $Q_R$, and the parton $c$ produced at $\mu_J=p_T$ evolves to it in timelike
fashion. In Eq.~\eqref{eq:jet-factorization} the matching coefficient becomes the evolved radius response
$\mathcal R_{ci}(z;\mu_J,\mu_{J,R})$, the radius matching coefficient at $\mu_{J,R}$ evolved to $\mu_J$ with the timelike DGLAP
equation~\cite{Kang:2016mcy}, with $\mu_{J,R}=Q_R$ at the central scales. The numerator is
\begin{align}
  \Sigma_N(\chi)
  ={}&\sum_{c,i}\int_{\rm cuts}\!\dd p_T\,\dd y\int_{z_{\rm min}}^1\frac{\dd z}{z}\,
  \Bigl[H_c\Bigl(\frac{p_T}{z},y;\mu_J\Bigr)\,\mathcal R_{ci}(z;\mu_J,\mu_{J,R})\Bigr]_{\alpha_s}\,
  p_T^2\chi\int_0^\infty b\,\dd b\,J_0(bp_T\chi)
  \nonumber\\
  &\times e^{-S_i(Q_R,b)}\,F_{\rm NP}^i(b,Q_R)\,U_{{\rm NG},i}(b,Q_R;z)\,
  \bm G_i^{J,H}(\mu_D)\,U_D^{-T}(\mu_D,\mu_0)\,\bm C^H(\mu_0),
  \label{eq:jet-resummed}
\end{align}
where $[\cdots]_{\alpha_s}$ denotes strict expansion to $\mathcal O(\alpha_s)$, while the jet boundary
function $\bm G_i^{J,H}$ of Appendix~\ref{app:jet-rows}, $U_D^{-T}$, and $\bm C^H(\mu_0)$ enter as in
Eq.~\eqref{eq:dis-resummed}. The single-sector recoil exponent $S_i(Q_R,b)$ is one half of
Eq.~\eqref{eq:recoil-exponent} with $Q\to Q_R$, $\Gamma_{\rm cusp}$ and $\gamma^R$ scaled by $C_i/C_F$,
and $\gamma_H\to 4\gamma^i$, where $\gamma^i$ is the collinear anomalous dimension
of parton $i$~\cite{Becher:2009qa}. When $\mu_{J,R}\neq Q_R$, recoil evolution between $Q_R$ and
$\mu_{J,R}$ is included as well. The non-global factor $U_{{\rm NG},i}$~\cite{Dasgupta:2001sh} multiplies
all components of $\bm G_i^J$ and evolves up to $(1-z)Q_R$~\cite{Liu:2017pbb}. Single-inclusive hard
coefficients $H_c$ are taken from Refs.~\cite{Rijken:1996ns,Mitov:2006wy} for $e^+e^-$ and
Refs.~\cite{Aversa:1988vb,Jager:2002xm} for $pp$, and $\sigma_{\rm jet}$ replaces the measured jet by the
unmeasured jet function~\cite{Kang:2016mcy}.

Replacing the unit weight by $E_h/E_J$ defines the parameter-free one-point energy correlator (OPEC)
$\rho_E=\Sigma_E/\sigma_{\rm jet}$ at NNLL$+\mathcal O(\alpha_s)$, where $\bm G_i^{J,H}U_D^{-T}\bm C^H$ is
replaced by a scalar one-loop boundary function~\cite{Kang:2017glf} plus nonsingular $\mathcal O(\alpha_s)$
matching, testing every ingredient of Eq.~\eqref{eq:jet-resummed} except the
detector.

Theory uncertainties are estimated from the envelope of factor-of-two scale variations. For the hard and
factorization scales, we perform a seven-point $(\mu_R,\mu_F)$ variation around $Q$ in DIS and around $p_T$
with $\mu_J=\mu_F$ in $pp$ jets, and in $e^+e^-$ jets we vary $\mu_J$, applying all jet-production variations
identically to numerator and denominator alongside a separate $\mu_{J,R}$ variation. For the low recoil
scale, we vary $r_b\,b_0/b_*$ with $r_b\in\{\tfrac12,2\}$ and restore $\ln r_b$ via the TMD/jet evolution equations while keeping
$b_0/b_*$ in the detector and $F_{\rm NP}$. Because $r_b=\tfrac12$ drives the one-loop gluon-jet
energy-flow boundary negative at $1\,$GeV, we symmetrize the $r_b=2$ variation.

\subsection{Nonperturbative input}
\label{subsec:np}

The integral over $b$ extends into the nonperturbative region. We use the $b_*$ prescription
$b_*=b/\sqrt{1+b^2/b_{\max}^2}$~\cite{Collins:2011zzd} with
$b_{\max}=b_0\,{\rm GeV}^{-1}$ and $\mu_b=\min(b_0/b_*,Q)$, where $Q$ is replaced by $Q_R$ in jets, so that all perturbative scales
lie above $1\,$GeV. The nonperturbative factors are taken from published fits with the same $b_{\max}$. In
DIS $F_{\rm NP}$ is the product of the factor for one final-state jet and the Collins--Soper factor of Fit~1 of
Ref.~\cite{Kang:2024dja} with the intrinsic factor $f_{\rm NP}^P$ of the proton of Ref.~\cite{Bacchetta:2022awv} at its initial scale of $1\,$GeV,
normalized to unity at $b=0$. In jets a single collinear sector recoils, and $F_{\rm NP}^i$ contains the same final-state factor and one half
of the Collins--Soper exponent, the latter scaled by $C_i/C_F$.

The nonperturbative effects of the hadron-number measurement are contained in the matching vector
$\bm C^H(\mu_0)$, which is fitted at $\mu_0=2\,$GeV in Section~\ref{sec:pythia}. The detector is therefore
not evolved below $\mu_0$: its boundary function and transport are evaluated at $\mu_D=\max(\mu_b,\mu_0)$
in Eqs.~\eqref{eq:dis-resummed} and~\eqref{eq:jet-resummed}, and the detector physics below $\mu_0$ is part
of $\bm C^H(\mu_0)$, while the recoil factors and $F_{\rm NP}$ extend down to $b_0/b_{\max}=1\,$GeV.

At leading logarithm, the dual evolution governed by $\Gamma^{[0]}$ gives a direct physical
interpretation of the components $(C_\perp,C_\parallel,C_{\log})$ of $\bm C^H(\mu_0)$ in terms of the Born quark and gluon
responses $\mathcal F_q=C_AC_\perp+C_FC_\parallel$ and $\mathcal F_g=-C_FC_\perp+C_AC_\parallel$, inverted as
\begin{equation}
  C_\perp=\frac{C_A\mathcal F_q(\mu_0)-C_F\mathcal F_g(\mu_0)}{C_A^2+C_F^2},
  \qquad
  C_\parallel=\frac{C_F\mathcal F_q(\mu_0)+C_A\mathcal F_g(\mu_0)}{C_A^2+C_F^2},
  \qquad
  \frac{\dd\mathcal F_i}{\dd\ln\mu}=-\pi C_iC_{\log}.
  \label{eq:np-born-inversion}
\end{equation}
Thus $C_\perp$ measures the departure from Casimir scaling $\mathcal F_g/\mathcal F_q=C_A/C_F$, with
$C_\perp>0$ lowering the ratio, while $C_{\log}<0$ is equivalent to growth with $\mu$ along the
$e^{+\gamma_0 L_\mu}$ branch. At fixed coupling, the slow branch $\lambda_\perp=0$ contributes a
scale-independent offset $(C_A^2+C_F^2)C_\perp/C_A$ only to $\mathcal F_q$ and cancels in
$\mathcal F_g$, so DIS and inclusive jets complement each other in constraining $\bm C^H(\mu_0)$.

\section{Comparison with PYTHIA 8}
\label{sec:pythia}

We compare the resummed predictions of Section~\ref{sec:resummation} with PYTHIA~8.317~\cite{Bierlich:2022pfr}.
The only free parameters are the three components of $\bm C^H(\mu_0)$ at $\mu_0=2\,$GeV in $\bm D_H$, with
the recoil nonperturbative factors fixed from Refs.~\cite{Kang:2024dja,Bacchetta:2022awv}. We fit DIS and
jets separately because the N$^3$LL DIS transport includes the finite $\Gamma^{[3]}$ coordinate shift absent
at NNLL in jets, and the two sample sets use different shower couplings. Each iterated generalized
least-squares fit combines the MC statistical covariance with an uncorrelated diagonal theory uncertainty
equal to the half width of the scale envelope of Section~\ref{subsec:resummed}.

\subsection{DIS}
\label{subsec:pythia-dis}

The DIS samples consist of $10^6$ events $e^-p\to e^-X$ through photon exchange at $s=20Q_0^2$ for $Q_0=60$, $120$,
$250$ and $500\,$GeV, generated with MadGraph5\_aMC@NLO~\cite{Alwall:2014hca} and the PDFs
MMHT2014nlo~\cite{Harland-Lang:2014zoa}, with $Q^2$ within $5\%$ of $Q_0^2$ and inelasticity $0.01<y=Q^2/(x_Bs)<0.95$. PYTHIA showers them
with the dipole recoil of its DIS setup and matrix-element corrections, without QED radiation and multiparton
interactions, and hadronizes them with the Monash tune~\cite{Skands:2014pea}. All couplings in PYTHIA are set to
$\alpha_s(M_Z)=0.118$ at two loops, with the CMW rescaling in both showers, as in the theory, and particles with
$c\tau_0<10\,$mm decay. We compare the number of hadrons per selected event in $60$ logarithmic bins of
$q_T=Q\sqrt\tau$, where $\tau=(1-\cos\theta_h)/2=(1+\cos\theta_{hP})/2$ in the Breit frame and $\theta_{hP}=\pi-\theta_h$ is the angle to the proton, with the N$^3$LL OPMC of
Eq.~\eqref{eq:dis-resummed} divided by the NNLO inclusive cross section in the same window. The fit includes every
bin with $q_T\le0.12Q$ down to the lowest bin at $q_T=0.05\,$GeV, and its scale uncertainty
comprises the seven-point $(\mu_R,\mu_F)$ variation and the symmetrized $r_b=2$ variation of the low recoil scale.

\begin{figure}[t]
  \centering
  \includegraphics[width=0.75\textwidth]{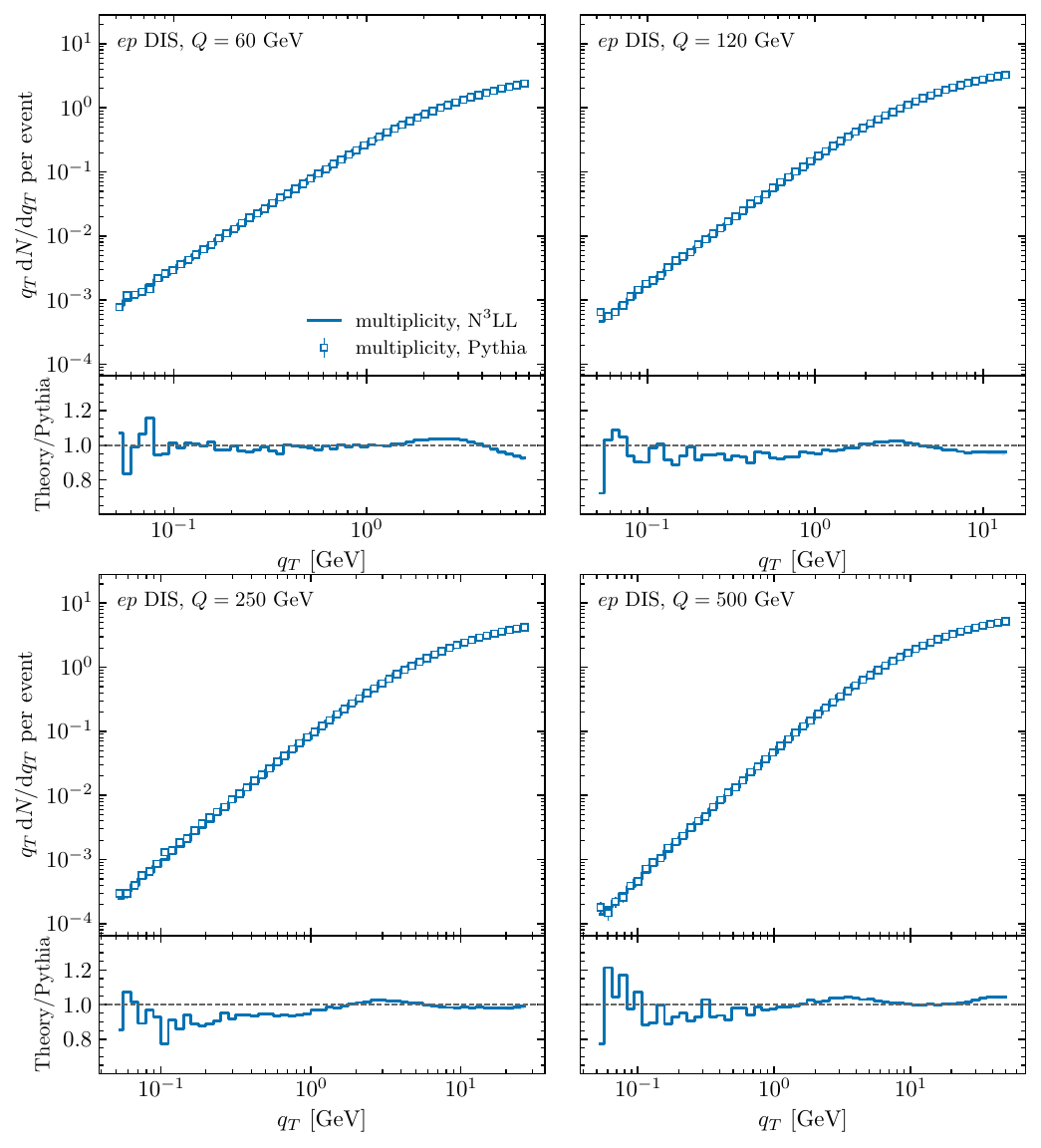}
  \caption{Number of hadrons per selected event and per unit $\ln q_T$ in DIS at $s=20Q^2$ in PYTHIA~8, compared
  with the N$^3$LL prediction using $\bm C^H(\mu_0)$ of Eq.~\eqref{eq:fit-dis}, with MMHT2014nlo PDFs and $\alpha_s(M_Z)=0.118$. The
  band is the envelope of the seven-point $(\mu_R,\mu_F)$ variation and the symmetrized $r_b=2$ variation.}
  \label{fig:pythia-dis}
\end{figure}

The fit yields
\begin{equation}
  \bm C^H(\mu_0)=(0.549\pm0.002,\ 0.624\pm0.003,\ -0.0673\pm0.0002),
  \label{eq:fit-dis}
\end{equation}
with the resulting spectra and bin-by-bin comparison shown in Figure~\ref{fig:pythia-dis} and Table~\ref{tab:fit-dis}. The $(\mu_R,\mu_F)$ and
$\mu_b$ variations contribute comparably. Across a factor of eight in $Q$, a single $\bm C^H(\mu_0)$
describes PYTHIA within $8\%$ for $q_T\ge 0.5\,$GeV, though residual shape differences exceed the
$0.4$--$0.8\%$ scale band. Raising the fit window to $q_T\ge 4\,$GeV shifts $C_\perp$ and $C_{\log}$ by
$<0.04$ and $<0.02$ while moving $C_\parallel$ to $0.324\pm0.015$, showing that small-$q_T$ bins anchor
$C_\parallel$ jointly with the fixed $F_{\rm NP}$.

\begin{table}[t]
  \centering
  \begin{tabular}{lccc}
    \toprule
    sample & MC & scale & deviation, $q_T\ge0.5\,$GeV\\
    \midrule
    $Q_0=60\,$GeV & 1.1\% & 0.8\% & $-7\%$ to $+4\%$\\
    $Q_0=120\,$GeV & 0.9\% & 0.6\% & $-8\%$ to $+3\%$\\
    $Q_0=250\,$GeV & 0.9\% & 0.5\% & $-7\%$ to $+3\%$\\
    $Q_0=500\,$GeV & 0.9\% & 0.4\% & $-6\%$ to $+5\%$\\
    \bottomrule
  \end{tabular}
  \caption{Fit of $\bm C^H(\mu_0)$ to the OPMC in DIS in PYTHIA~8, Eq.~\eqref{eq:fit-dis}. The columns give the
  median relative MC statistical uncertainty and the median half width of the scale envelope over
  $q_T\in[0.05\,{\rm GeV},0.12Q_0]$, and the range of the deviation of the prediction from PYTHIA for
  $q_T\ge0.5\,$GeV. N$^3$LL OPMC divided by the NNLO inclusive cross section, $\alpha_s(M_Z)=0.118$, four-loop
  running in the recoil, $n_f\le5$.}
  \label{tab:fit-dis}
\end{table}

\subsection{Jets in \texorpdfstring{$e^+e^-$}{e+e-} and \texorpdfstring{$pp$}{pp} collisions}
\label{subsec:pythia-jet}

The $e^+e^-$ samples consist of $10^6$ events $e^+e^-\to\gamma^*\to q\bar q$ at $\sqrt s=91.2$, $250$ and
$500\,$GeV, showered and hadronized by PYTHIA without initial-state radiation, multiparton interactions and QED
radiation. The $pp$ samples at $\sqrt s=8\,$TeV consist of $3\times10^5$ leading-order $2\to2$ events generated with
MadGraph5\_aMC@NLO~\cite{Alwall:2014hca} and the PDFs MMHT2014nlo~\cite{Harland-Lang:2014zoa}, with a generation
threshold at $0.7$ times the lower edge of the $p_T$ interval, and showered without multiparton interactions and
QED radiation. Both use the Monash tune~\cite{Skands:2014pea} with the default PYTHIA couplings,
$\alpha_s(M_Z)=0.1365$ at one loop without the CMW rescaling in the shower, and the default hadron decays, in
which $\pi^0$, $\pi^\pm$, $K^\pm$, $p$ and $n$ are stable. Jets are reconstructed with the anti-$k_T$ algorithm with
$R=0.4$ in the rapidity--azimuth plane, and every jet with $|y_J|\le0.5$ is accepted, with
$p_T\in[0.44,1]\sqrt s/2$ in $e^+e^-$ and $p_T\in[60,80]$, $[150,200]$ and $[480,540]\,$GeV in $pp$. The OPEC and
the OPMC are measured on the same hard events with independent showers, in $46$ logarithmic bins of
$\chi\in[0.001,0.1]$. At larger $\chi$ the OPMC is dominated by soft wide-angle radiation, which is not part of
the small-angle factorization.

For the parameter-free OPEC, the integrated energy fraction on $\chi\in[0.001,0.1]$ agrees with PYTHIA
within $4\%$ in $e^+e^-$ and $6\%$ in $pp$. For $\chi\ge 0.005$, bin-by-bin deviations lie within
$-3\%$ to $+11\%$ in $e^+e^-$ and $-15\%$ to $+8\%$ in $pp$, apart from the $p_T\in[60,80]\,$GeV bin where
the prediction falls up to $27\%$ below PYTHIA, with $\sim 5\%$ MC uncertainty. These deviations are largely covered by
the $4$--$15\%$ scale band dominated by $\mu_b$. Below $\chi=0.005$, $q_T=p_T\chi$ drops under $1\,$GeV,
reaching $0.03\,$GeV at $\sqrt s=91.2\,$GeV where deviations reach $+77\%$.

\begin{table}[t]
  \centering
  \begin{tabular}{lccc}
    \toprule
    sample & MC & scale & deviation, $\chi\ge0.005$\\
    \midrule
    $e^+e^-$, $\sqrt s=91.2\,$GeV & 0.8\% & 5.2\% & $-13\%$ to $+17\%$\\
    $e^+e^-$, $\sqrt s=250\,$GeV & 0.4\% & 3.3\% & $-9\%$ to $+11\%$\\
    $e^+e^-$, $\sqrt s=500\,$GeV & 0.3\% & 2.2\% & $-10\%$ to $+9\%$\\
    $pp$, $p_T\in[60,80]\,$GeV & 4.4\% & 7.0\% & $-7\%$ to $+17\%$\\
    $pp$, $p_T\in[150,200]\,$GeV & 2.4\% & 4.9\% & $-4\%$ to $+15\%$\\
    $pp$, $p_T\in[480,540]\,$GeV & 1.9\% & 3.0\% & $-11\%$ to $+12\%$\\
    \bottomrule
  \end{tabular}
  \caption{Fit of $\bm C^H(\mu_0)$ to the OPMC per jet in PYTHIA~8, Eq.~\eqref{eq:fit-jet}. Columns as in
  Table~\ref{tab:fit-dis}, with the medians taken over $\chi\in[0.001,0.1]$ and the deviation for
  $\chi\ge0.005$. NNLL with $\alpha_s(M_Z)=0.118$, three-loop running in the recoil, $n_f\le5$.}
  \label{tab:fit-jet}
\end{table}

\begin{figure}[t]
  \centering
  \includegraphics[width=0.94\textwidth]{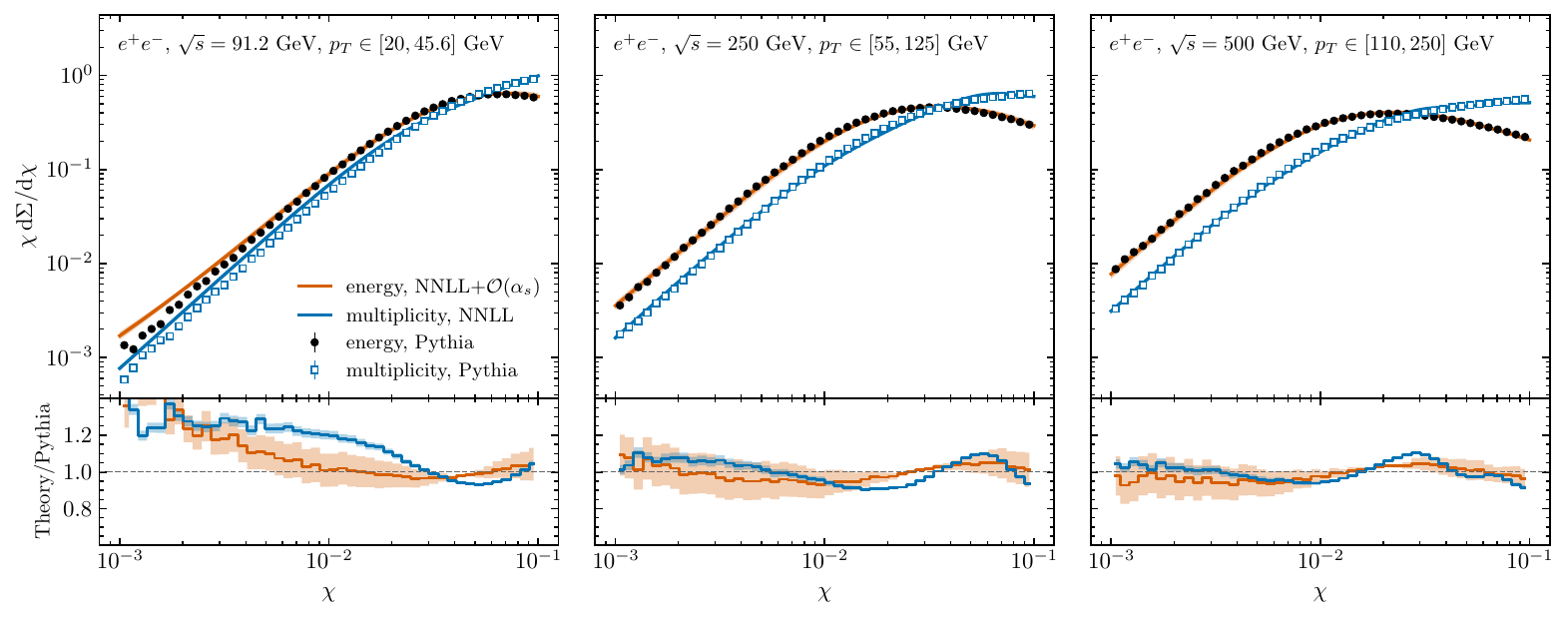}
  \caption{OPEC (NNLL$+\mathcal O(\alpha_s)$) and OPMC (NNLL, Eq.~\eqref{eq:fit-jet}) per jet in
  $e^+e^-\to\gamma^*\to q\bar q$ compared with PYTHIA~8, each normalized to unit area on $\chi\in[0.001,0.1]$,
  using anti-$k_T$ jets with $R=0.4$ and $|y_J|\le0.5$. The bands are the envelopes of the scale variations of
  Section~\ref{subsec:resummed}, each scale variation normalized separately.}
  \label{fig:pythia-jets-ee}
\end{figure}

\begin{figure}[t]
  \centering
  \includegraphics[width=0.94\textwidth]{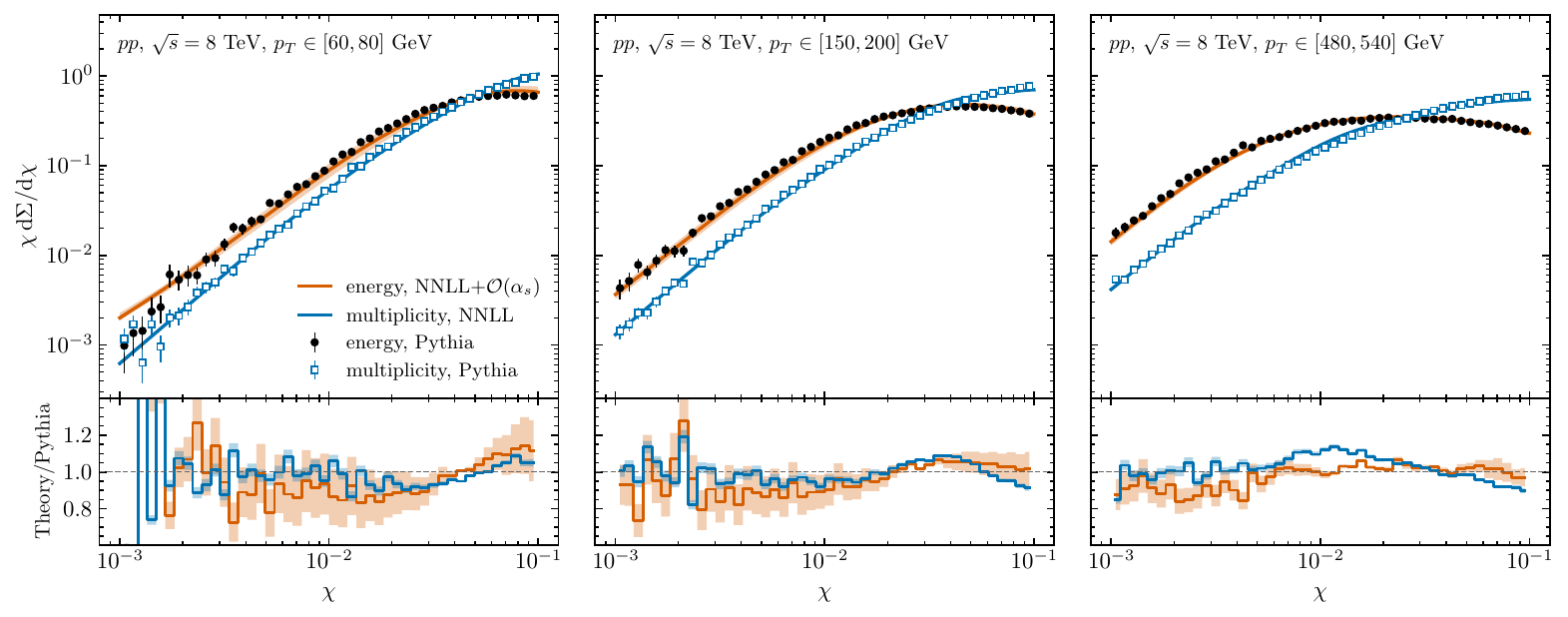}
  \caption{As Figure~\ref{fig:pythia-jets-ee} for jets in $pp$ collisions at $\sqrt s=8\,$TeV with PDFs
  MMHT2014nlo.}
  \label{fig:pythia-jets-pp}
\end{figure}

A joint fit of $\bm C^H(\mu_0)$ to the OPMC in the six jet samples gives
\begin{equation}
  \bm C^H(\mu_0)=(0.457\pm0.012,\ 0.137\pm0.016,\ -0.523\pm0.002),
  \label{eq:fit-jet}
\end{equation}
as summarized in Table~\ref{tab:fit-jet} and Figures~\ref{fig:pythia-jets-ee}--\ref{fig:pythia-jets-pp}.
The integrated hadron count on $\chi\in[0.001,0.1]$ is reproduced within $\sim 7\%$ from $p_T=20$ to
$540\,$GeV across quark-rich $e^+e^-$ and gluon-rich $pp$ jets. The $\pm 10\%$ oscillations near
$q_T\approx 5\,$GeV appear in the same form in the parameter-free OPEC at $\sqrt s=250$ and $500\,$GeV, indicating
shared non-detector effects, whereas OPMC-only residuals at $\sqrt s=91.2\,$GeV and
$p_T\in[480,540]\,$GeV reflect detector-side perturbative or nonperturbative differences.

\section{Conclusions}
\label{sec:conclusions}

We have renormalized the light-ray number-detector multiplet $(D_q,D_g,D_B)$ at two loops in
$\mathrm{SCET}_{\rm II}$ across quark and gluon sources, establishing three-detector closure and deriving the
N$^3$LL generator $\Gamma_D$. Fixed-$N$ conversion cross-checks NLO and NNLO small-$x$ timelike splitting
functions and the two-loop BFKL anomalous dimension~\cite{Chen:2026rgc}, while the $\delta=0$ scaling laws
complete the $C_F$-dependent $\mathcal O(\alpha_s^2)$ structure of $\Lambda_{\overline{\rm MS}}$ and
isolate the correlated soft $q\bar q$ contribution omitted by generating-functional equations.

Extending EFTrix to three loops, where the IBP reduction for the three-loop BFKL calculation is already
complete, will enable a direct calculation of the three-loop BFKL anomalous dimension and a three-loop test
of three-detector closure. EFTrix is likewise being extended to higher-loop calculations of higher BFKL
detectors, and applying the same renormalization framework to higher-twist small-$x$
resummation~\cite{Korchemsky:2004,Braun:2010} would clarify how higher-twist collinear light-ray operators mix
with multi-Reggeon trajectories in the resummation of high-energy singularities. For jets, further
phenomenological precision will come mainly from process-specific recoil and radius dynamics rather than from
the detector sector.

\acknowledgments
The author thanks Hao Chen and Hua Xing Zhu for discussions. The program EFTrix and the symbolic code for the renormalization
were developed with extensive use of the artificial-intelligence model Claude. The author independently verified all analytic
derivations and numerical results.

\appendix

\section{One- and two-loop counterterms}
\label{app:two-loop-renormalization}

This appendix collects the detector counterterms used in
Section~\ref{sec:two-loop-renormalization}. They are $\overline{\rm MS}$ counterterms for SU$(N_c)$, with
$C_A=N_c$ and $C_F=(N_c^2-1)/(2N_c)$, in $d=4-2\epsilon$ dimensions at $\mu_D=Q$, with $n\equiv2T_Fn_f$.
Rows and columns are ordered as $(q,g,B)$, and
$\bm e_q,\bm e_g,\bm e_B$ are the corresponding unit vectors. The ancillary file
\texttt{OPMC\_TwoLoop\_MSbar.m} contains the one-loop matrix exact in $d$ and $J_L$ and every residue of the
two-loop counterterm.

\subsection{One-loop counterterm}
\label{app:one-loop-counterterm}

At generic $J_L$ the one-loop counterterm has minimal poles in $\epsilon$ and simple poles at $\delta_D=0$ and
$\delta_B=0$ as defined in Eq.~\eqref{eq:spin-poles}, whose residues are kept exact in $d$. In the form used at two loops,
where it acts on the complete Born kernel $B_0(J_L,b)$, it reads
\begin{align}
  Z_D^{(1)}
  ={}&a
  \begin{pmatrix}
    \dfrac{\gamma_{qq}^{(0)}}{\epsilon}
    & \dfrac{\gamma_{qg}^{(0)}}{\epsilon}
    & 0
    \\[0.9em]
    \dfrac{\gamma_{gq}^{(0)}-4C_F/\delta_D}{\epsilon}
    & \dfrac{\gamma_{gg}^{(0)}-4C_A/\delta_D}{\epsilon}
    & \dfrac{\mathcal R_{gB}}{\delta_D}
    \\[0.9em]
    \mathcal R_{Bq}\Bigl(\dfrac1{\delta_B}-\dfrac1{\delta}\Bigr)
    & \dfrac{C_A}{C_F}\mathcal R_{Bq}\Bigl(\dfrac1{\delta_B}-\dfrac1{\delta}\Bigr)
    & \dfrac{\gamma_{\rm BFKL}+4C_A/\delta_D}{\epsilon}
  \end{pmatrix}
  \nonumber\\
  &+\frac{\tilde\tau}{\delta}
  \begin{pmatrix}
    0&0&0\\
    b_q&b_g&-1\\
    0&0&\kappa_dC_A
  \end{pmatrix}
  -\begin{pmatrix}
    0&0&0\\
    0&0&0\\
    n_q&n_g&0
  \end{pmatrix}
  +a\Delta\mathcal R_{Bg}\Bigl(\frac1{\delta_B}+\frac1{2\epsilon}\Bigr)\bm e_B\bm e_g^T,
  \nonumber\\
  \tilde\tau\equiv{}&\frac{a\mathcal R_{Bq}}{\kappa_dC_Ab_q}.
  \label{eq:one-loop-counterterm}
\end{align}
The individual terms are given below.

\paragraph{DGLAP and BFKL anomalous dimensions.}
With $N=-J_L-1=1-\delta_D$ and $H_N=\psi(N+1)+\gamma_E$, the DGLAP block contains the one-loop anomalous dimensions
\begin{align}
  \gamma_{qq}^{(0)}&=C_F\Bigl[4H_N-3-\frac{2}{N(N+1)}\Bigr],
  \qquad
  \gamma_{qg}^{(0)}=-\frac{2n\,(N^2+N+2)}{N(N+1)(N+2)},
  \nonumber\\
  \gamma_{gq}^{(0)}&=-\frac{2C_F\,(N^2+N+2)}{(N-1)N(N+1)},
  \nonumber\\
  \gamma_{gg}^{(0)}&=4C_A\Bigl[H_N-\frac1{N-1}+\frac1N-\frac1{N+1}+\frac1{N+2}\Bigr]-\beta_0,
  \label{eq:one-loop-dglap}
\end{align}
and the BFKL anomalous dimension is
\begin{equation}
  \gamma_{\rm BFKL}(J_L)=2C_A\Bigl[\psi\Bigl(-\frac{J_L}{2}\Bigr)+\psi\Bigl(1+\frac{J_L}{2}\Bigr)+2\gamma_E\Bigr].
  \label{eq:one-loop-bfkl}
\end{equation}
The poles of $\gamma_{gq}^{(0)}$, $\gamma_{gg}^{(0)}$ and $\gamma_{\rm BFKL}$ at $\delta_D=0$, i.e.\ at $N=1$, are
$4C_F/\delta_D$, $4C_A/\delta_D$ and $-4C_A/\delta_D$. They are removed in Eq.~\eqref{eq:one-loop-counterterm},
so that the leading-soft pole appears once, in the $gB$ element, with the residue
\begin{equation}
  \mathcal R_{gB}=2^{6-d}\pi^{(3-d)/2}e^{\gamma_E\epsilon}\,\frac{\Gamma(d/2-2)}{\Gamma\bigl((d-3)/2\bigr)}
  =-\frac{4}{\pi\epsilon}+\mathcal O(\epsilon^0).
  \label{eq:one-loop-RgB}
\end{equation}

\paragraph{Pair-collinear residues.}
With $S_\epsilon$ of Eq.~\eqref{eq:bare-coupling} and $H(d)\equiv2d^2-11d+16$, the residues at $\delta_B=0$ are
\begin{align}
  \mathcal R_{Bq}
  &=-48\pi C_AC_F\,S_\epsilon\,
  \frac{(d-3)(d-2)\,\Gamma(3d/2-6)}{2^d\,\Gamma(d/2)\,\Gamma(2d-4)}
  \Bigl[3(d-3)(3d-8)+\tfrac12(d-4)H(d)\Bigr]
  \nonumber\\
  &=\frac{4\pi C_AC_F}{\epsilon}+\mathcal O(\epsilon^0),
  \nonumber\\
  \mathcal R_{Bg}
  &=-48\pi\,S_\epsilon\,
  \frac{(d-3)\,\Gamma(3d/2-6)}{2^d\,\Gamma(d/2)\,\Gamma(2d-4)}
  \Bigl[3C_A^2(d-3)(d-2)(3d-8)
  \nonumber\\
  &\qquad+n\,(2C_F-C_A)(d-4)H(d)\Bigr].
  \label{eq:one-loop-RB}
\end{align}
Their difference from Casimir scaling is
\begin{align}
  \Delta\mathcal R_{Bg}=\mathcal R_{Bg}-\frac{C_A}{C_F}\mathcal R_{Bq}
  &=16\pi\,S_\epsilon\,\frac{(d-3)H(d)\,\Gamma(1-3\epsilon)}{2^d\,\Gamma(d/2)\,\Gamma(2d-4)}
  \Bigl[C_A^2(d-2)+2n(C_A-2C_F)\Bigr]
  \nonumber\\
  &=\frac{4\pi}{3}\bigl[C_A^2+n(C_A-2C_F)\bigr]+\mathcal O(\epsilon).
  \label{eq:one-loop-delta-RBg}
\end{align}
The pole at $\delta_B=0$ arises from the radial integral over the opening angle of the measured pair, while the
remaining integral over the momentum fraction $z$ shared by the pair is the moment
\begin{align}
  L_{ij}&=\int_0^1\dd z\,[z(1-z)]^{-2\epsilon}\,p_{ij}(z),
  \nonumber\\
  p_{qg}&=\frac{1+z^2}{1-z}-\epsilon(1-z),
  \qquad
  p_{gg}=\frac{(1-z+z^2)^2}{z(1-z)},
  \qquad
  p_{q\bar q}=2z(1-z),
  \label{eq:pair-moment-definition}
\end{align}
of the kernel of the splitting that produces the pair. For a quark parent,
\[
  L_{qg}=(\epsilon^2-5\epsilon+2)\,\frac{\Gamma(-2\epsilon)\Gamma(1-2\epsilon)}{\Gamma(2-4\epsilon)},
\]
and the moments of
Eq.~\eqref{eq:pair-moments} follow. The $C_A^2$ term of $\Delta\mathcal R_{Bg}$ arises from $L_{gg}-L_{qg}$, and
the $n$ term from $L_{q\bar q}$ with the color correlation $C_A-2C_F$ of the pair.

\paragraph{Intersection completions.}
The terms $-\mathcal R_{Bq}/\delta$ and $-(C_A/C_F)\mathcal R_{Bq}/\delta$ in the $B$ row, the term
proportional to $\tilde\tau$, and the constants $n_q$ and $n_g$ are completions at the intersection. Writing $Z_*$ for
the matrix~\eqref{eq:one-loop-counterterm} without the constants,
\begin{equation}
  n_q=(\kappa_dC_F,\kappa_dC_A,1)\,Z_*\,(1,0,b_q)^T\big|_{\delta=0},
  \qquad
  n_g=(\kappa_dC_F,\kappa_dC_A,1)\,Z_*\,(0,1,b_g)^T\big|_{\delta=0}.
  \label{eq:one-loop-completions}
\end{equation}
Together these terms ensure regularity in the basis $\bm D_\cap$,
$\operatorname{PP}_{\delta=0}(\mathsf T_\cap Z_D^{(1)}\mathsf T_\cap^{-1})=0$, which fixes them
uniquely. The term proportional to $\Delta\mathcal R_{Bg}$ vanishes at $\delta=0$, where
$\delta_B=-2\epsilon$.

\subsection{Two-loop counterterm}
\label{app:two-loop-counterterm}

The two-loop counterterm consists of the residues at the poles of Eq.~\eqref{eq:two-loop-pole-positions}, the
soft-pair term of Eq.~\eqref{eq:soft-pair-counterterm-generic}, the completion of
Eq.~\eqref{eq:two-loop-completion}, and local parts regular in $J_L$. We list the local parts and the
residues at the two new two-loop poles, while the residues at $J_L=-2$, $2-d$, and $6-2d$ are given in the
ancillary file.

\paragraph{Local parts.}
The local part of the $qq$ element, fixed on the quark source once $Z_{\rm src}^{(2)}$ is known, includes the
contact term $\lambda$ of Eq.~\eqref{eq:soft-pair-counterterm-generic} and reads
\begin{equation}
  Z^{(2)}_{qq}\big|_{\rm loc}
  =C_Fa^2\Bigl[-\frac{44n}{9\epsilon^2}
  -\frac1\epsilon\Bigl(\frac{803n}{27}+\Bigl(C_F-\frac{C_A}{2}\Bigr)\bigl(13-2\pi^2+8\zeta_3\bigr)\Bigr)\Bigr].
  \label{eq:two-loop-local-qq}
\end{equation}
Its single pole carries the nonplanar color factor $C_F-C_A/2$. The local parts of the $gg$, $BB$, $qg$ and
$Bg$ elements are fixed on the gluon source,
\begin{align}
  Z^{(2)}_{gg}\big|_{\rm loc}
  &=a^2\Bigl[\frac{1}{\epsilon^2}\Bigl(\frac{2(134N_c^3+11n+2N_cn^2)}{9N_c}-\frac{8N_c^2}{3}\pi^2\Bigr)
  \nonumber\\
  &\qquad+\frac{1}{\epsilon}\Bigl(-\frac{4N_c(20N_c+3n)}{9}\pi^2-64N_c^2\zeta_3+\frac{5904N_c^3-(45N_c^2-275)n}{27N_c}\Bigr)\Bigr],
  \nonumber\\
  Z^{(2)}_{BB}\big|_{\rm loc}
  &=\frac{a^2}{\epsilon}\Bigl[\frac{395N_c^3+71n}{27N_c}-\frac{11N_c^3+2n}{18N_c}\pi^2+10N_c^2\zeta_3\Bigr],
  \nonumber\\
  Z^{(2)}_{qg}\big|_{\rm loc}
  &=n\,a^2\Bigl[-\frac{2(13N_c+4n)}{9\epsilon^2}+\frac{1}{\epsilon}\Bigl(\frac{20N_c}{9}\pi^2-\frac{1195N_c^2-27}{27N_c}\Bigr)\Bigr],
  \nonumber\\
  Z^{(2)}_{Bg}\big|_{\rm loc}
  &=-\frac{8\pi N_c^3\zeta_3}{\epsilon}\,a^2 .
  \label{eq:two-loop-local-gluon}
\end{align}
The local parts of the $B$ row also contain the finite completion~\eqref{eq:two-loop-completion}.

\paragraph{The soft quark--antiquark pair, $J_L=d-6$.}
The double-soft residues of the $qB$ and $gB$ elements multiply the complete Born kernel and are, through order
$\epsilon^0$,
\begin{align}
  Z^{(2)}_{qB}
  &\supset\frac{8n\,a^2}{3\kappa_d}
  \Bigl[\frac1{\epsilon^2}-\frac{8}{3\epsilon}+\frac{52}{9}-\frac{\pi^2}{2}\Bigr]\frac{1}{J_L-d+6},
  \nonumber\\
  Z^{(2)}_{gB}
  &\supset\frac{4C_Aa^2}{\kappa_d}
  \Bigl[\frac1{\epsilon^3}-\frac{11}{3\epsilon^2}+\frac{1}{\epsilon}\Bigl(\frac{67}{9}-\frac{3\pi^2}{2}\Bigr)
  -\frac{422}{27}+\frac{11\pi^2}{6}-\frac{50}{3}\zeta_3\Bigr]\frac{1}{J_L-d+6}.
  \label{eq:two-loop-double-soft}
\end{align}
The $qB$ residue and the soft-pair coefficient $t_{n_f}$ of Eq.~\eqref{eq:soft-pair-counterterm-generic} are values of the
same Mellin numerator at $J_L=d-6$ and at $J_L=2-d$. The $q$ and $g$ columns also have a pole at $J_L=d-6$, with a
residue that begins at order $\epsilon^3$ and does not enter the generator.

\paragraph{Three collinear partons, $J_L=10-3d$.}
The residues of the $Bq$ and $Bg$ elements are
\begin{equation}
  Z^{(2)}_{Bq}\supset\frac{\pi C_Fa^2\,e^{-L_\kappa\epsilon}}{J_L-10+3d}\sum_{k=-3}^{0}p_k\,\epsilon^k,
  \qquad
  Z^{(2)}_{Bg}\supset\frac{\pi C_Aa^2\,e^{-L_\kappa\epsilon}}{J_L-10+3d}\sum_{k=-3}^{0}p_k^g\,\epsilon^k,
  \label{eq:two-loop-triple-collinear}
\end{equation}
truncated at $\epsilon^0$, with $p_{-3}=p_{-3}^g=-4N_c^2$ and
\begin{align}
  p_{-2}&=-\frac{4\bigl[9N_c^3+(N_c^2+1)n\bigr]}{3N_c},
  \nonumber\\
  p_{-1}&=\frac{27N_c^2-8}{3}\,\pi^2-\frac{2\bigl[539N_c^3-45N_c+(28N_c^2+54)n\bigr]}{9N_c},
  \nonumber\\
  p_0&=\frac{221N_c^4-54N_c^2+18+(23N_c^3+19N_c)n}{9N_c^2}\,\pi^2
  +\frac{4(79N_c^4-34N_c^2-2)}{N_c^2}\,\zeta_3
  \nonumber\\
  &\quad-\frac{24527N_c^4-2862N_c^2+351+(1066N_c^3+2610N_c)n}{27N_c^2},
  \nonumber\\
  p^g_{-2}&=-\frac{4\bigl[11N_c^3+(N_c^2+3)n\bigr]}{3N_c},
  \nonumber\\
  p^g_{-1}&=\frac{35N_c^2}{3}\,\pi^2-\frac{4\bigl[335N_c^4+(5N_c^3+63N_c)n+4n^2\bigr]}{9N_c^2},
  \nonumber\\
  p^g_0&=\frac{121N_c^3+(5N_c^2+27)n}{3N_c}\,\pi^2+444N_c^2\zeta_3
  \nonumber\\
  &\quad-\frac{2\bigl[16126N_c^5-(133N_c^4-3056N_c^2-27)n+184N_cn^2\bigr]}{27N_c^3}.
  \label{eq:two-loop-triple-collinear-coefficients}
\end{align}

\section{Explicit expressions for the generator}
\label{app:entries}

The expressions below are given in $\overline{\rm MS}$ for SU$(N_c)$ with $C_A=N_c$, $C_F=(N_c^2-1)/(2N_c)$ and $n=2T_Fn_f$, with
$a=a(\mu_D)$, and in the coordinates $\bm D_\cap$ unless stated otherwise. We write
\begin{equation}
  \mathcal C_{AF}\equiv C_A^2+C_F^2,
  \qquad
  \Delta\equiv5N_c^4-2N_c^2+1=4N_c^2\,\mathcal C_{AF},
  \label{eq:entries-constants}
\end{equation}
and $L_\kappa=\gamma_E+\ln\pi$ as in Section~\ref{sec:two-loop-renormalization}. The ancillary file contains all
matrix elements, together with the counterterms of Appendix~\ref{app:two-loop-renormalization} and the boundary functions of
Appendix~\ref{app:boundary-rows}.

\subsection{One loop}
\label{app:entries-one-loop}

In $\bm D_\cap$ all nine elements of the one-loop generator are nonzero,
\begin{equation}
  \begin{gathered}
    \Gamma^{(1)}=
    \begin{pmatrix}
      C_Ff_\perp&-C_Af_\perp&-8C_F/\pi\\
      C_Ff_\parallel&-C_Af_\parallel&8C_A/\pi\\
      \ell_\perp&\ell_\parallel&6C_A
    \end{pmatrix},
    \\
    f_\perp=\frac{4\left(nC_F+C_FC_A+2nC_A\right)}{3\mathcal C_{AF}},
    \qquad
    f_\parallel=\frac{4\left(2nC_F-nC_A-C_A^2\right)}{3\mathcal C_{AF}},
  \end{gathered}
  \label{eq:A-cap}
\end{equation}
with the $\log$ row
\begin{equation}
  \begin{aligned}
    \ell_\perp&=\frac{\pi C_F}{9\mathcal C_{AF}}\Bigl[6nC_F+23nC_A+90C_FC_A-125C_A^2+24\pi^2C_A\left(C_A-C_F\right)\Bigr],
    \\
    \ell_\parallel&=\frac{\pi}{9\mathcal C_{AF}}\Bigl[\left(90-24\pi^2\right)C_F^3+\left(9+6\pi^2\right)C_F^2C_A
    \\
    &\quad-6nC_FC_A-23nC_A^2+\left(134-18\pi^2\right)C_A^3\Bigr].
  \end{aligned}
  \label{eq:A-cap-log-row}
\end{equation}
The upper rows of $\Gamma^{(1)}$ vanish on $(C_A,C_F,0)$, which is the Born boundary function at $\mu_D=\mu_b$ from Appendix~\ref{app:dis-row}, so at
order $a$ it mixes only into its $\log$ component, through
$C_A\ell_\perp+C_F\ell_\parallel=\pi C_F[C_A(1+2\pi^2/3)+C_F(10-8\pi^2/3)]$, in which the terms in $n$ cancel.
The coordinates $\bm D_H=(1+aF)\bm D_\cap$ of Section~\ref{subsec:generator} use
\begin{equation}
  F=\frac1\pi
  \begin{pmatrix}
    0&0&-6C_F\\
    \ell_\perp&0&6C_A\\
    0&0&-\ell_\parallel
  \end{pmatrix}.
  \label{eq:F}
\end{equation}
By Eq.~\eqref{eq:basis-change}, $[F,\mathcal J_0]$ cancels the $\log$ row of $\Gamma^{(1)}$ and adds $-6C_F$ and $6C_A$ to
its $(\perp,\parallel)$ and $(\parallel,\parallel)$ elements, so that the block of $\Gamma^{(1)}_H$ in
Eq.~\eqref{eq:one-loop-generator-H} is
\begin{equation}
  \begin{pmatrix}
    h_{\perp\perp}&h_{\perp\parallel}\\
    h_{\parallel\perp}&h_{\parallel\parallel}
  \end{pmatrix}
  =
  \begin{pmatrix}
    C_Ff_\perp&-C_Af_\perp-6C_F\\
    C_Ff_\parallel&6C_A-C_Af_\parallel
  \end{pmatrix}
  =P_\cap
  \begin{pmatrix}
    0&-8n/3\\
    6C_F&2(11C_A+2n)/3
  \end{pmatrix}
  P_\cap^{-1},
  \label{eq:h-block}
\end{equation}
with the rotation $P_\cap$ of Section~\ref{subsec:separation}.

\subsection{Two loops}
\label{app:entries-two-loop}

The elements of $\Gamma^{(2)}$ other than the $(\perp,\log)$ and $(\parallel,\log)$ entries in Eq.~\eqref{eq:B-log-column} are
\begin{align}
  \Gamma^{(2)}_{\perp\perp}={}&-\frac{4(N_c^2-1)N_c\pi^{2}}{9\Delta}\bigl[57N_c^{3}+5N_c+(8N_c^{2}+8)n\bigr]
  \nonumber\\
  &+\frac{16(N_c^2-1)(3N_c^{2}-1)}{\Delta}\,\zeta_3
  \nonumber\\
  &+\frac{2(N_c^2-1)}{27N_c\Delta}\Bigl[1638N_c^{5}-27N_c^{3}+81N_c
  \nonumber\\
  &\qquad+(1047N_c^{4}+57N_c^{2}+76)n-208N_c^{3}n^{2}\Bigr],
  \label{eq:B-perp-perp}
\end{align}
\begin{align}
  \Gamma^{(2)}_{\perp\parallel}={}&-\frac{N_c^2-1}{3}\,L_\kappa^{3}
  -\frac{9N_c^{3}-9N_c+(6N_c^{2}-2)n}{3N_c}\,L_\kappa^{2}
  \nonumber\\
  &+\left(\frac{17(N_c^2-1)}{6}\,\pi^{2}
  -\frac{467N_c^{3}-467N_c+(130N_c^{2}-18)n}{9N_c}\right)L_\kappa
  \nonumber\\
  &+\frac{\pi^{2}}{9N_c\Delta}\Bigl[411N_c^{7}-517N_c^{5}+221N_c^{3}-115N_c
  \nonumber\\
  &\qquad+(304N_c^{6}-62N_c^{4}+60N_c^{2}-6)n\Bigr]
  \nonumber\\
  &+\frac{2(N_c^2-1)(245N_c^{6}-62N_c^{4}+N_c^{2}+12)}{3N_c^{2}\Delta}\,\zeta_3
  \nonumber\\
  &-\frac{1}{27N_c^{2}\Delta}\Bigl[29627N_c^{8}-40468N_c^{6}+16986N_c^{4}-6064N_c^{2}-81
  \nonumber\\
  &\qquad+(14758N_c^{7}-5170N_c^{5}+2886N_c^{3}-234N_c)n-832N_c^{6}n^{2}\Bigr],
  \label{eq:B-perp-parallel}
\end{align}
\begin{align}
  \Gamma^{(2)}_{\parallel\perp}={}&\frac{4(N_c^2-1)(N_c^{2}+1)\pi^{2}}{9N_c\Delta}\bigl[4N_c^{3}+9N_c-(4N_c^{2}-4)n\bigr]
  \nonumber\\
  &-\frac{16(N_c^2-1)(N_c^{2}+1)}{\Delta}\,\zeta_3
  \nonumber\\
  &-\frac{2(N_c^2-1)}{27N_c\Delta}\Bigl[801N_c^{5}-18N_c^{3}+351N_c
  \nonumber\\
  &\qquad-(676N_c^{4}-366N_c^{2}-36)n+(104N_c^{3}-104N_c)n^{2}\Bigr],
  \label{eq:B-parallel-perp}
\end{align}
\begin{align}
  \Gamma^{(2)}_{\parallel\parallel}={}&\frac{2N_c^{2}}{3}\,L_\kappa^{3}
  +\frac{2\bigl[9N_c^{3}+(N_c^{2}+1)n\bigr]}{3N_c}\,L_\kappa^{2}
  \nonumber\\
  &+\left(\frac{2\bigl[467N_c^{3}-(10N_c^{2}-28)n\bigr]}{9N_c}-\frac{17N_c^{2}}{3}\,\pi^{2}\right)L_\kappa
  \nonumber\\
  &-\frac{\pi^{2}}{9N_c^{2}\Delta}\Bigl[1042N_c^{8}-430N_c^{6}+236N_c^{4}+10N_c^{2}-18
  \nonumber\\
  &\qquad-(77N_c^{7}-123N_c^{5}+19N_c^{3}-21N_c)n\Bigr]
  \nonumber\\
  &-\frac{4(245N_c^{8}-92N_c^{6}+43N_c^{4}-6N_c^{2}+6)}{3N_c^{2}\Delta}\,\zeta_3
  \nonumber\\
  &+\frac{1}{27N_c^{2}\Delta}\Bigl[61729N_c^{8}-23392N_c^{6}+11318N_c^{4}+720N_c^{2}-351
  \nonumber\\
  &\qquad-(5064N_c^{7}-7108N_c^{5}+2208N_c^{3}-940N_c)n
  \nonumber\\
  &\qquad+(416N_c^{6}-416N_c^{4})n^{2}\Bigr],
  \label{eq:B-parallel-parallel}
\end{align}
\begin{align}
  \frac{1}{\pi}\,\Gamma^{(2)}_{\log\perp}={}&-\frac{(N_c^2-1)(N_c^{2}+1)(277N_c^{2}-106)}{45\Delta}\,\pi^{4}
  \nonumber\\
  &+\frac{(N_c^2-1)\pi^{2}}{27N_c\Delta}\Bigl[1232N_c^{5}+547N_c^{3}-369N_c
  \nonumber\\
  &\qquad-(222N_c^{4}+66N_c^{2}+48)n-(16N_c^{3}-24N_c)n^{2}\Bigr]
  \nonumber\\
  &+\frac{2(N_c^2-1)\zeta_3}{3N_c\Delta}\Bigl[106N_c^{5}-11N_c^{3}-81N_c
  \nonumber\\
  &\qquad-(44N_c^{4}-4N_c^{2}-12)n\Bigr]
  \nonumber\\
  &+\frac{N_c^2-1}{162N_c\Delta}\Bigl[12208N_c^{5}+6201N_c^{3}+7857N_c
  \nonumber\\
  &\qquad+(316N_c^{4}+14397N_c^{2}+405)n-(1568N_c^{3}+1152N_c)n^{2}\Bigr],
  \label{eq:B-log-perp}
\end{align}
\begin{align}
  \frac{1}{\pi}\,\Gamma^{(2)}_{\log\parallel}={}&\left(\frac{2\bigl[2858N_c^{3}-(295N_c^{2}-295)n\bigr]}{27N_c}
  -8N_c^{2}\pi^{2}-64N_c^{2}\zeta_3\right)L_\kappa
  \nonumber\\
  &+\frac{1561N_c^{8}-80N_c^{6}+765N_c^{4}-766N_c^{2}+212}{180N_c^{2}\Delta}\,\pi^{4}
  \nonumber\\
  &-\frac{\pi^{2}}{54N_c^{2}\Delta}\Bigl[11823N_c^{8}-3305N_c^{6}+2842N_c^{4}-1285N_c^{2}+369
  \nonumber\\
  &\qquad-(863N_c^{7}-261N_c^{5}+401N_c^{3}-107N_c)n
  \nonumber\\
  &\qquad-(64N_c^{6}-96N_c^{4})n^{2}\Bigr]
  \nonumber\\
  &-\frac{\zeta_3}{3N_c^{2}\Delta}\Bigl[3009N_c^{8}-1023N_c^{6}+576N_c^{4}-151N_c^{2}+81
  \nonumber\\
  &\qquad-(96N_c^{7}-254N_c^{5}+44N_c^{3}-54N_c)n\Bigr]
  \nonumber\\
  &+\frac{1}{324N_c^{2}\Delta}\Bigl[631148N_c^{8}-265791N_c^{6}+131451N_c^{4}-9513N_c^{2}+7857
  \nonumber\\
  &\qquad-(63879N_c^{7}-59463N_c^{5}+50945N_c^{3}-18401N_c)n
  \nonumber\\
  &\qquad+(6272N_c^{6}+4608N_c^{4})n^{2}\Bigr].
  \label{eq:B-log-parallel}
\end{align}
The last two contain the completion in Eq.~\eqref{eq:two-loop-completion}, with
\begin{subequations}
\label{eq:completion-constants}
\begin{align}
  \frac{1}{\pi}\,c_\perp={}&-\frac{(N_c^2-1)(N_c^{2}+1)(41N_c^{2}-38)}{45\Delta}\,\pi^{4}
  \nonumber\\
  &-\frac{(N_c^2-1)\pi^{2}}{27\Delta}\Bigl[509N_c^{4}+585N_c^{2}+144
  \nonumber\\
  &\qquad-(14N_c^{3}-86N_c)n-8n^{2}\Bigr]
  \nonumber\\
  &+\frac{2(N_c^2-1)\zeta_3}{3N_c\Delta}\Bigl[178N_c^{5}-9N_c^{3}-135N_c
  \nonumber\\
  &\qquad-(60N_c^{4}-12N_c^{2}-20)n\Bigr]
  \nonumber\\
  &+\frac{N_c^2-1}{324N_c\Delta}\Bigl[73589N_c^{5}+12474N_c^{3}+32157N_c
  \nonumber\\
  &\qquad-(39396N_c^{4}-31962N_c^{2}+5346)n-5440N_cn^{2}\Bigr],
\end{align}
\begin{align}
  \frac{1}{\pi}\,c_\parallel={}&\left(\frac{2858N_c^{3}-(295N_c^{2}-295)n}{27N_c}
  -4N_c^{2}\pi^{2}-40N_c^{2}\zeta_3\right)L_\kappa
  \nonumber\\
  &-\frac{1177N_c^{8}-596N_c^{6}+213N_c^{4}+158N_c^{2}-76}{180N_c^{2}\Delta}\,\pi^{4}
  \nonumber\\
  &+\frac{\pi^{2}}{54N_c^{2}\Delta}\Bigl[3846N_c^{8}-1309N_c^{6}+1388N_c^{4}-297N_c^{2}-144
  \nonumber\\
  &\qquad-(541N_c^{7}-333N_c^{5}+15N_c^{3}+41N_c)n-32N_c^{4}n^{2}\Bigr]
  \nonumber\\
  &-\frac{\zeta_3}{3N_c^{2}\Delta}\Bigl[1637N_c^{8}-361N_c^{6}+302N_c^{4}-261N_c^{2}+135
  \nonumber\\
  &\qquad-(120N_c^{7}-190N_c^{5}-28N_c^{3}-38N_c)n\Bigr]
  \nonumber\\
  &-\frac{1}{648N_c^{2}\Delta}\Bigl[204091N_c^{8}+23632N_c^{6}-25262N_c^{4}+51840N_c^{2}-32157
  \nonumber\\
  &\qquad-(271894N_c^{7}-101462N_c^{5}+15402N_c^{3}+14422N_c)n
  \nonumber\\
  &\qquad-21760N_c^{4}n^{2}\Bigr].
\end{align}
\end{subequations}
The remaining element is
\begin{align}
  \Gamma^{(2)}_{\log\log}={}&-\frac{2N_c^{2}}{3}\,L_\kappa^{3}
  -\frac{2\bigl[9N_c^{3}+(N_c^{2}+1)n\bigr]}{3N_c}\,L_\kappa^{2}
  \nonumber\\
  &+\left(\frac{17N_c^{2}}{3}\,\pi^{2}-\frac{2\bigl[467N_c^{3}-(10N_c^{2}-28)n\bigr]}{9N_c}\right)L_\kappa
  \nonumber\\
  &+\frac{100N_c^{3}-(N_c^{2}-9)n}{9N_c}\,\pi^{2}+\frac{124N_c^{2}}{3}\,\zeta_3
  \nonumber\\
  &-\frac{2\bigl[4149N_c^{3}+(13N_c^{2}+286)n\bigr]}{27N_c}.
  \label{eq:B-log-log}
\end{align}
The elements $\Gamma^{(2)}_{\perp\parallel}$, $\Gamma^{(2)}_{\parallel\parallel}$, and $\Gamma^{(2)}_{\log\log}$ are given for
$\zeta_q=\zeta_g=0$ in Eq.~\eqref{eq:coordinate-shift}, whereas the sum
\begin{align}
  \Gamma^{(2)}_{\parallel\parallel}+\Gamma^{(2)}_{\log\log}={}&-\frac{2\pi^{2}}{9N_c^{2}\Delta}\Bigl[271N_c^{8}-115N_c^{6}+68N_c^{4}+5N_c^{2}-9
  \nonumber\\
  &\qquad-(36N_c^{7}-38N_c^{5}-6N_c)n\Bigr]
  \nonumber\\
  &-\frac{8(15N_c^{8}-5N_c^{6}+2N_c^{4}-N_c^{2}+1)}{N_c^{2}\Delta}\,\zeta_3
  \nonumber\\
  &+\frac{1}{27N_c^{2}\Delta}\Bigl[20239N_c^{8}-6796N_c^{6}+3020N_c^{4}+720N_c^{2}-351
  \nonumber\\
  &\qquad-(5194N_c^{7}-4300N_c^{5}+1090N_c^{3}-368N_c)n
  \nonumber\\
  &\qquad+(416N_c^{6}-416N_c^{4})n^{2}\Bigr]
  \label{eq:B-invariant-sum}
\end{align}
does not depend on this choice. The combination of intersection residues fixed by the regularity of
the $(\log,\parallel)$ entry of $\Gamma^{(2)}_\epsilon$ in Section~\ref{subsec:generator} is
\begin{align}
  \zeta_B+\pi\bigl(C_F\zeta_q+C_A\zeta_g\bigr)
  ={}&\frac{2N_c^2}{3}\,L_\kappa^3+\frac{2\bigl[9N_c^3+(N_c^2+1)n\bigr]}{3N_c}\,L_\kappa^2
  \nonumber\\
  &+\left(\frac{2\bigl[467N_c^3-(10N_c^2-28)n\bigr]}{9N_c}-\frac{17N_c^2}{3}\,\pi^2\right)L_\kappa
  \nonumber\\
  &+\frac{9N_c^3+(N_c^2+1)n}{9N_c}\,\pi^2+\frac{4N_c^2}{3}\,\zeta_3,
  \label{eq:zeta-B}
\end{align}
at which the $(\log,\log)$ element of $\mathsf K_2$ has no pole at $\delta=0$. It does not enter the generator,
but it enters the two-loop boundary function in Appendix~\ref{app:dis-row}.

\subsection{Coordinates \texorpdfstring{$\bm D_H$}{D\_H} and trajectories}
\label{app:entries-trajectories}

In $\bm D_H$, the $(\parallel,\log)$ entry of the two-loop generator is given in
Eq.~\eqref{eq:one-loop-generator-H}, and the $(\perp,\log)$ entry is
\begin{align}
  (\Gamma^{(2)}_H)_{\perp\log}
  ={}&\frac{1}{9\pi N_c^2\Delta}\Bigl[-4(N_c^2-1)\bigl(590N_c^6-153N_c^4+144N_c^2-45\bigr)
  \nonumber\\
  &+16N_c^3\bigl(41N_c^4-35N_c^2+6\bigr)n
  \nonumber\\
  &+48(N_c^2-1)\bigl(4N_c^6-N_c^4+2N_c^2-1\bigr)\pi^2\Bigr],
  \label{eq:BH-perp-log}
\end{align}
the other elements of $\Gamma^{(2)}_H$ follow from Eq.~\eqref{eq:basis-change}. The coefficients of $\alpha_s^2$ in the
trajectories~\eqref{eq:two-loop-trajectories} are, in $\bm D_\cap$,
\begin{align}
  \pi^2r^{(2)}_s
  ={}&-\frac{55N_c^5+(6N_c^2-4)n}{144N_c^3}\,\pi^2
  -\frac{3N_c^2}{4}\,\zeta_3
  \nonumber\\
  &+\frac{2104N_c^9-(433N_c^8-303N_c^6+72N_c^4)n+4N_c^3(N_c^2-1)^2n^2+4(N_c^2-1)^2n^3}{432N_c^7},
  \nonumber\\
  \pi^2r^{(2)}_\perp
  ={}&-\frac{(N_c^2-1)\left[22N_c^3+9N_c-(4N_c^2+4)n\right]}{72N_c^3}\,\pi^2
  +\frac{N_c^2-1}{2N_c^2}\,\zeta_3
  \nonumber\\
  &+\frac{N_c^2-1}{432N_c^7}\Bigl[495N_c^7+351N_c^5+(246N_c^6-144N_c^4)n
  \nonumber\\
  &-8(N_c^2-1)(N_c^3+n)n^2\Bigr].
  \label{eq:second-order-trajectories}
\end{align}

\section{Boundary functions at one and two loops}
\label{app:boundary-rows}

\subsection{The quark source in DIS}
\label{app:dis-row}

The boundary function $\bm G_f$ of Eq.~\eqref{eq:dis-factorization} is renormalized by Eq.~\eqref{eq:single-product}, with $Z_{\rm src}$ from
the energy-flow detector~\eqref{eq:energy-flow-detector} and $Z_D$ of Appendix~\ref{app:two-loop-renormalization}, and
written in the regular basis. Since the source factor is common to every detector, the ratio of $\bm G_f$ to the
energy-flow function $s_E$ of the same source contains no $Z_{\rm src}$, no rapidity regulator and no $\nu$, and depends on
$\mu_D$ only through the detector evolution. Evolved to $\mu_D=\mu_b$ with the evolution through two loops,
including the running of $a(\mu_D)$, the ratio is independent of $b$,
\begin{equation}
  \bm G_f(b;\mu_b)=s_E(b)\Bigl[\bigl(C_A,C_F,0\bigr)+a\bm R_1+a^2\bm R_2\Bigr]+\mathcal O(a^3),
  \qquad
  a=a(\mu_b),
  \label{eq:boundary-row}
\end{equation}
in $\bm D_\cap$. The dependence on $L_b$ cancels separately in every power of $L_b$.
The cancellation requires $\zeta_q=\zeta_g=0$, the value~\eqref{eq:zeta-B} of $\zeta_B$, and the $\log$ row of $\Gamma^{(2)}$ with the
completion~\eqref{eq:two-loop-completion}, which the transport between $Q$ and $\mu_b$ contains at order $a^2$. The
constants are therefore those at $\mu_D=Q$ and $L_b=0$,
\begin{equation}
  \bm R_1=\bm G_1-e_1\bm G_0,
  \qquad
  \bm R_2=\bm G_2-e_1\bm G_1-\bigl(e_2-e_1^2\bigr)\bm G_0,
  \label{eq:ratio-coefficients}
\end{equation}
where $\bm G_\ell$ are the regular components of the renormalized matrix element and $e_\ell$ the coefficients of the
energy-flow function, both at $\mu=\mu_D=\nu=Q$ and $L_b=0$ in the rapidity regulator of
Section~\ref{sec:two-loop-renormalization}. At one loop $e_1=C_F(4-4\pi^2/3)$ and
\begin{equation}
  \begin{gathered}
    \bm R_1=C_F\bigl(C_A\sigma_E-C_FX,\;C_F\sigma_E+C_AX,\;\pi c_{\log}\bigr),
    \\
    \sigma_E=\frac{4\pi^2}{3}-3,
    \qquad
    X=1+\frac{\pi^2}{3},
    \qquad
    c_{\log}=\frac32C_F+C_A\Bigl(\frac{13}{2}-\frac{\pi^2}{4}-\frac{22}{3}\zeta_3\Bigr).
  \end{gathered}
  \label{eq:R1}
\end{equation}
At two loops
\begin{align}
  e_2={}&(N_c^2-1)\Bigl\{\frac{49777N_c^2-1251-8924N_cn}{864N_c^2}-\frac{727N_c^2-126-91N_cn}{108N_c^2}\,\pi^2
  -\frac{19N_c^2+280}{720N_c^2}\,\pi^4
  \nonumber\\
  &-\frac{103N_c^2-111-16N_cn}{6N_c^2}\,\zeta_3\Bigr\},
  \label{eq:e2}
\end{align}
and
\begin{align}
  R_{2,\perp}={}&(N_c^2-1)\Bigl\{\frac{1429(N_c^2-1)+590N_cn}{54N_c}\,L_\kappa
  -\frac{N_c^2-1}{N_c}\left(\pi^2+8\zeta_3\right)L_\kappa
  \nonumber\\
  &+\frac{155N_c^4-77N_c^2+46}{360N_c^3}\,\pi^4
  -\frac{111N_c^4+143N_c^2-126-44N_c^3n}{72N_c^3}\,\pi^2
  \nonumber\\
  &-\frac{638N_c^4+109N_c^2-189+160N_c^3n}{18N_c^3}\,\zeta_3
  \nonumber\\
  &-\frac{124699N_c^4-255910N_c^2+46575+(79640N_c^3-6480N_c)n}{2592N_c^3}\Bigr\},
  \nonumber\\
  R_{2,\parallel}={}&(N_c^2-1)\Bigl\{-\frac{2858N_c^3-(295N_c^2-295)n}{54N_c^2}\,L_\kappa
  +2N_c\left(\pi^2+8\zeta_3\right)L_\kappa
  \nonumber\\
  &+\frac{15N_c^4-N_c^2+3}{60N_c^3}\,\pi^4
  -\frac{79N_c^4-170N_c^2+6-(11N_c^3-11N_c)n}{36N_c^3}\,\pi^2
  \nonumber\\
  &+\frac{916N_c^4+243N_c^2+207-(80N_c^3-80N_c)n}{18N_c^3}\,\zeta_3
  \nonumber\\
  &+\frac{172039N_c^4-44352N_c^2-11691-(11810N_c^3-18290N_c)n}{1296N_c^3}\Bigr\},
  \nonumber\\
  R_{2,\log}={}&(N_c^2-1)\,\pi\Bigl\{\Bigl[\frac{7\bigl[281(N_c^2-1)n-2506N_c^3\bigr]}{324N_c^2}
  +\frac{8N_c}{45}\,\pi^4+12N_c\,\zeta_3\Bigr]L_\kappa
  \nonumber\\
  &-\frac{45N_c^4+430N_c^2-132}{36N_c^3}\,\pi^2\zeta_3
  \nonumber\\
  &-\frac{2209N_c^4-903N_c^2-1071-(104N_c^3+142N_c)n}{4320N_c^3}\,\pi^4
  \nonumber\\
  &-\frac{9432N_c^4-20273N_c^2+999-(1340N_c^3+702N_c)n}{1296N_c^3}\,\pi^2
  \nonumber\\
  &-\frac{10817N_c^4-20745N_c^2+108-(488N_c^3+1050N_c)n}{216N_c^3}\zeta_3
  +\frac{124N_c^4+430N_c^2+75}{10N_c^3}\zeta_5
  \nonumber\\
  &+\frac{6218751N_c^4-1150020N_c^2-823527}{15552N_c^3}-\frac{(203416N_c^2-113957)n}{3888N_c^2}\Bigr\}.
  \label{eq:R2}
\end{align}
They contain $\pi$, $\zeta_3$, $\zeta_5$, and $L_\kappa$. The $\log$ component receives the $\mathcal O(\delta)$
remainder in the $B$ column of $Z_D^{(2)}$, while the unconstrained higher-order coefficients of
Section~\ref{subsec:closure} do not enter.
Rotating into $\bm D_H$ gives
\begin{equation}
  \bm R_1^H=\bm R_1+\bigl(0,\;C_A\ell_\perp/\pi,\;0\bigr),
  \qquad
  \bm R_2^H=\bm R_2+\bm R_1F^T,
  \label{eq:R-H}
\end{equation}
with $\ell_\perp$ and $F$ of Appendix~\ref{app:entries-one-loop}.

\paragraph{Energy-flow function in the scheme of the beam function.}
In a prediction $s_E$ is taken in the rapidity scheme of the TMD beam function. In the exponential
regulator~\cite{Li:2016axz} it is the product of the TMD soft function and the jet function of the back-to-back
energy--energy correlator~\cite{Luo:2019hmp}, and depends on $\nu$ only through $\ln(\nu Q/\mu^2)$. At $\mu=\mu_b$ and
$\nu=\mu_b^2/Q$ all logarithms vanish, and
\begin{equation}
  \begin{aligned}
    s_E={}&1+a s_1+a^2s_2,
    \qquad
    s_1=C_F\Bigl(4-\frac{5\pi^2}{3}\Bigr),
    \\
    s_2={}&C_F^2\Bigl(\frac{139}{24}-6\pi^2+\frac{37\pi^4}{18}-74\zeta_3\Bigr)
    +C_FC_A\,\frac{33365-8820\pi^2+36\pi^4+4896\zeta_3}{648}
    \\
    &+C_Fn\,\frac{684\pi^2+1440\zeta_3-2653}{324}.
  \end{aligned}
  \label{eq:sE}
\end{equation}
With the two-loop hard function~\cite{Becher:2006mr} and the two-loop TMD beam function in the same
scheme~\cite{Luo:2019hmp}, the boundary function then enters as
\begin{equation}
  \begin{gathered}
    \bm G_f(b;\mu_b)=\bigl(C_A,C_F,0\bigr)+a\bm g_1+a^2\bm g_2+\mathcal O(a^3),
    \\
    \bm g_1=s_1\bigl(C_A,C_F,0\bigr)+\bm R_1,
    \qquad
    \bm g_2=s_2\bigl(C_A,C_F,0\bigr)+s_1\bm R_1+\bm R_2.
  \end{gathered}
  \label{eq:row-exponential}
\end{equation}
At one loop,
$\bm g_1=C_F(C_AF_f-C_FX,\,C_FF_f+C_AX,\,\pi c_{\log})$ with $F_f=1-\pi^2/3$, and in $\bm D_H$ its $\parallel$
component gains $C_A\ell_\perp/\pi$, giving the one-loop boundary function.

Scheme independence of the beam-function and $s_E$ product relates the analytic- and exponential-regulator
beam functions by $1+ac_1+a^2c_2$, with $c_1=s_1-e_1=-\pi^2C_F/3$ and $c_2=s_2-e_2-e_1c_1$. The combination
$c_2-c_1^2/2$ is free of $C_F^2$, consistent with Wilson-line exponentiation.

\subsection{Quark and gluon jets}
\label{app:jet-rows}

The measured jet functions $\bm G_i^J$ of Eq.~\eqref{eq:jet-factorization} are renormalized by Eq.~\eqref{eq:single-product} with a
scalar source factor and $Z_D$ of Appendix~\ref{app:two-loop-renormalization}. The rapidity
divergences of the collinear and collinear-soft parts cancel within $\bm G_i^J$, which therefore does not depend on
$\nu$. We subtracted the poles of the bare one-loop jet functions in a scheme local in $J_L$ and converted the result to
$\overline{\rm MS}$. At this order the conversion is a constant change of coordinates that shifts only the $\log$
components. At $\mu=\mu_D=\mu_b$ the quark and gluon jet functions are, in $\bm D_\cap$,
\begin{equation}
  \bm G_i^J(b;\mu_b)=\bm v_i+a\bm w_i+\mathcal O(a^2),
  \qquad
  \bm v_q=\bigl(C_A,C_F,0\bigr),
  \qquad
  \bm v_g=\bigl(-C_F,C_A,0\bigr),
  \label{eq:jet-row}
\end{equation}
with
\begin{align}
  \bm w_q={}&C_F\bigl(C_A\sigma_J-C_FX,\;C_F\sigma_J+C_AX,\;\pi c_{\log}\bigr),
  \qquad
  \sigma_J=1-\frac{\pi^2}{6},
  \nonumber\\
  \bm w_g={}&\Bigl(C_A\Bigl(\frac{2n}{3}-\frac{\pi^2}{6}C_F\Bigr),\;\frac{2n}{3}C_F+\frac{\pi^2}{6}C_A^2,\;\pi c_g\Bigr),
  \nonumber\\
  c_g={}&C_A^2\Bigl(\frac{395}{54}-\frac{11\pi^2}{36}-\frac{22}{3}\zeta_3\Bigr)
  +nC_A\Bigl(\frac{71}{54}-\frac{\pi^2}{18}\Bigr)-nC_F\Bigl(\frac{56}{27}-\frac{\pi^2}{9}\Bigr),
  \label{eq:jet-row-coefficients}
\end{align}
and $X$ and $c_{\log}$ of Eq.~\eqref{eq:R1}. In $\bm D_H$, the $\parallel$ component of $\bm G_i^{J,H}$ gains $aC_A\ell_\perp/\pi$ for the quark and $-aC_F\ell_\perp/\pi$ for the gluon. At a source scale
$\mu\neq\mu_b$ and fixed $\mu_D=\mu_b$ the coefficient $\bm w_i$ gains
\begin{equation}
  \begin{gathered}
  \bigl[C_i\bigl(2L_bL_R-L_b^2\bigr)+2B_iL_b\bigr]\bm v_i,
  \\
  L_b=\ln\frac{\mu^2b^2}{b_0^2}=2\ln\frac{\mu}{\mu_b},
  \quad
  L_R=\ln\frac{\mu^2}{Q_R^2},
  \quad
  B_q=\frac32C_F,
  \quad
  B_g=\frac{\beta_0}{2},
  \end{gathered}
  \label{eq:jet-row-scale}
\end{equation}
with $C_q=C_F$ and $C_g=C_A$, and the recoil exponent $S_i$ of Section~\ref{subsec:resummed} resums these logarithms.

The quark jet function differs from the DIS boundary function $\bm g_1$ of Eq.~\eqref{eq:row-exponential} by
$(\pi^2/6)C_F(C_A,C_F,0)$, a multiple of the Born matrix element. At one loop the two quark sources thus have
the same detector content and differ only in the normalization of the source.

\paragraph{One-point energy correlator.}
The boundary function of the OPEC in Section~\ref{subsec:resummed} follows at one loop from the jet function and the in-jet soft
function of Ref.~\cite{Kang:2017glf}. The coefficient of the term $T_Fz(1-z)$ in the gluon jet function of that reference has to
be $2$ instead of the printed $1/2$ to reproduce the one-loop energy distribution of a gluon jet. The part of this distribution that is
not singular as $\chi\to0$ is added to the Born production as $(\alpha_s(\mu_{J,R})/2\pi)\,h_i^E(\hat\chi)/R$ with $\hat\chi\equiv\chi/R$ and
\begin{equation}
  \begin{aligned}
  h_q^E(\hat\chi)&=C_F(6-3\hat\chi),
  \\
  h_g^E(\hat\chi)&=C_A\Bigl(8-6\hat\chi+\frac83\hat\chi^2-\hat\chi^3\Bigr)-4T_Fn_f\Bigl(1-\frac32\hat\chi+\frac43\hat\chi^2-\frac12\hat\chi^3\Bigr),
  \end{aligned}
  \label{eq:opec-nonsingular}
\end{equation}
for $\hat\chi<1$. Its integral over $\hat\chi$ restores the energy sum per jet at one loop.

\subsection{Color-singlet sources}
\label{app:singlet-sources}

The scaling laws of Section~\ref{subsec:growth-laws} use the source functions of the quark current $\gamma^*\to q\bar q$ and of the
scalar $\phi\to gg$, integrated over the direction of the detector and normalized to the Born rate. The bare
one-loop matrix elements combine the real-emission amplitudes of $\gamma^*\to q\bar qg$~\cite{Weinzierl:2009nz} and of
$\phi\to ggg$ and $\phi\to gq\bar q$~\cite{Gehrmann-DeRidder:2005alt} in $d$ dimensions with the one-loop form factors
of the two currents. Their poles are removed by $Z_D^{(1)}$ at the intersection, and the one-loop source functions $\bm B_S$ entering
Eq.~\eqref{eq:singlet-rows} are, with $n=2T_Fn_f$,
\begin{equation}
  \begin{aligned}
  \bm B_I&=\Bigl(C_F\bigl(8\zeta_2-2\bigr),\;C_F\Bigl(\frac52-4\zeta_2\Bigr),\;\pi d_q^\cap\Bigr),
  \\
  \bm B_\phi&=\Bigl(-\frac{16n}{9},\;C_A\Bigl(\frac{389}{18}+4\zeta_2\Bigr)-\frac{7n}{3},\;\pi d_g^\cap\Bigr),
  \end{aligned}
  \label{eq:singlet-B}
\end{equation}
where the $\log$ components,
\begin{equation}
  \begin{aligned}
    d_q^\cap&=C_AC_F\Bigl(\frac{55}{8}-3\zeta_2-10\zeta_3\Bigr)+C_F^2\Bigl(\frac{15}{2}-6\zeta_2\Bigr),
    \\
    d_g^\cap&=C_A^2\Bigl(\frac{443}{24}-11\zeta_2-10\zeta_3\Bigr)
    +n\Bigl[C_A\Bigl(\frac{1}{27}+\frac23\zeta_2\Bigr)+C_F\Bigl(-\frac{179}{54}+\frac43\zeta_2\Bigr)\Bigr],
  \end{aligned}
  \label{eq:singlet-log}
\end{equation}
drop out of the scaling laws through order $a^2$ and enter first at order $a^{5/2}$, beyond N$^3$LL. The one-loop corrections to the total rates are
$\sigma^{(1)}_I=3C_F$ and $\sigma^{(1)}_\phi=(73C_A-14n)/3$~\cite{Gehrmann-DeRidder:2005alt}.

On the growing branch at $N\to1$, following Ref.~\cite{Kom:2012hd} by writing $\omega\equiv N-1=-\delta$ in this paragraph and
$f_\omega=[\omega/(\omega^2+32C_Aa)^{1/2}]^{1/2}$, the coefficient functions of the two sources projected onto the
growing direction are $f_\omega(1+k_\phi t+\tilde b_\phi t^2)$ for the scalar and $(C_F/C_A)f_\omega(1+k_It+\tilde b_It^2)$ for the quark
current~\cite{Kom:2012hd}, with $t=\sqrt{a}$ and
\begin{equation}
  \begin{aligned}
    k_\phi&=\frac{\sqrt{8C_A}}{576C_A^2}\bigl(-363C_A^2-30C_An+96C_Fn\bigr),
    \qquad
    k_I=\frac{\sqrt{8C_A}}{576C_A^2}\bigl(-267C_A^2+66C_An-96C_Fn\bigr),
    \\
    \tilde b_\phi&=C_A\Bigl(\frac{302201}{9216}-4\zeta_2\Bigr)-\frac{6331n}{2304}-\frac{529C_Fn}{144C_A}
    +\frac{11n^2}{768C_A}+\frac{C_Fn^2}{24C_A^2}-\frac{C_F^2n^2}{6C_A^3},
    \\
    \tilde b_I&=C_A\Bigl(-\frac{1223}{9216}+4\zeta_2\Bigr)+8C_F(1-\zeta_2)+\frac{5077n}{2304}
    \\
    &\quad-\frac{263C_Fn}{144C_A}+\frac{n^2}{2304C_A}-\frac{3C_Fn^2}{8C_A^2}+\frac{13C_F^2n^2}{18C_A^3}.
  \end{aligned}
  \label{eq:singlet-coefficient-functions}
\end{equation}
As $\omega\to0$, $f_\omega\to\omega^{1/2}(32C_Aa)^{-1/4}$, so the Born-normalized multiplicity of the scalar source is
proportional to $(32C_Aa)^{-1/4}(1+k_\phi t+\tilde b_\phi t^2)R_g$, with $R_g$ the coefficient of $\omega^{-1/2}$ in the growing
first moment. Its logarithmic derivative gives Eq.~\eqref{eq:msbar-growth}.

\section{Derivation of the BFKL color reduction}
\label{app:color-reduction}

Parameterizing any massless momentum $p_r^\mu$ and the projective null-cone section $n\cdot z=1$ around
the measured direction $\bar n$ by
\begin{equation}
  p_r^\mu=\frac{\xi_r\omega}{2}\Bigl(\bar n^\mu+\frac{\bm q_r^2}{\omega^2}n^\mu+\frac{2\bm q_{r\perp}^\mu}{\omega}\Bigr),
  \qquad
  z^\mu(\bm q)=\frac{1}{2}\Bigl(\bar n^\mu+\frac{\bm q^2}{\omega^2}n^\mu+\frac{2\bm q_\perp^\mu}{\omega}\Bigr),
  \qquad
  [\mathrm Dz]=\frac{\dd^{d_\perp}\bm q}{\omega^{d_\perp}},
  \label{eq:app-pr-param}
\end{equation}
gives $2z\cdot p_r=(\xi_r/\omega)|\bm q-\bm q_r|^2$ exactly. For a cross-sector pair with $r\in c$, $s\in\bar c$ at wide angle so $\bar n\cdot p_s$ is unsuppressed, and
$|\bm q_r|/\omega,\,|\bm q|/\omega\ll 1$, we have
$2p_r\cdot p_s=\xi_r\omega(\bar n\cdot p_s)[1+\mathcal O(|\bm q_r|/\omega)]$ and
$2z\cdot p_s=(\bar n\cdot p_s)[1+\mathcal O(|\bm q|/\omega)]$, so $\bar n\cdot p_s$ cancels and
\begin{equation}
  \frac{2p_r\cdot p_s}{(2z\cdot p_r)(2z\cdot p_s)}
  =\frac{\omega^2}{|\bm q-\bm q_r|^2}\bigl[1+\mathcal O(|\bm q_r|/\omega,\,|\bm q|/\omega)\bigr].
  \label{eq:app-angular-expansion}
\end{equation}
Inserting Eq.~\eqref{eq:app-angular-expansion} into the Fourier transform of
Eq.~\eqref{eq:bfkl-detector-action} with $-J_L/2=(d_\perp-\delta)/2$, shifting $\bm q'=\bm q-\bm q_r$,
and evaluating
\begin{equation}
  \int\dd^{d_\perp}\bm q'\,e^{-i\bm b\cdot\bm q'}\,|\bm q'|^{\delta-d_\perp}
  =2^{\delta}\pi^{d_\perp/2}\,\frac{\Gamma(\delta/2)}{\Gamma((d_\perp-\delta)/2)}\,b^{-\delta}
  \label{eq:app-fourier-identity}
\end{equation}
with $N_B=\Gamma(\delta)/\Gamma(\delta/2)^2$ yields
\[
  \widetilde\Omega_{rs}(J_L;\bm b)=e^{-i\bm b\cdot\bm q_r}\,\mathcal K_B(\delta,\omega b)+\text{power corrections},
\]
recovering Eq.~\eqref{eq:cross-sector-kernel} and $\mathcal K_B(0,\omega b)=\kappa_d/2$.

Splitting the pairwise sum in Eq.~\eqref{eq:impact-parameter-detectors} into $(c,c)$, $(c,\bar c)$, and
$(\bar c,\bar c)$ pairs: $(\bar c,\bar c)$ kernels are smooth in $\bm q$ and power suppressed at small
recoil, while the $(c,\bar c)$ sum is independent of $p_s$ and simplifies via global color conservation
$\sum_{s\in\bar c}\bm T_s=-\sum_{s\in c}\bm T_s=-\bm Q_c$, reproducing Eq.~\eqref{eq:color-reduction}.
Equation~\eqref{eq:app-angular-expansion} covers both collinear modes and small-angle soft endpoints
at $|\bm q_r|\sim 1/b$ and $\xi_r\to 0$, whose singularities are regulated by $\delta,\eta$. Wide-angle soft
partons inside $c$ have $|\bm q_r|\gg 1/b$, so direct detector insertions are power suppressed and they
enter at leading power only via collinear recoil, with scaleless zero-bin overlaps vanishing in the analytic
rapidity regulator.

\section{Reduction of cubic BFKL operators and higher-body mixing}
\label{app:higher-bfkl}

Higher-body BFKL operators built from $m\ge 3$ color-charge detectors $\mathcal N^{a_k}(z_k)$ contract with
an $\mathrm{SU}(N_c)$ invariant adjoint tensor $\mathcal C^{a_1\cdots a_m}$. For $m=3$, the invariant tensors
are the symmetric $d^{abc}$ and antisymmetric $f^{abc}$. Under charge conjugation $\mathsf C$
($t^a\mapsto\tilde t^a=-(t^a)^T$), $f^{abc}$ is invariant while $d^{abc}$ changes sign, so the $d^{abc}$
odderon operator is $\mathsf C$-odd and cannot mix with the $\mathsf C$-even basis $(D_q,D_g,D_B)$ to all
orders.

For the $\mathsf C$-even tensor $f^{abc}$ acting on a partonic state $|X\rangle$: when two legs hit the same
parton $r$ and the third hits $t$, antisymmetry and $[T_r^a,T_r^b]=if^{abd}T_r^d$ collapse the cubic
product onto the dipole structure of $D_B$, or a single-parton Casimir $(i/2)C_A C_r$ for $r=t$,
\begin{equation}
  f^{abc}T_r^a T_r^b T_t^c=\frac{i}{2}f^{abc}f^{abd}T_r^d T_t^c=\frac{i}{2}C_A\,\bm T_r\cdot\bm T_t,
  \label{eq:app-cubic-to-quadratic}
\end{equation}
provided the coincident-leg kernel matches $\mathcal K_B$ up to contact terms. When all three legs hit distinct
partons, no such triple exists for two-parton states. On three-parton color-singlet states,
where $\bm T_t=-\bm T_r-\bm T_s$, Eq.~\eqref{eq:app-cubic-to-quadratic} gives
$f^{abc}T_r^a T_s^b T_t^c=(i/2)C_A(\bm T_r\cdot\bm T_s-\bm T_r\cdot\bm T_s)=0$. On $\ge 4$-parton
states, $if^{abc}T_r^a T_s^b T_t^c$ is anti-Hermitian and signature-odd under $\bm T_r\mapsto -\bm T_r^*$,
so it cannot enter the Hermitian, signature-even mixing sector without an absorptive loop phase.

The first independent $\mathsf C$-even, signature-even candidate is therefore a quartic ($m=4$) operator.
Any quartic operator with vanishing two-body Born matrix elements decouples from two-loop closure on our
sources and enters only in higher-multiplicity sources or at higher loop order.

\section{Details of the fixed-\texorpdfstring{$N$}{N} matching and scaling-law derivations}
\label{app:fixed-n-and-scaling}

\subsection{Order-by-order fixed-\texorpdfstring{$N$}{N} conversion and Laurent matching}
\label{app:fixed-n-expansion}

In the factorization $\widehat Z=Z_{\overline{\rm MS}}\,\bm\Xi$ of Eq.~\eqref{eq:fixed-n-split}, the
$(q,g)$ block of $\bm\Xi_1$ arises from the shift $J_L=\delta-2+2\epsilon$ acting on the one-loop pole
coefficients, while the remaining elements are the finite values at fixed $\delta$ of the spin-pole
residues such as $\mathcal R_{gB}/\delta_D$ and $\mathcal R_{Bq}/\delta_B$. In $\bm\Xi_2$, only the
non-positive powers of $\epsilon$ in the spin-pole residues and the $\epsilon^0$ row completions of
$\mathsf M_2$ enter, whereas the negative-$\epsilon$ remainder enters $Z_{\overline{\rm MS}}$ alone, so
$\bm\Xi_2$ is exact in $\delta$ under the intersection conventions of Section~\ref{subsec:generator}.

Expanding $\bm\Xi^{-1}=\bm1+\sum_{n\ge 1}a^n\bar{\bm\Xi}_n$, with
\[
  \bar{\bm\Xi}_1=-\bm\Xi_1,
  \qquad
  \bar{\bm\Xi}_2=\bm\Xi_1^2-\bm\Xi_2,
  \qquad
  \bar{\bm\Xi}_3=-\bm\Xi_1^3+\bm\Xi_1\bm\Xi_2+\bm\Xi_2\bm\Xi_1-\bm\Xi_3,
\]
and using
$[\bm\Xi_n,\widehat{\mathcal J}]|_{qg}=0$ so that $\bm\Xi_3$ drops out of
$\Gamma^{(3)}_{\overline{\rm MS}}|_{qg}$, expanding Eq.~\eqref{eq:fixed-n-generator} order by order on
the $(q,g)$ block yields
\begin{equation}
  \begin{aligned}
    \Gamma^{(1)}_{\overline{\rm MS}}\big|_{qg}&=\widehat\Gamma^{(1)}\big|_{qg},
    \\
    \Gamma^{(2)}_{\overline{\rm MS}}\big|_{qg}&=\bigl\{\widehat\Gamma^{(2)}+[\bm\Xi_1,\widehat\Gamma^{(1)}]
    +[\widehat{\mathcal J},\bm\Xi_1]\,\bm\Xi_1-2\beta_0\bm\Xi_1\bigr\}_{qg},
    \\
    \Gamma^{(3)}_{\overline{\rm MS}}\big|_{qg}&=\Bigl\{\sum_{\substack{i+j+k=3\\ i\le2}}
    \bm\Xi_i\,\widehat\Gamma^{(j)}\,\bar{\bm\Xi}_k-4\beta_0\bm\Xi_2-2\beta_1\bm\Xi_1+2\beta_0\bm\Xi_1^2\Bigr\}_{qg},
  \end{aligned}
  \label{eq:fixed-n-generator-orders}
\end{equation}
with $\bm\Xi_0=\bar{\bm\Xi}_0=\bm1$, $\widehat\Gamma^{(0)}=\widehat{\mathcal J}$, and $\bm\Xi_3$ omitted
from $\bar{\bm\Xi}_3$. The one- and two-loop expressions also hold for the $BB$ element, because
$\widehat{\mathcal J}$ is diagonal and $[\bm\Xi_n,\widehat{\mathcal J}]$ has no diagonal elements. In four dimensions
($\kappa_d=\pi$), the $(q,g)$ block, the $B$ row and the $BB$ element of
$\widehat\Gamma^{(\ell)}=\mathsf T_0^{-1}\Gamma^{(\ell)}\mathsf T_0$ read
\begin{equation}
  \begin{aligned}
    \widehat\Gamma^{(\ell)}\big|_{qg}&=P_\cap^{-1}\Gamma^{(\ell)}\big|_{\perp\parallel}P_\cap+\frac{\pi}{\delta}\,\bm\vartheta^{(\ell)}(C_F,C_A),
    \\
    \widehat\Gamma^{(\ell)}\big|_{B,qg}&=\delta\,\Gamma^{(\ell)}_{\log\cdot}P_\cap+\pi\,\Gamma^{(\ell)}_{\log\log}(C_F,C_A)
    -\pi(0,1)P_\cap\,\widehat\Gamma^{(\ell)}\big|_{qg},
    \\
    \widehat\Gamma^{(\ell)}\big|_{BB}&=\Gamma^{(\ell)}_{\log\log}-\frac{\pi}{\delta}\,\Gamma^{(\ell)}_{\parallel\log},
  \end{aligned}
  \label{eq:fixed-n-qg-block}
\end{equation}
where $\bm\vartheta^{(\ell)}=P_\cap^{-1}\Gamma^{(\ell)}_{\cdot\log}$ is the $\log$ column in the flavor basis
$(D_q,D_g)$.

In the matching to Eq.~\eqref{eq:fixed-n-timelike}, the Mellin transform of a small-$x$ term
$x^{-1}\ln^k x$ at $N=1-\delta$ is $-k!/\delta^{k+1}$, so a term $[P^{(l)}_{ij}]_k\,x^{-1}\ln^k x$
contributes $2k!\,[P^{(l)}_{ij}]_k\,\delta^{-k-1}$ to $\Gamma^{(l+1)}_{\overline{\rm MS}}|_{qg}$. At three
loops, in $[\bm\Xi_1,\widehat\Gamma^{(2)}]|_{qg}$ the $(q,B)$ element of $\bm\Xi_1$ vanishes, whereas the
one-loop spin pole $\mathcal R_{gB}/\delta_D$ with
$\mathcal R_{gB}=-4/(\pi\epsilon)+\mathcal O(\epsilon^0)$ and $\delta_D=\delta+2\epsilon$ gives
\begin{equation}
  (\bm\Xi_1)_{qB}=0,
  \qquad
  (\bm\Xi_1)_{gB}=\frac{8}{\pi\delta^2}+\mathcal O(\delta^{-1}).
  \label{eq:Xi1-gB}
\end{equation}
Multiplying the $B$ row of $\widehat\Gamma^{(2)}$ in Eq.~\eqref{eq:fixed-n-qg-block} by the $(qg,B)$ block of
$\bm\Xi_1$ adds $8\Gamma^{(2)}_{\log\log}(C_F,C_A)$ at $\delta^{-2}$ and
$(8/\pi)\Gamma^{(2)}_{\log\cdot}P_\cap$ at $\delta^{-1}$ to the gluon row, yielding
Eq.~\eqref{eq:fixed-n-three-loop-pole}.

\subsection{Growing-branch recursion and internal limits}
\label{app:scaling-details}

Integrating the flux~\eqref{eq:light-ray-matching} over all directions and setting $\mu_D=Q$ gives
$\langle n\rangle_S=\bm H_S(a)\cdot\bm C(Q)$, where $\bm C$ obeys Eq.~\eqref{eq:single-product}. In the
basis $(D_q,D_g,D_{\log})$ the generator is $\Gamma_{\rm f}=\hat P^{-1}\Gamma_D\hat P$ with
$\hat P=\operatorname{diag}(P_\cap,1)$. Using $t\equiv\sqrt{a(Q)}$, a dot for $\dd/\dd\ln Q$, and
$\dot t=-\beta_0t^3-\beta_1t^5$, on the growing branch we write $\bm C=C_g\bm v$, where $\bm v$ denotes the growing-branch eigenvector, distinct from the Born null vector of Section~\ref{subsec:new-ingredients}, with
\[
  \bm v=\Bigl(\frac{C_F}{C_A}+\mathcal O(t),\;1,\;-\frac{\sqrt{8C_A}}{\pi C_A}\,t+\mathcal O(t^2)\Bigr)^T,
\]
the
renormalization-group equation reduces to
\begin{equation}
  \dot t\,\partial_t\bm v=-\Gamma_{\rm f}^T\bm v-L_g\bm v,
  \qquad
  L_g=\bigl(-\Gamma_{\rm f}^T\bm v\bigr)_g,
  \qquad
  \Lambda_S=L_g+\dot t\,\partial_t\ln\bigl(\bm H_S\cdot\bm v\bigr).
  \label{eq:growth-rate}
\end{equation}
Computing $\Lambda_S$ through order $a^2$ requires $v_q$ through $t^3$, $v_{\log}$ through $t^4$, and the
one-loop source functions
\begin{equation}
  \bm H_S=\bm H_S^{(0)}+a\bigl(\bm B_S-\sigma_S^{(1)}\bm H_S^{(0)}\bigr),
  \qquad
  \bm H_I^{(0)}=(1,0,0),
  \qquad
  \bm H_\phi^{(0)}=(0,1,0),
  \label{eq:singlet-rows}
\end{equation}
where $\sigma_S^{(1)}$ is the one-loop total-rate correction and $\bm B_S$ is the one-loop matrix element
normalized to the Born rate, given in Appendix~\ref{app:singlet-sources}. The $\log$ component of $\bm B_S$ enters
only at order $a^{5/2}$, beyond N$^3$LL. Defining the Born-normalized scalar
growth rate $\Lambda_\phi^{\rm Born}$ by setting $\sigma_\phi^{(1)}=0$ in Eq.~\eqref{eq:singlet-rows}, the
$\overline{\rm MS}$ growth rate follows as
\begin{equation}
  \Lambda_{\overline{\rm MS}}=\Lambda_\phi^{\rm Born}+\frac{\dot t}{2t}-\dot t\,\partial_t\ln\bigl(1+k_\phi t+\tilde b_\phi t^2\bigr),
  \label{eq:msbar-growth}
\end{equation}
where $1+k_\phi t+\tilde b_\phi t^2$ is the scalar coefficient function on the growing branch at $N\to1$ and
$\dot t/(2t)$ arises from the factor $a^{1/4}$ relating the multiplicity to the first moment
there~\cite{Kom:2012hd}.

In $\bm D_\cap$, with $n=2T_Fn_f$ and $\Delta=5N_c^4-2N_c^2+1$, the $a^2$ coefficients of all three growth
rates depend on the two-loop generator in the same way, namely
\begin{equation}
  \begin{aligned}
    \delta[\Lambda]_{a^2}
    ={}&\frac{N_c^2-1}{4N_c^2}\,\delta\Gamma^{(2)}_{\parallel\perp}
    -\frac12\,\delta\bigl(\Gamma^{(2)}_{\parallel\parallel}+\Gamma^{(2)}_{\log\log}\bigr)
    +\frac{\pi(N_c^2-1)(N_c^3+n)}{6N_c\Delta}\,\delta\Gamma^{(2)}_{\perp\log}
    \\
    &+\frac{\pi\bigl[(59N_c^4-30N_c^2+15)N_c^3-2(5N_c^6-4N_c^4+5N_c^2-2)n\bigr]}{48N_c^3\Delta}\,
    \delta\Gamma^{(2)}_{\parallel\log}.
  \end{aligned}
  \label{eq:growth-B-dependence}
\end{equation}
Thus $\Gamma^{(2)}_{\perp\parallel}$, $\Gamma^{(2)}_{\perp\perp}$, and the $\log$ row do not enter, and
$\Gamma^{(2)}_{\parallel\parallel}$ enters only through the coordinate-invariant sum
$\Gamma^{(2)}_{\parallel\parallel}+\Gamma^{(2)}_{\log\log}$, as for $r_s^{(2)}$.

\paragraph{Special color and branch limits.}
In the $\mathcal N=1$ supersymmetric color limit $C_F=C_A=2T_Fn_f$, where $\beta_0=3C_A$, the ratio
expansion gives $r_0=1$, $r_1=0$, and $r_2=-1/8$, so that
\begin{equation}
  \Lambda_I-\Lambda_\phi=\frac{3}{32}\gamma_0^4+\mathcal O(\gamma_0^5),
  \qquad
  \Gamma^{(2)}_{\parallel\perp}=-\frac{62}{9}C_A^2.
\end{equation}
Both $\zeta_2$ and $\zeta_3$ cancel in this limit, leaving $\Gamma^{(2)}_{\parallel\perp}$ purely rational
in agreement with Eq.~\eqref{eq:growth-source-difference}. Because $r_1=0$, the nonvanishing $r_2$
reflects that the vector current and $G^2$ belong to different supermultiplets.

Along the slow branch of Eq.~\eqref{eq:growth-rate}, the dual eigenvector $\bm v^\perp$ starts at $(1,0,0)^T$ in the flavor
basis and contains only integer powers of $a$, so both the slow growth rate $\Lambda_I^\perp$ and the
slow-branch source ratio $r^\perp=(\bm H_\phi\cdot\bm v^\perp)/(\bm H_I\cdot\bm v^\perp)$ have no
half-integer powers of $a$. At leading order they read
\begin{equation}
  \Lambda_I^\perp=-\frac{8C_Fn}{3C_A}a+\mathcal O(a^2),
  \qquad
  r^\perp=-\frac{4n^2(C_A-2C_F)}{9C_A^2}a+\mathcal O(a^2),
\end{equation}
where $\Lambda_I^\perp$ reproduces $2[P_{qq}-(C_F/C_A)P_{gq}]_{N=1}$ from the leading-order timelike
splitting functions and $r^\perp$ matches the slow-component scalar-source response from the
$\overline{\rm MS}$ timelike coefficient functions~\cite{Kom:2012hd}.
Matching the $\mathcal O(a^2)$ derivative of the slow-branch $\log$ component against the slow trajectory
independently confirms the two-loop quark $\log$-column element.

\bibliographystyle{JHEP}
\bibliography{references}

\end{document}